\documentclass{article}
\usepackage[numbers]{natbib}
\usepackage{graphicx} 
\usepackage{array}
\usepackage{tabularx}
\usepackage{float}
\usepackage{amsmath}
\newcommand{\cand}[2]{\mbox{#1 (#2)}}
\usepackage{url}
\usepackage{xcolor}
\usepackage[margin=1.25in]{geometry}
\usepackage{amsthm}

\usepackage[hidelinks,linktoc=section]{hyperref}

\newcommand{\amsfootnote}[1]{%
  \begingroup
  \renewcommand{\thefootnote}{}%
  \footnotetext{#1}%
  \endgroup}

\newcommand{\keywords}[1]{\amsfootnote{\emph{Key words and phrases.} #1.}}

\theoremstyle{definition}
\newtheorem{example}{Example}

\title{A Social Choice Analysis of Alaska's 2026 Ranked-Choice Elections}

\author{David McCune\\
  \small Division of Analytical Sciences, William Jewell College\\
  \small\texttt{mccuned@william.jewell.edu}
  \and
  Ismar Voli\'{c}\\
  \small Department of Mathematics \& Statistics, Wellesley College\\
  \small\texttt{ivolic@wellesley.edu}}

\date{December 2026}

\begin{document}

\maketitle

\begin{abstract}
We use cast vote records from the November 2026 Alaska general election to investigate social choice properties of ranked-choice voting (RCV) in practice and the manner in which voters use ranked ballots. First, we examine 21 RCV elections and more than 46,000 geographically or administratively defined sub-elections for the occurrence of various phenomena important in the classical social choice literature, such as the failure to elect a Condorcet winner or susceptibility to strategic voting. We find that these phenomena occur infrequently, even among the large collection of sub-elections, and provide evidence that the prevalence of ballot truncation contributes to their rarity. Second, we investigate ballot truncation and ballot mismarking, with particular attention to how these behaviors relate to voters' political preferences, attitudes towards RCV, and voting behavior in other contests. Our findings suggest that the manner in which voters fill out ranked ballots can provide information about their political attitudes and voting behavior that is not apparent from the preference profiles used to tabulate elections.
\end{abstract}


\tableofcontents

\section{Introduction}
Ranked-choice voting (RCV) has gradually increased in use as an alternative to plurality voting over the last 20 years in the United States. The growing availability of cast vote records from these elections provides opportunities to investigate how RCV performs in practice with respect to properties that are prominent in the social choice theory literature. These include the Condorcet, monotonicity, and participation criteria, as well as susceptibility to the spoiler effect. Recent empirical research has investigated how frequently violations of these criteria occur in actual RCV elections; the purpose of this article is to perform this analysis for the November 2026 RCV elections which occurred in Alaska.

RCV has been extensively studied through a theoretical lens. Much of the social choice research examines the conditions under which RCV can exhibit monotonicity or no-show paradoxes; these results are typically established by constructing and analyzing ballot data for hypothetical elections \cite{GrahamSquire2024Conditions,Miller2017,NunezSanver2017}. Other work has used probabilistic or spatial models to estimate the frequency of such phenomena \cite{KamwaMerlinTop2023,OrnsteinNorman2014,PlassmannTideman2014}. While these studies provide important information about the theoretical behavior of RCV, their findings do not necessarily indicate how frequently the corresponding phenomena arise in actual elections.

A growing empirical literature has examined the occurrence of voting paradoxes and related phenomena in real-world ranked-choice elections. Recent studies have focused on Condorcet consistency \cite{Clelland2026,GrahamSquireMcCune2023, PopovEtAl2014,Song2023Condorcet,Stephanopoulos2024FindingCondorcet}, the spoiler effect \cite{GrahamSquireMcCune2023,McCuneWilson2023Spoiler, McCuneSchultzVolic2025,Miller2024Spoiler}, strategic voting \cite{deshpande2026, durand2023,McCuneSchultzVolic2025}, and various kinds of monotonicity and participation paradoxes \cite{GrahamSquireMcCune2023,GrahamSquireZayatz2020,McCuneGrahamSquire2024Scotland,McCuneWilson2025NegativeParticipation}. Other empirical work using individual ballot data examines important topics that have received less attention in the theoretical literature, such as ballot truncation \cite{KilgourEtAl2020,TomlinsonEtAl2023}, ballot exhaustion \cite{BurnettKogan2015,EndersbyTowle2025,Hutchinson2023Exhaustion}, and ranked ballot errors \cite{AnthonyEtAl2026,NeelyCook2008,NeelyMcDaniel2015,PettigrewRadley2026}. 

The November 2026 ranked-choice elections in Alaska provide a nice opportunity to extend this empirical research. Alaska uses RCV in general elections for federal and state offices, including president, governor, U.S. Congress, and the state legislature. The November 2026 general election included 21 contests with at least three candidates other than write-ins. We examine these elections, along with thousands of geographically defined sub-elections (described below), for instances of Condorcet cycles, monotonicity paradoxes, spoiler effects, and other phenomena. These elections are of particular interest for several reasons. First, the U.S. Senate race featured two candidates with nearly identical names, incumbent Dan S. Sullivan and Daniel J. Sullivan Jr., providing an unusual opportunity to investigate possible candidate-name confusion and its relationship to voter behavior under RCV. Second, Alaska's first use of RCV in the August 2022 special election for U.S. House produced a particularly striking example of voting paradoxes in practice: the winning candidate was not the Condorcet winner, and the election exhibited a spoiler effect, a monotonicity paradox, and a no-show paradox \cite{GrahamSquireMcCuneAlaska2022}, an extremely rare combination to observe in practice. Thus, the 2022 election provides additional motivation to examine subsequent Alaska RCV elections for similarly striking examples of voting paradoxes.

In addition to providing an empirical analysis of the Alaska elections, this article introduces several methodological approaches that can be applied to ranked-choice elections more generally. First, rather than restricting our attention to actual elections, we construct more than 46,000 hypothetical elections, which we call ``sub-elections,'' using geographically or administratively defined subsets of the actual electorates. This approach substantially expands the collection of preference profiles available for analysis while preserving naturally occurring patterns of voter preferences. Second, we develop two procedures for extending bullet votes to ballots of length two, allowing us to investigate the extent to which the prevalence of ballot truncation contributes to the rarity of voting paradoxes in practice. Third, we demonstrate how cast vote records that link individual voters' ballots across multiple contests can be used to investigate voter confusion, ballot truncation, and so-called ``ballot mismarking'' \cite{PettigrewRadley2026}. These approaches provide tools for studying both the social choice properties of ranked-choice elections and the behavior of voters in other electoral settings.


We find that the classical voting paradoxes studied in the social choice literature occur relatively infrequently, even when we substantially expand the collection of preference profiles through the construction of sub-elections. However, several elections contain noteworthy features. In particular, one state House election exhibits a reinforcement paradox, a negative participation paradox, a violation of favorite betrayal, and a losing candidate who could potentially have won depending on how ballot errors are resolved. We also investigate the extent to which ballot truncation contributes to the rarity of voting paradoxes in practice, finding that extending bullet votes (ballots that rank only one candidate) to ballots of length two under two different procedures substantially increases the frequency of several voting paradoxes, although the number of paradoxes is still relatively quite low. Thus, in these elections RCV rarely demonstrates the ``pathologies'' to which it is theoretically susceptible.

Our cross-contest analyses reveal several interesting features of voter behavior under RCV. We find that bullet voting is associated with voters' attitudes towards the use of RCV and that ballots which are mathematically equivalent for the purposes of RCV tabulation can be associated with considerably different voting behavior in other contests. Furthermore, although relatively few voters mismark their ranked ballots, ballot mismarking is persistent across elections among voters and is sometimes associated with lower participation rates in other contests.

A primary theme of this article is that several features of real-world ranked-choice elections which receive relatively little attention in classical social choice theory are important for understanding how RCV works in practice. For example, the prevalence of ballot truncation can affect how frequently voting paradoxes occur, and the possibility that voters confuse candidates with similar names can create incentives for strategic candidate entry despite RCV satisfying the classical criterion of independence of clones. Furthermore, our analyses of ballot truncation and ballot mismarking suggest that the manner in which voters fill out their ranked ballots can provide information about their political attitudes and voting behavior that is not apparent from the tabulated preference profiles alone. Thus, in addition to investigating the extent to which the theoretical properties of RCV manifest themselves in practice, we seek to better understand how voters actually use ranked ballots.

The article is structured as follows. In Section \ref{sec:preliminaries} we introduce the relevant social choice criteria and describe the 2026 Alaska elections.  Section \ref{sec:methodology} describes the ballot data and our methodology for looking for paradoxical outcomes. In Section \ref{sec:results} we present the results of our search for voting paradoxes and examine several noteworthy elections. In Section \ref{sec:ballot_truncation_mismarking} we investigate ballot truncation and mismarking. We discuss our findings and draw several conclusions in Section \ref{sec:conclusion}. Most of our figures are contained in Appendix A, and Appendix B contains an exposition of an interesting example of a no-show paradox exhibited by a union of four precincts.

\section{Preliminaries}\label{sec:preliminaries}

We begin with a brief description of the RCV algorithm. Under RCV, voters rank candidates in order of preference, and the candidate receiving the fewest first-place votes is eliminated. Ballots assigned to the eliminated candidate are transferred to their next highest-ranked continuing candidate. This process repeats until a candidate receives a majority of the continuing votes. Ballots with no remaining ranked candidates are exhausted and no longer contribute to the tally.

\begin{table}[htbp]
\centering
\small
\setlength{\tabcolsep}{4pt}
\begin{tabular}{c|ccccccccc}
\hline
Num. voters
  & 27053 & 15467 & 11290 & 34049 & 3652
  & 21272 & 47407 & 4645 & 23747 \\
\hline
1st
  & Begich & Begich & Begich
  & Palin & Palin & Palin
  & Peltola & Peltola & Peltola \\
2nd
  & Palin & Peltola & --
  & Begich & Peltola & --
  & Begich & Palin & -- \\
3rd
  & Peltola & Palin & --
  & Peltola & Begich & --
  & Palin & Begich & -- \\
\hline
\end{tabular}
\caption{The August 2022 Alaska Special Election
for U.S. House. Table taken from \cite{GrahamSquireMcCuneAlaska2022}.}
\label{tab:alaska2022}
\end{table}

As an example, consider the August 2022 Alaska special election for the U.S. House, with ballots summarized in Table~\ref{tab:alaska2022} (such a table is called a \emph{(preference) profile}). In the first round, Begich receives 53,810 votes, Palin receives 58,973 votes, and Peltola receives 75,799 votes. Since Begich has the fewest first-place votes, he is eliminated and his ballots are transferred to Palin or Peltola according to their rankings. Some ballots are \emph{exhausted} (i.e., cannot be transferred) because they do not rank either remaining candidate. The final tally is 91,266 votes for Peltola and 86,026 votes for Palin, so Peltola wins the election.

We next briefly define the voting phenomena in which we are interested, using the 2022 Alaska House election (which we refer to simply as the ``Alaska election'') to illustrate when appropriate. For a comprehensive and more detailed overview of these social choice phenomena, see \cite{FelsenthalNurmi2018,Nurmi1999}.

\subsection{Social choice definitions and criteria}
\begin{itemize}

\item \textbf{Condorcet Winner}: A candidate who defeats every other candidate in a head-to-head majority contest.

In the Alaska election, Begich is the Condorcet winner because he defeats Palin by 101,217 votes to 63,618 and Peltola by 87,859 votes to 79,451. Thus, RCV fails to elect the Condorcet winner in this election.

\item \textbf{Condorcet Top Cycle}: A \emph{Condorcet cycle} is a sequence of distinct candidates
$A_1,A_2,\ldots,A_k$, with $k\geq 3$, such that
$A_1$ defeats $A_2$, $A_2$ defeats $A_3$, and so on,
with $A_k$ defeating $A_1$ in head-to-head  contests. We say an election contains a \emph{Condorcet top cycle} if it does not have a Condorcet winner and it contains a Condorcet cycle.

The Alaska election does not exhibit a Condorcet top cycle, since Begich is the Condorcet winner.

\item \textbf{Spoiler Effect}: The removal of a losing candidate causes the winner to change.

The 2022 Alaska House election demonstrates the spoiler effect because removing Palin from all ballots changes the winner from Peltola to Begich.

\item \textbf{Upward Monotonicity Paradox}: There is a set of ballots where raising the winning candidate on those ballots, without changing the relative rankings of other candidates, causes that candidate to lose.

In the Alaska election, if 6,000 voters who ranked only Palin instead ranked Peltola first and Palin second, then Palin would be eliminated in the first round instead of Begich. Begich would then defeat Peltola in the final round. Thus, increasing Peltola's first-place support on 6,000 ballots would cause her to lose the election.

\item \textbf{Downward Monotonicity Paradox}: There is a set of ballots and a losing candidate where lowering that losing candidate on the ballots, without changing the relative rankings of other candidates, causes that candidate to win.

The Alaska election does not exhibit this paradox. If we shift Begich down on some ballots then he potentially just has fewer first-place votes, and is still eliminated first. If we shift Palin down on some ballots then either she still loses to Peltola in the final round or she is eliminated first.

\item \textbf{No-Show Paradox}: There is a group of voters who can obtain an outcome they prefer by abstaining rather than casting their ballots.

Removing 6,000 ballots of the form Palin$>$Begich$>$Peltola from the Alaska election changes the winner from Peltola to Begich, because Palin is eliminated first and Begich has enough votes to defeat Peltola in the final round. These 6,000 voters would have obtained a preferable outcome by not voting.

\item \textbf{Negative Participation Paradox}: Adding a set of identical ballots that rank a losing candidate last causes that losing candidate to become the winner. That is, a candidate can benefit by increasing the turnout of voters who rank that candidate below every other candidate.

The Alaska election does not demonstrate this paradox. If we add ballots with Begich ranked last then he is still eliminated first, and if we add ballots with Palin ranked last then either she is eliminated first or she still does not have enough support to defeat Peltola in the final round.

\item \textbf{Reinforcement Paradox}: An electorate can be partitioned into two or more groups that elect the same candidate, even though the combined electorate elects a different candidate. As discussed below in Section \ref{sec:methodology}, when searching for these paradoxes we consider only ``geographically nice'' partitions of the electorate, where each ballot group consists of a collection of precincts, districts, or counting group IDs. We do not consider arbitrary partitions of the electorate, which limits the number of reinforcement paradoxes we find.

In \cite{McCuneWilson2026Reinforcement}, the authors give several natural geographic partitions of the Alaska electorate by state House districts where Begich wins when using only the ballots from each subgroup, despite Peltola winning the election with the combined actual electorate.

\item \textbf{Violation of Favorite Betrayal}: A group of voters who all agree on their first-ranked candidate can obtain an outcome they prefer by ranking a candidate other than their sincere favorite in first place.

For example, changing 6,000 ballots of the form Palin$>$Begich$>$Peltola to Begich$>$Palin$>$Peltola in the Alaska election changes the winner from Peltola to Begich. Thus, these voters would have obtained a preferable outcome by ranking Begich above their favorite candidate, Palin.

When we look for instances of this paradox, we assume that every voter in the preference profile has cast a sincere ballot. This assumption  may not be realistic, but it is difficult to tell just from a preference profile if some voters have ranked their actual favorite candidate first.

\item \textbf{Violation of Bullet Vote Independence}: Removing ballots that rank only one losing candidate causes the winner to change.

In the Alaska election, removing 6,000 ballots that rank only Palin changes the winner from Peltola to Begich. Thus, ballots that provide no ranking information about the eventual winner or runner-up can nevertheless determine which candidate wins.

The reasons we care about such an outcome are examined in \cite{GrahamSquireJonesMcCune2026}. In short, if a voter bullet votes for candidate $C$ then in some sense they are expressing indifference between the rest of the candidates, and it is not clear why such voters should be the deciding factor in which other candidate wins. Put another way, in the Alaska election it seems strange that Peltola benefits from the addition of ballots which rank only Palin.

\item \textbf{Overvote Winner Change}: In a ranked-choice election, an \emph{overvote} is said to occur at a given ranking if a voter gives two or more candidates that rank. That is, an overvote is a ballot error of a certain kind. It is undesirable for an electoral outcome to depend on how these errors are handled. Thus, for each election and each losing candidate, we resolve every overvote in that candidate's favor whenever possible, selecting that candidate whenever they appear among the candidates assigned the same rank (we do not resolve overvotes involving other candidates). We then retabulate the election to determine whether the winner changes. If this procedure causes a losing candidate to win, we say that an \emph{overvote winner change} occurs.

This phenomenon captures the possibility that a different interpretation of errors could change the election outcome. In the 2022 Alaska House election only 342 ballots contained overvote errors resulting in the ballot being discarded during tabulation, a number far too small to affect the outcome.

\end{itemize}

All of the above phenomena, with the exception of overvote winner changes, can occur only if an election contains at least three candidates. Furthermore, Alaska allows voters to rank a write-in candidate, but in these elections write-ins do not receive enough rankings to matter. Thus, for our analysis of voting paradoxes we focus on the 21 elections in 2026 which have at least three candidates which are not write-ins. Of these, 12 contain three official candidates and 9 contain four. 

\subsection{The 2026 Alaska elections}\label{sec:description_of_elections}

In our analysis we present aggregate results for all 21 full elections, but we do not individually analyze each of them. The individual elections which do receive some analysis are listed in Table \ref{tab:election_overview}. The table lists each election along with the set of candidates, the election outcome, and the sections of the article where the election is examined. The race for governor lists pairs of candidates who run jointly for the governor/lieutenant governor positions. We denote a candidate's party in parentheses after their name, where ``Rep'' denotes Republican, ``Dem'' Democratic, ``Lib'' denotes Libertarian, and ``Und'' denotes all types of unaffiliated candidates (such as undeclared, independent, or non-partisan). The candidates Edgmon, Hill, and Kusner-Kalarchik are marked with a $\dagger$ because while they are officially not affiliated with a party, they are associated with the Democratic party. In particular, Edgmon is a former Democrat, Kusner-Kalarchik was promoted by the Alaska Democratic Party in her race, and Hill was endorsed by the Alaska Democratic Party for the U.S. House race. Note that our cross-contest analyses of voter behavior are not restricted to elections with at least three candidates, which is why the two-candidate election in Senate District Q is included in the table. For reasons outlined in Section \ref{sec:functionally_complete_vs_actually_complete}, the Senate District Q election is useful for analyzing voter behavior in the House District 33 election, which contains three candidates.

Ranked-choice elections are the focus of the article, but we also make use of voting behavior in three statewide elections in which voters could vote either Yes or No. Ballot Measure 2 proposed repealing Alaska's system of ranked-choice voting and open primaries (as well as requiring additional campaign finance disclosures), while Ballot Measure 3 proposed explicitly restricting voting eligibility to U.S. citizens. The third election was a judicial retention election involving Alaska Supreme Court Justice Jude Pate. Of particular interest is Ballot Measure 2, which provides an unusual opportunity to investigate the relationship between voters' expressed attitudes toward RCV and their behavior when filling out ranked ballots. Voting behavior in the other two elections allows us to examine whether differences between groups of voters extend beyond issues related to the voting method itself. The two ballot measures, the retention vote on Justice Pate, and the RCV elections for Governor, U.S. Senate, and U.S. House are the only statewide elections on which every Alaskan voter could cast a vote.

Throughout the article we also make use of voting behavior in the three statewide ranked-choice elections as a proxy for voters' partisan preferences. For this purpose we treat the gubernatorial ticket of Kreiss-Tomkins and Johnson as Democratic, despite Johnson's lack of party affiliation.

\begin{table}
\centering
\small
\renewcommand{\arraystretch}{1.25}
\setlength{\tabcolsep}{4pt}

\begin{tabularx}{\textwidth}{
    @{}
    >{\raggedright\arraybackslash}p{.17\textwidth}
    >{\raggedright\arraybackslash}X
    >{\raggedright\arraybackslash}p{.18\textwidth}
    >{\raggedright\arraybackslash}p{.12\textwidth}
    @{}
}
\hline
\textbf{Election} &
\textbf{Candidates or ballot question} &
\textbf{Winner/outcome} &
\textbf{Sections} \\
\hline

\multicolumn{4}{l}{\textit{Statewide RCV elections}} \\

Governor &
\cand{Bronson/Church}{Rep}\newline
\cand{Kreiss-Tomkins/Johnson}{Dem/Und}\newline
\cand{Taylor/English}{Rep}\newline
\cand{Wilson/Shower}{Rep} &
Kreiss-Tomkins/\newline Johnson &

\ref{sec:US_Senate_analysis},
\ref{sec:bullet_vote_extension},
\ref{sec:bullet_voting_attitudes},
\ref{sec:functionally_complete_vs_actually_complete}, \ref{sec:ballot_mismarking} \\

U.S. Senate &
\cand{Heikes}{Rep},
\cand{Peltola}{Dem},
\cand{Sullivan}{Und},
\cand{Sullivan}{Rep} &
Peltola &
\ref{sec:US_Senate_analysis},
\ref{sec:bullet_vote_extension},
\ref{sec:bullet_voting_attitudes},
\ref{sec:functionally_complete_vs_actually_complete}, \ref{sec:ballot_mismarking} \\

U.S. House &
\cand{Begich}{Rep},
\cand{Hafner}{Dem},
\cand{Hill}{Und$^\dagger$},
\cand{McDermott}{Lib} &
Begich &
\ref{sec:US_Senate_analysis},
\ref{sec:bullet_vote_extension},
\ref{sec:bullet_voting_attitudes},
\ref{sec:functionally_complete_vs_actually_complete}, \ref{sec:ballot_mismarking} \\

\hline
\multicolumn{4}{l}{\textit{State legislative elections}} \\

Senate M &
\cand{Berry}{Rep},
\cand{Chesbro}{Dem},
\cand{Tilton}{Rep},
\cand{Vrvilo}{Rep} &
Berry &
\ref{sec:functionally_complete_vs_actually_complete} \\

Senate Q &
\cand{Hunt}{Dem},
\cand{Tomaszewski}{Rep} &
Tomaszewski &
\ref{sec:functionally_complete_vs_actually_complete} \\

Senate S &
\cand{Deacon}{Rep},
\cand{Edgmon}{Und$^\dagger$},
\cand{Guy}{Dem},
\cand{Robb}{Und} &
Edgmon &
\ref{sec:results},
\ref{sec:bullet_voting_attitudes},
\ref{sec:functionally_complete_vs_actually_complete} \\

House 23 &
\cand{Allard}{Rep},
\cand{Arlington}{Dem},
\cand{Hammermeister}{Dem},
\cand{Jones}{Rep} &
Allard &
\ref{Sub-ElectionExamples},
\ref{sec:bullet_vote_extension},
\ref{sec:bullet_voting_attitudes} \\

House 28 &
\cand{Kennedy}{Dem},
\cand{Moore}{Rep},
\cand{Wright}{Rep} &
Wright &
\ref{sec:functionally_complete_vs_actually_complete} \\

House 29 &
\cand{Kusner-Kalarchik}{Und$^\dagger$},
\cand{Menard}{Rep},
\cand{Nelson}{Rep},
\cand{Slone}{Dem} &
Nelson &
\ref{sec:bullet_voting_attitudes} \\

House 30 &
\cand{Loomis}{Dem},
\cand{Massie}{Rep},
\cand{McCabe}{Rep} &
Massie &
\ref{sec:House_D30_analysis},
\ref{sec:functionally_complete_vs_actually_complete} \\

House 33 &
\cand{Haney}{Rep},
\cand{McFarland}{Und},
\cand{Prax}{Rep} &
Prax &
\ref{sec:functionally_complete_vs_actually_complete} \\

House 37 &
\cand{Smith}{Und},
\cand{Trefon}{Dem},
\cand{Wilson}{Rep},
\cand{Woods}{Und} &
Trefon &
\ref{Sub-ElectionExamples},
\ref{sec:bullet_voting_attitudes} \\

\hline
\multicolumn{4}{l}{\textit{Statewide Yes/No elections}} \\

Ballot Measure 2 &
Repeal RCV and open primaries &
No (53.8\%) &
\ref{sec:bullet_voting_attitudes},
\ref{sec:functionally_complete_vs_actually_complete}, \ref{sec:ballot_mismarking} \\

Ballot Measure 3 &
Explicitly restrict voting eligibility to U.S. citizens &
Yes (68.2\%) &
\ref{sec:functionally_complete_vs_actually_complete}, \ref{sec:ballot_mismarking} \\

Supreme Court &
Retention of Justice Jude Pate &
Yes (60.2\%) &
\ref{sec:functionally_complete_vs_actually_complete}, \ref{sec:ballot_mismarking} \\

\hline
\end{tabularx}

\caption{Elections discussed individually or used in
cross-contest analyses in this article.
Write-in candidates are omitted.
The final column indicates the sections in which
each election plays a particular role.
For the Yes/No elections, the winning vote
percentage is also provided. A $\dagger$ denotes that the candidate is associated with the Democratic party, despite not being registered as a Democratic candidate.}
\label{tab:election_overview}
\end{table}

\section{Methodology}\label{sec:methodology}

\subsection{Cast vote records and ballot processing}
The Alaska Division of Elections makes publicly available cast vote records (CVRs) for its ranked-choice elections. These records contain the rankings assigned to candidates on individual ballots, as well as information about the geographic and administrative units to which the ballots belong. Of particular importance for some of our analyses, the CVRs allow us to examine the voting behavior of individual voters across multiple contests. For this article we use the officially certified CVRs\footnote{The files are available at \url{https://www.elections.alaska.gov/election-results/e/?id=26genr}.}, accessed from the Alaska Division of Elections on November 19, 2026.

The CVRs contain 290,321 ballot records, each of which is associated with one of four \emph{counting groups}: Election Day (54.46\%), early voting (24.20\%), absentee (18.93\%), and questioned ballots (2.42\%). The granularity of the geographic information available for a ballot depends on its counting group. Nearly all ballots (99.91\%) can be associated with both a state House district and a state Senate district, with the only exceptions being 266 federal overseas absentee ballots. Only the 158,105 Election Day ballots can be associated with individual geographic precincts, of which there are 441. Thus, for approximately 45.54\% of the ballots, geographic information is available at the district level but not at the precinct level. We use these geographic and administrative designations to construct additional preference profiles, as described below in Section \ref{sec:subelections}.

As discussed in Section \ref{sec:preliminaries}, we restrict our attention to the 21 ranked-choice elections featuring at least three candidates other than write-ins. In constructing preference profiles from the CVRs, we follow the ballot tabulation rules of the Alaska Division of Elections\footnote{See the text of Alaska Statute 15.15.350, available at \url{https://legislative.observer/statutes/2025/15.15.350/}.}: we ignore single skipped rankings and repeated rankings of the same candidate, and disregard all rankings at and after the first overvote or occurrence of two consecutive skipped rankings. We then remove write-in candidates and discard ballots containing no remaining ranked candidates. We retain the original ballot information for our analysis of overvote winner changes. When conducting pairwise comparisons, we assume that voters prefer ranked candidates to unranked candidates and express no preference between unranked candidates.
\subsection{Sub-elections}\label{sec:subelections}

One of the challenges in studying the empirical frequency of voting paradoxes is that these phenomena occur relatively infrequently, and the number of RCV elections for which cast vote records are publicly available remains limited. To substantially expand the collection of preference profiles available for analysis, we construct a large collection of hypothetical elections, which we call \emph{sub-elections}, by restricting our attention to subsets of the actual electorates. Rather than selecting arbitrary subsets of ballots or generating synthetic preference profiles, we construct sub-elections corresponding to naturally occurring administrative or geographic divisions of the electorate. This approach allows us to construct more than 46,000 preference profiles from just 21 actual elections while retaining naturally occurring patterns of voter preferences.

We first construct sub-elections using the ballots associated with individual counting groups (e.g., absentee and early voting), precincts, state House districts, and state Senate districts. We note that the electorates associated with the different counting groups are not necessarily  representative of the overall electorate. As shown in Table \ref{tab:partisan_counting_groups}, first-place support for Democratic and Democratic-backed candidates in the three statewide RCV elections is considerably higher among early and absentee voters than among Election Day voters.

\begin{table}
\centering
\begin{tabular}{lccc}
\hline
Counting group & Peltola first & Hill first & Kreiss-Tomkins first \\
\hline
Election Day       & 45.0\% & 37.0\% & 46.1\% \\
Early Voting       & 55.9\% & 48.7\% & 56.8\% \\
Absentee           & 58.1\% & 47.7\% & 59.0\% \\
Questioned         & 48.2\% & 34.7\% & 48.0\% \\
\hline
Overall electorate & 50.2\% & 41.8\% & 51.2\% \\
\hline
\end{tabular}
\caption{First-place support for Democratic and Democratic-backed
candidates in the three statewide RCV elections, by counting group.
Each percentage is computed relative to the corresponding cleaned
preference profile.}
\label{tab:partisan_counting_groups}
\end{table}

We also construct additional sub-elections by considering unions of two, three, or four geographic units of the same type. To ensure that
these unions correspond to geographically meaningful electorates, we require each union to be connected and to have no holes (that is,
the unions must be simply-connected). An example of such a region is shown below in Figure \ref{fig:D37_union} (see Section
\ref{Sub-ElectionExamples}).


To construct these unions, for each type of geographic unit we construct a graph whose vertices correspond to the geographic units and whose edges connect units that share a boundary of positive length.  The graphs are constructed from the shape files published by the Alaska Division of Elections.\footnote{Files available at \url{https://www.elections.alaska.gov/research/district-maps/}.} We enumerate connected subsets of two, three, and four vertices and use the Python library Shapely to retain only those for which the geometric union of the corresponding regions is a single polygon with no interior rings. For each such union, we combine the ballots associated with its constituent geographic units to obtain a preference profile.

Since different collections of geographic or administrative units can produce identical preference profiles, we remove duplicate profiles within each election. This procedure yields 2,163 sub-elections corresponding to individual units and 44,038 sub-elections corresponding to unions of geographic units. We emphasize that these sub-elections are not independent observations, since many of the corresponding electorates overlap. Thus, the frequencies of voting paradoxes reported for these sub-elections should be interpreted descriptively rather than as estimates obtained from an independent sample of elections.

\subsection{Algorithms}

The algorithms to check for the presence of a Condorcet top cycle, whether the RCV winner is the Condorcet winner, the spoiler effect, or an overvote winner change are all straightforward and computationally cheap in this setting where each election contains three or four candidates.

Our technique for determining whether a preference profile exhibits a given paradox is integer linear programming (ILP), a standard tool in discrete optimization  which has been used extensively in computational social choice \cite{PolyakovskiyEtAl2016,PritchardWilson2009}. Our approach is particularly similar to that of \cite{MagrinoEtAl2011} and uses ILP to determine the minimum number of ballots that must be modified to produce a prescribed elimination order in an RCV election. We provide complete details of our algorithm for determining whether an election exhibits an upward monotonicity paradox. The ILP formulations for the other paradoxes are similar. We note that when searching for any paradox, we look for ``unambiguous instances'' which do not rely on tie-breaking. For example, an instance of an upward monotonicity paradox must satisfy that there is a unique RCV winner in the original profile and a unique different RCV winner in the modified profile. If one of the two profiles produces a tie for winner or the winner depends on how a tie is broken at an intermediate tabulation stage then we remove the sub-election from consideration for the given paradox.

Suppose candidate $A$ is the RCV winner for a given preference  profile. For the profile to demonstrate an upward monotonicity  paradox, we must find a set of ballots such that shifting $A$ up  the rankings on these ballots causes $A$ to lose. Our approach  is to consider each possible sequence of candidate eliminations 
that culminates in a victory by a candidate other than $A$, and  use ILP to determine whether such a sequence can be realized  through permissible ballot modifications.

For each ballot type $r$ present in the profile, we identify 
all other ballot types $s_1,\dots,s_m$ that can be obtained by  raising $A$ on a ballot of type $r$. For example, if the ballot  type under consideration is $B>C>A$, then $s_1=A>B>C$ and $s_2=B>A>C$. If $A$ is not ranked on a ballot of type $r$, then we allow $A$ to be inserted at any position in the ranking. For each such pair of ballot types $(r,s_i)$, we introduce a nonnegative integer variable $x_{r,s_i}$ representing the number of ballots of type $r$ that are changed to type $s_i$. If $n_r$ is the number of ballots of type $r$ in the original 
profile, we impose the constraint
\[\sum_i x_{r,s_i}\leq n_r.\]
This ensures that we do not modify more ballots of a particular type than are available.

To determine whether a given set of ballot modifications 
produces a prescribed elimination sequence, we must express 
the vote totals of the candidates in each round of the RCV 
tabulation in terms of the variables $x_{r,s_i}$. For a set 
$S$ of continuing candidates and a candidate $c\in S$, let 
$I_c(r,S)=1$ if $c$ is the highest-ranked candidate in $S$ 
on a ballot of type $r$, and let $I_c(r,S)=0$ otherwise. 
After modifying ballots according to the values of the variables 
$x_{r,s_i}$, the number of votes received by $c$ in a round 
in which $S$ is the set of continuing candidates is
\[V_c(S)=\sum_r n_r I_c(r,S) +\sum_r\sum_i x_{r,s_i}
    \big(I_c(s_i,S)-I_c(r,S)\big). \]
The first sum gives the number of votes $c$ would receive 
under the original preference profile if $S$ were the set 
of continuing candidates, and the second sum accounts for 
the net change in this vote total resulting from the ballot 
modifications. Let
\[
    T(S)=\sum_{c\in S}V_c(S)
\]
denote the total number of non-exhausted ballots in this round.

Now suppose we wish to determine whether we can modify ballots so that candidates $e_1,\dots,e_k$ are eliminated in that 
order, after which candidate $B\neq A$ wins. Let $S_j$ denote the set of continuing candidates after the first $j-1$ eliminations. To ensure that $e_j$ is the unique candidate with the fewest votes in round $j$, we impose the constraints
\[V_{e_j}(S_j)+1\leq V_c(S_j)\]
for every $c\in S_j\setminus\{e_j\}$. Furthermore, to ensure that no candidate wins the election prior to the elimination of $e_j$, we impose the constraints \[2V_c(S_j)\leq T(S_j)\]
for every $c\in S_j$. We impose these two sets of constraints for each $j=1,\dots,k$. Finally, to ensure that $B$ wins after the elimination of candidates $e_1,\dots,e_k$, we impose the constraint
\[ 2V_B(S_{k+1})\geq T(S_{k+1})+1.\]

Since the vote totals $V_c(S)$ are linear functions of the variables $x_{r,s_i}$, all of the above constraints are linear. 
We use the objective function
\[\min \sum_r\sum_i x_{r,s_i}\]
to determine the minimum number of ballots that must be modified to produce the prescribed elimination sequence 
and subsequent victory by $B$.

We construct such an ILP for each candidate $B\neq A$ and each possible sequence of eliminations of candidates other than $B$. Since a candidate can win the election before all but two candidates have been eliminated, we consider elimination sequences of length zero through $n-2$, where $n$ is the number of candidates in the election. The original preference profile exhibits an upward monotonicity paradox that does not depend on tie-breaking if and only if at least one of these ILPs has a feasible solution, assuming the original tabulation also does not require tie-breaking. By taking the minimum objective value over all feasible ILPs, we obtain the minimum number of ballots that must be modified to demonstrate the paradox. Since the elections under consideration contain at most four candidates, the number of possible elimination sequences is small.

The algorithms for other paradoxes such as downward monotonicity or negative participation are similar. For reinforcement paradoxes we take a slightly different approach because we place additional geographic restrictions on realizations of the paradox. To search for reinforcement paradoxes, we partition the electorate into two or three sub-electorates, treating each geographic or administrative unit as indivisible. That is, we are not interested in arbitrary partitions of the electorate, but instead look for partitions where each part of the partition belongs to a connected geographic region. As discussed above, in some elections there are ballots with no geographic marker, such as absentee ballots in  a state House election; we treat this set of ballots as its own ``precinct'' which can be grouped with any other set of ballots in a partition.

For each unit $u$ and each sub-electorate $i$, we introduce a binary variable $x_{u,i}$ indicating whether unit $u$ belongs to sub-electorate $i$, and impose the constraint $\sum_i x_{u,i}=1.$ Let $V_{c,u}(S)$ denote the number of votes received by candidate $c$ from unit $u$ when $S$ is the set of continuing candidates. The corresponding vote total in sub-electorate $i$ is
\[V_c^{(i)}(S)=\sum_u x_{u,i}V_{c,u}(S).\]
For each losing candidate $B$, we enumerate all possible 
combinations of elimination sequences in which $B$ wins each sub-election. For each such combination, we construct an ILP using the elimination and majority constraints described above, applied separately to each sub-electorate. We also impose constraints ensuring that each sub-electorate is nonempty.

When partitioning geographic units, we seek partitions consisting of connected regions. Rather than encoding connectedness directly in the ILP, we check whether the regions in a feasible solution are connected. If they do not satisfy our geographic requirements, we introduce an additional constraint excluding that particular partition and solve the ILP again.  Because of our geographic constraints on this paradox, we do not search for these paradoxes on sub-elections, but only in the 21 full elections. 

We validated our approach in various ways. When the ILP code reported a paradoxical instance, independent code checked the instance directly. For example, if the ILP reported an upward monotonicity paradox then independent code verified that the reported changes to the ballot set produces a different winner. For several reported paradoxes we confirmed the preference profile demonstrated the paradox by hand. We also fed the algorithms sample profiles where we knew certain paradoxes do or do not exist.

The ILP approach is similar in spirit to algorithms used by researchers like Adam Graham-Squire for his work in articles such as \cite{GrahamSquireMcCune2023,GrahamSquireZayatz2020,McCuneGrahamSquire2024Scotland, McCuneSchultzVolic2025}. We are indebted to Dominik Peters, who has used ILPs extensively in his work (see \cite{peters2018single}, e.g.), for suggesting the ILP approach to us.

\section{Voting Paradoxes and Case Studies}\label{sec:results}

The main results are summarized in Table \ref{tab:alaska_paradoxes}. The table shows the number of each type of paradox or outcome for the full elections, individual sub-election units (such as individual precincts), and unions of these units. The results show that the 21 actual elections are well-behaved from a social choice point of view, with none exhibiting a spoiler effect, a monotonicity paradox, a no-show paradox, or a bullet-vote independence failure. The four 1s in the first column all occur in a single election in state House District 30, which we analyze below in Section \ref{sec:House_D30_analysis}.

The rarity of paradoxes persists even when we consider unions of individual units, with none of the phenomena under consideration occurring in even 1\% of the resulting preference profiles (although the negative participation rate in the geographic unions climbs a bit over 1\% if we condition on the absence of a majority candidate). The relative frequencies are mostly in line with what we expect from previous literature \cite{GrahamSquireMcCune2023,McCuneWilson2025NegativeParticipation}, with no-show paradoxes occurring much less frequently than negative participation paradoxes, for example. The negative participation paradox occurrences are more widespread across the actual elections than other paradoxes: it occurs in unions of geographic units associated with 11 of the 21 elections, compared to three for the upward monotonicity paradox, two for the no-show paradox, and one for the downward monotonicity paradox.

As discussed in Section \ref{sec:subelections}, the sub-elections should not be viewed as independent observations, and indeed many of the paradoxical sub-elections are geographically clustered. For example, 49 of the 50 Condorcet top cycles arising from unions of geographic units occur in just two elections, the gubernatorial election and the state Senate District S election. Of the 27 instances in the former election, 26 involve the South Anchorage No. 4 precinct, while all 22 instances in the latter election involve the Eek precinct. Similarly, 26 of the 29 upward monotonicity paradoxes and all 11 downward monotonicity paradoxes occur in sub-elections associated with Senate District S. Thus, many of the instances of paradoxes reported in Table \ref{tab:alaska_paradoxes} arise from variations on a relatively small number of geographically localized collections of ballots.

\begin{table}[htbp]
\centering
\begin{tabular}{lrrr}
\hline
& Full elections & Individual units & Unions of units \\
Outcome
& $(N=21)$ & $(N=2{,}163)$ & $(N=44{,}038)$ \\
\hline
Condorcet top cycle           & 0 & 3  & 50 \\

RCV $\neq$ Condorcet           & 0 & 4  & 15 \\
Spoiler effect                & 0 & 7  & 66 \\
Upward monotonicity paradox   & 0 & 0  & 29 \\
Downward monotonicity paradox & 0 & 0  & 11 \\
No-show paradox               & 0 & 0  & 11 \\
Negative participation paradox & 1 & 14 & 180 \\
Favorite betrayal             & 1 & 12  & 88 \\
Bullet-vote independence failure & 0 & 5  & 45 \\
Overvote winner change        & 1 & 3  & 40 \\
Reinforcement paradox & 1 & $-$&$-$\\
\hline
No majority candidate & 13 & 684 & 14,509 \\
\hline
\end{tabular}
\caption{Social choice outcomes in the 2026 Alaska elections. The three columns are mutually exclusive.}
\label{tab:alaska_paradoxes}
\end{table}

The main takeaway from these results is that if these paradoxes are considered ``pathologies'' of RCV, then such negative outcomes occur very rarely in this Alaska context.  We provide interesting examples of profiles exhibiting paradoxes below, but these are extreme outliers. We begin with an analysis of the U.S. Senate race, which received the most national attention of the 21 full elections. 

\subsection{Case Study: U.S. Senate}\label{sec:US_Senate_analysis}
This election featured the four candidates Gerald Heikes (Rep), Mary Peltola (Dem), Daniel J. Sullivan (Und), and Dan S. Sullivan (Rep). Despite receiving the most national attention of the Alaska elections, this U.S. Senate race is relatively uninteresting from the perspective of the social choice paradoxes studied in this paper, as Peltola secured a majority of first-place votes. In particular, Peltola received 144,583 first-place votes to Republican Dan Sullivan's 132,022, a comfortable margin of 12,561 votes. However, the presence of a second Sullivan in the race raises an interesting question about the extent to which voting methods are susceptible to strategic candidate entry aimed at inducing voter confusion. Although related to the theoretical notion of \emph{independence of clones} \cite{Tideman1987Clones}, this phenomenon concerns similarity in candidate names rather than similarity in voter preferences. We use the cast vote records to investigate the extent to which voters appear to have confused the two Sullivans.

RCV famously satisfies independence of clones. Two or more candidates are \emph{clones} if every voter ranks them consecutively in some order; that is, the voters regard the candidates as a ``block.'' Stated informally, the clone independence criterion requires that adding clones of an existing candidate should not change whether any candidate outside the set of clones wins. In theory, under a voting method that satisfies this criterion, a candidate has no incentive to encourage clones of an opponent (broadly understood as candidates whom voters regard as essentially the opponent's substitutes) to enter the race in order to split the opponent's support \cite{elkind2011cloning}.
%
This is in contrast to plurality voting, where candidates do have an incentive to encourage candidates similar to their opponents to run; a famous such case occurred in a 2020 Florida State Senate race, where a Republican operative encouraged Alex Rodriguez, a candidate with no party affiliation and who did not actively campaign, to run. The presence of this ``ghost'' Rodriguez most likely caused the Democratic incumbent Jos\'{e} Rodr\'{i}guez to lose his seat.\footnote{For an in-depth description of this election, see \url{https://www.miamiherald.com/news/politics-government/state-politics/article293215254.html}.} 

In the Alaska Senate election, it is alleged\footnote{For example, see \url{https://www.nytimes.com/2026/10/28/us/politics/alaska-dan-sullivan-conspiracy-peltola.html}.} that the Peltola campaign encouraged Sullivan (Und) to run, increasing her winning chances by siphoning support away from Sullivan (Rep). For the sake of argument, let's assume the Peltola campaign indeed persuaded Sullivan (Und) to run. If RCV satisfies independence of clones, why would her campaign do this? We cannot know for sure, but the answer may lie in the gap between how RCV works in theory and how voters actually use it, particularly in the Alaskan political environment. 

First, bullet voting is quite prevalent in Alaska, even in competitive elections. Figure \ref{fig:bullet_voting} shows the percentage of voters who cast a bullet vote in each of the 21 full (three- or four-candidate) elections, along with the percentage of first-place votes received by the candidate with the third-largest first-place vote total (we use this latter percentage as a proxy for an election's competitiveness). The smallest bullet vote rate across these elections is approximately 38\%, a very high percentage. Thus, a substantial portion of Alaskan voters choose not to take advantage of the opportunity to rank multiple candidates. This is perhaps unsurprising given that prominent Alaskan politicians and political organizations have explicitly encouraged bullet voting. For example, according to the \emph{Alaska Beacon}, in 2022 Sarah Palin urged her supporters to ``rank only one candidate.''\footnote{See \url{https://alaskabeacon.com/2022/09/03/five-takeaway-lessons-from-alaskas-first-ranked-choice-election/}, accessed Nov 15, 2026.} More relevant for the current Alaska Senate race, a 2026 Club for Growth Action mailer instructed voters to ``Make Republican Incumbent DAN S. SULLIVAN your 1ST CHOICE and ONLY CHOICE.''\footnote{See \url{https://www.politico.com/news/2026/10/20/republicans-senate-worries-alaska-voting-rules-01127619}, accessed Nov 15, 2026.}

Second, the broader political discourse surrounding RCV in Alaska has frequently emphasized the purported dangers and complexity of the voting method. For example, former U.S. Senate candidate Kelly Tshibaka stated in 2023 that ``This $[$RCV$]$ is a very, very dangerous move and a threat to our democracy.''\footnote{See \url{https://alaskapublic.org/news/2023-02-09/kelly-tshibaka-takes-on-a-new-opponent-alaska-ranked-choice-voting}, accessed Nov 20, 2026.} Other opponents of RCV have focused more specifically on the difficulty of filling out a ranked ballot. In the lead-up to the 2026 election, Republican gubernatorial candidate Bernadette Wilson lamented that ``It really has been heartbreaking to see how many people still can't wrap their heads around ranked choice voting because it's so convoluted.'' Greg Powers, the campaign manager for the ballot measure seeking to repeal RCV, described the voting method as presenting voters with a ``scantron from hell'' and offered the following colorful description of the voting experience: ``Every time you go to vote, you're in ninth grade algebra again, except now if you vote, if you get a question wrong, your vote gets tossed out.''\footnote{See \url{https://www.alaskasnewssource.com/2026/09/19/ballot-measure-asks-voters-whether-keep-ranked-choice-voting-it-does-more-than-just-that/}.} The relationship between voter confusion and ballot truncation has also been documented empirically: exit poll data from Santa Fe indicate that voters who report being confused by RCV tend to rank fewer candidates and are less supportive of the voting method \cite{VoterConfusion2024}. Furthermore, an analysis of the 2022 Alaska elections in \cite{AnthonyEtAl2026} suggests that
voters' use of rankings is associated with their preferred candidates' attitudes toward RCV. Thus, the political discourse surrounding RCV may have important consequences for how voters
fill out their ballots. Whether such characterizations of RCV are warranted, the statements above, together with the explicit encouragement of bullet voting, illustrate a political environment
in which voters are repeatedly told that ranking multiple candidates is undesirable or that filling out a ranked ballot is difficult and error-prone.

In such a setting, encouraging a candidate with the same name as one's opponent to enter an RCV election is a potentially sensible strategy. A voter intending to support  Sullivan (Rep) who mistakenly ranks Sullivan (Und) first may be quite unlikely to rank Sullivan (Rep) second, particularly if the voter has been encouraged to rank only one candidate. Alternatively, a confused voter might rank both Sullivans first, thereby invalidating the ballot through an overvote error. In either case, a vote intended for Sullivan (Rep) would fail to reach him. If sufficiently many voters make such mistakes, the presence of a second Sullivan could change the outcome of a close RCV election. 

For example, suppose 52 of 100 voters support Sullivan (Rep) and 48 support Peltola, so Sullivan (Rep) wins 52-48. But now Sullivan (Und) enters the race and, of the 52 Sullivan (Rep) voters, five mistakenly rank only Sullivan (Und) and two rank both Sullivans first. The two overvotes are tossed out and the five Sullivan (Und) bullet votes are exhausted, so now Sullivan (Rep) loses 45-48. Had those five voters ranked Sullivan (Rep) second, as a theoretical cloning scenario would suppose, their ballots would have transferred to him and he would still have won, 50-48. Thus, although the independence of clones criterion provides protection against certain forms of strategic candidate entry, it provides no such guarantee when strategic entry affects the ability of voters to accurately express their preferences by bullet voting for the wrong candidate or marking their ballots incorrectly. 

If the Peltola campaign engineered or encouraged the Sullivan (Und) candidacy, the strategy did not work in this election. Table \ref{tab:cross_contest} shows the percentage of voters in three Senate ballot groups who ranked Republican candidates first in the U.S. House and gubernatorial elections. Although a substantial portion of the voters who bullet voted for Sullivan (Und) supported Republican candidates in these other elections, their voting behavior differs considerably from that of voters who bullet voted for Sullivan (Rep). For example, 89.3\% of the latter group ranked Republican candidates first in both elections, compared to only 45.3\% of the former group. Furthermore, the choropleths in Figure \ref{fig:sullivan_maps} in Appendix A show that the geographic distribution of first-place support for Sullivan (Rep) differs considerably from that of bullet votes for Sullivan (Und). These observations suggest that many of the bullet votes for Sullivan (Und) were not simply the result of voters confusing the two candidates. Table \ref{tab:overvote_combinations} shows the most common combinations of candidates involved in overvote errors in the Senate election. The two Sullivans appear together on a relatively large number of overvoted ballots, both at the top ranking and elsewhere on the ballot, providing some circumstantial evidence of voter confusion. However, the absolute number of such ballots is small, suggesting that this mechanism for siphoning support away from Sullivan (Rep) was of relatively little consequence. Furthermore, several ballots were invalidated due to voters ranking both Peltola and Sullivan (Und) in the first rank, making the net gain for Peltola quite small.

Under the assumption that all Sullivan (Und) bullet voters who ranked a Republican first in either of the other statewide races as well as all voters who overvoted for the two Sullivans in the top ranking intended to vote for Sullivan (Rep), approximately 1,400 votes would have been diverted from Sullivan (Rep). This is not nearly enough votes to overcome Peltola's 12,561 vote lead. Also, Peltola herself likely lost some support due to the presence of Sullivan (Und), so the voter confusion may have cut both ways. Thus, although strategic candidate entry aimed at inducing voter confusion could conceivably be effective in a very close RCV election, we find little evidence that it substantially affected the 2026 Alaska Senate election.

Ultimately, this election illustrates an interesting distinction between two mechanisms by which strategic candidate entry can affect election outcomes. Classical social choice theory typically takes the submitted preference profile as given and studies how a voting method aggregates the expressed preferences. The mechanism considered here, however, concerns the process by which the preference profile itself is generated: the entry of a candidate may cause voters to submit ballots that do not accurately reflect their underlying preferences. Thus, even if a voting method satisfies independence of clones, it may remain susceptible to strategic candidate entry aimed at inducing voter confusion. As voting theorists, we might wish to articulate a voting criterion along the lines of ``independence of voter confusion,'' requiring that the introduction of a candidate with a name similar to that of an existing candidate should not affect the winning status of other candidates. However, formalizing such a criterion would be difficult and, depending on how voter confusion is modeled, such a criterion may be impossible for any reasonable voting method to satisfy. In this case, we think the optimum outcome was reached: a confusion strategy appears not to have worked, and the Peltola campaign received substantial public criticism for allegedly participating in such a scheme. 

We cannot always rely on the mathematical properties of a voting method to eliminate incentives for undesirable candidate behavior. In situations like this, political norms and public accountability may provide an important check on strategic behavior that the voting method itself cannot prevent.

\begin{table}
\centering

\begin{tabular}{lccccc}
\hline
\textbf{Senate ballot group} & \textbf{Ballots} & \textbf{Begich first} & \textbf{Gov. Rep. first} & \textbf{Both Rep.} & \textbf{Either Rep.} \\
\hline
Sullivan (Rep) ranked first & 132,022 & 94.5\% & 92.8\% & 89.4\% & 97.9\% \\
Sullivan (Rep) bullet vote & 72,337 & 95.3\% & 92.1\% & 89.3\% & 98.2\% \\
Sullivan (Und) bullet vote & 1,785 & 54.7\% & 61.3\% & 45.3\% & 70.7\% \\
\hline
\end{tabular}

\caption{Cross-contest voting patterns by Senate ballot group.}
\label{tab:cross_contest}
\end{table}

\begin{table}
\centering

\begin{tabular}{lcc}
\hline
\textbf{Overvoted candidates}
    & \textbf{Top-rank} & \textbf{Anywhere} \\
\hline
Heikes + Sullivan (Rep)          & 118 & 258 \\
Sullivan (Rep) + Sullivan (Und) & 108 & 315 \\
Peltola + Sullivan (Und)         & 76  & 224 \\
Peltola + Sullivan (Rep)         & 33  & 70  \\
Heikes + Peltola                  & 27  & 77  \\
Heikes + Sullivan (Und)          & 17  & 109 \\
Heikes + Sullivan (Rep) + Sullivan (Und)
                                   & 13  & 195 \\
\hline
\end{tabular}

\smallskip
\begin{minipage}{0.9\textwidth}
\footnotesize
\emph{Note:} Top-rank counts include overvotes at rank 1
or at rank 2 when rank 1 is skipped. Anywhere numbers
represent distinct ballots containing the indicated
overvote combination at any rank.
\end{minipage}
\caption{Overvotes by candidate combination in the 2026 Alaska
U.S. Senate election.}
\label{tab:overvote_combinations}
\end{table}

\subsection{Case Study: State House District 30}\label{sec:House_D30_analysis}

This election featured the three official candidates Sandra Loomis (Dem), Doug Massie (Rep), and Kevin McCabe (Rep). The preference profile is shown in the top of Table \ref{tab:alaska2026hd30}; the initial vote totals are 2465, 2693, and 3019, respectively. Loomis is eliminated and Massie defeats McCabe 3195 votes to 3192, a razor-thin win margin of three votes\footnote{The information in this paragraph is based on the official CVR. Due to the close vote margin a recount was conducted, after which Massie defeated McCabe 3196 votes to 3193. The official CVR was not updated to reflect the new vote totals.}. 

\begin{figure}
\begin{tabular}{cc}
\includegraphics[width=0.49\textwidth]{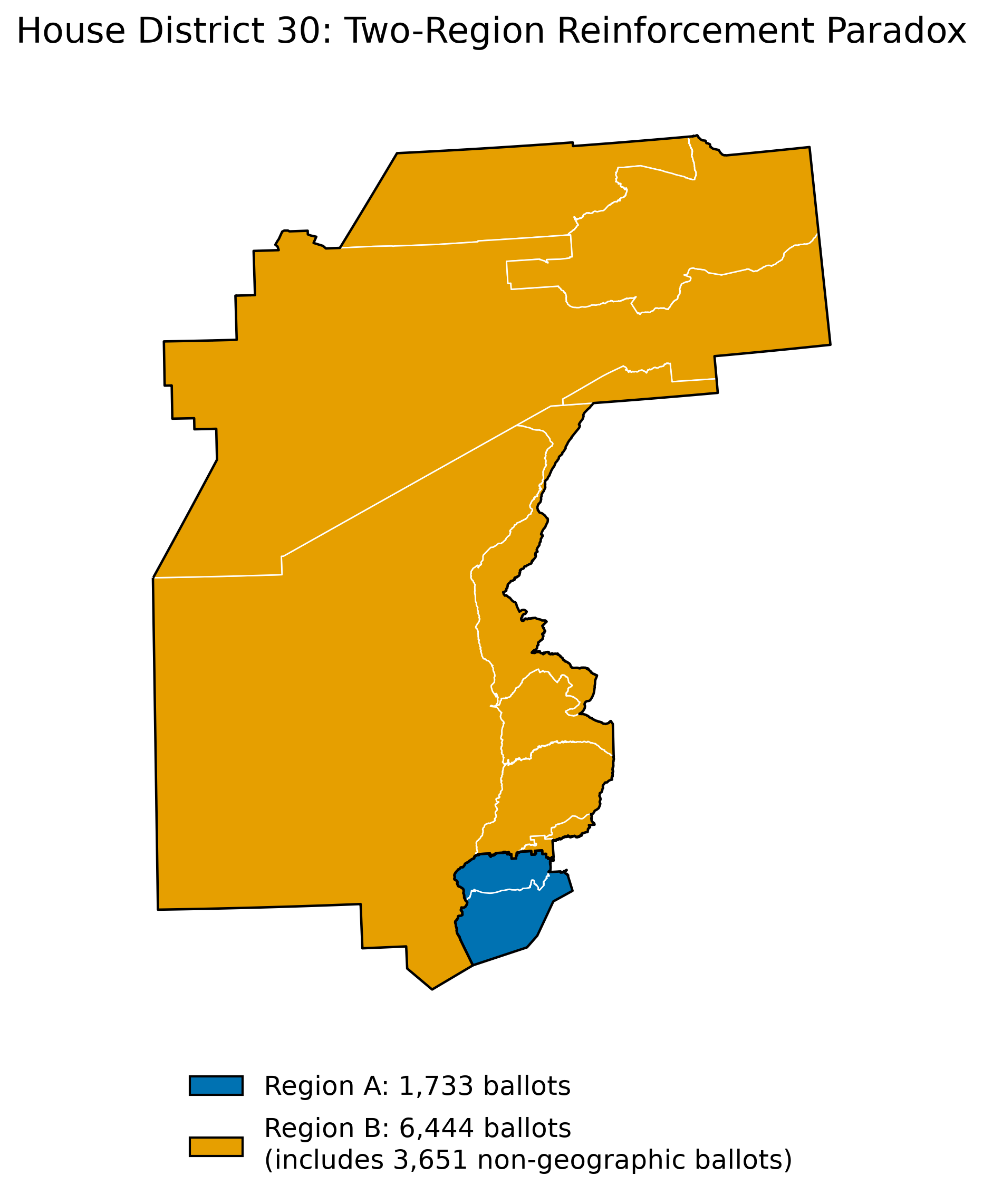}    &\includegraphics[width=0.49\textwidth]{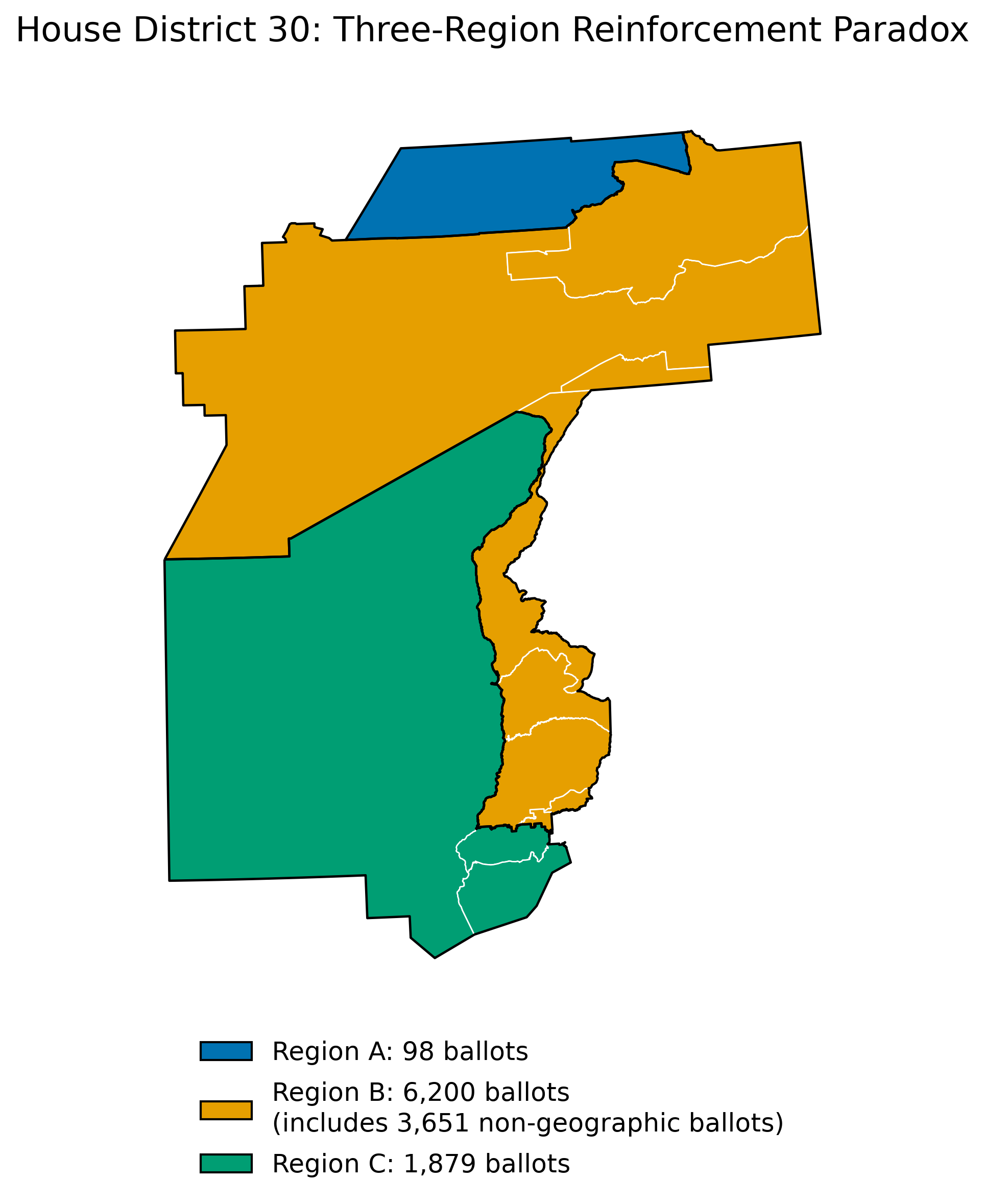}
\end{tabular}
\caption{Two partitions of the electorate in House District 30 illustrating the reinforcement paradox, where each subset in the partition is connected. In both the two-region partition (left) and the three-region partition (right), McCabe 
wins the election in each region when its ballots are tabulated independently, yet Massie wins when all ballots are combined.  In both partitions, Region B includes all non-geographic ballots.}
\label{fig:reinforcement_D30}
\end{figure}

This election demonstrated a reinforcement paradox via several different partitions of the electorate; the two most interesting we found are shown in Table \ref{tab:alaska2026hd30} beneath the actual preference profile, and in Figure \ref{fig:reinforcement_D30} (Appendix A). In the first 
instance of the paradox, Region $A$ consists of the Big Lake and Knik Goose Bay No. 4 precincts, while Region $B$ consists of the remaining precincts and all non-geographic ballots.  In the second instance, Region $A$ consists of the Anderson/Clear precinct, Region $C$ consists of the Big Lake, Knik Goose Bay No. 4, and Trapper Creek precincts, and Region $B$ again consists of the remaining precincts and all non-geographic ballots. In both instances, McCabe wins the election in each region when the ballots are tabulated separately, yet Massie wins when the ballots are combined. The three-region partition is particularly interesting because it illustrates all three possible paths to victory in a three-candidate RCV election: McCabe wins an outright majority in Region $A$ and defeats a different opponent in the final round in each of Regions $B$ and $C$.


\begin{table}
\centering
\small
\setlength{\tabcolsep}{4pt}
\begin{tabular}{lccccccccc}

Num. Voters & 502 & 173 & 1790 & 135 & 1430 & 1128 & 59 & 1800 & 1160 \\
1st & Loomis & Loomis & Loomis & Massie & Massie & Massie & McCabe & McCabe & McCabe \\
2nd & Massie & McCabe & -- & Loomis & McCabe & -- & Loomis & Massie & -- \\
3rd & McCabe & Massie & -- & McCabe & Loomis & -- & Massie & Loomis & -- \\
\hline

\multicolumn{10}{l}{\textit{Two-region partition}} \\
\quad Region A & 60 & 29 & 213 & 28 & 378 & 291 & 18 & 419 & 297 \\
\quad Region B & 442 & 144 & 1577 & 107 & 1052 & 837 & 41 & 1381 & 863 \\
\hline

\multicolumn{10}{l}{\textit{Three-region partition}} \\
\quad Region A & 3 & 1 & 17 & 1 & 8 & 8 & 2 & 22 & 36 \\
\quad Region B & 435 & 138 & 1532 & 102 & 1015 & 810 & 38 & 1333 & 797 \\
\quad Region C & 64 & 34 & 241 & 32 & 407 & 310 & 19 & 445 & 327 \\

\end{tabular}
\caption{The preference profile for the 2026 Alaska House
District 30 election and the subprofiles corresponding to
two partitions exhibiting the reinforcement paradox.
Massie wins the overall election, while McCabe wins each
of the five sub-elections. In both partitions, Region B
includes all non-geographic ballots.
Ballots ranking exactly two candidates are treated as
equivalent to their corresponding complete rankings.}
\label{tab:alaska2026hd30}
\end{table}

If Loomis were able to survive the first round instead of Massie then McCabe would win. This feature of the election gives rise to two other voting paradoxes. Some of McCabe's supporters could have secured his election by ranking Loomis first instead: if anywhere from 229 to 325 ballots (2.8\% to 4.0\% of the electorate) of the form McCabe$>$Massie$>$Loomis are changed to Loomis$>$McCabe$>$Massie, then Massie is eliminated in the first round and McCabe wins the election, illustrating a violation of favorite betrayal. Similarly, McCabe could have benefited from the participation of additional voters who rank him last. If anywhere from 229 to 1848 ballots of the form Loomis$>$Massie$>$McCabe are added to the election, then, assuming no ties, McCabe wins, demonstrating a negative participation paradox. In both instances, McCabe benefits from an increase in first-place support for Loomis.

Although these paradoxes require hypothetical changes to the expressed preferences or composition of the electorate, the narrow margin of victory also raises the question of whether errors on the ballots actually cast could have affected the outcome. The election contains eight overvote errors involving McCabe, and if these errors are resolved in his favor, he wins the election by two votes. Unlike the previous outcomes described above, this demonstration of an overvote winner change does not depend on changing the order of elimination of the candidates. 

\subsection{Sub-election examples}\label{Sub-ElectionExamples}

In this final subsection we present two noteworthy sub-elections. A third example is given in Appendix B; this example is notable for demonstrating a no-show paradox in an interesting way.\vspace{.1 in}

\begin{example}\label{example:HD_23_absentee}\textbf{House District 23 Absentee Ballots}. The House District 23 election contained the candidates Jamie Allard (Rep), Jim Arlington (Dem), Lee Hammermeister (Dem), and Ruby Jones (Rep). A preference profile for just the absentee ballots is shown in Table \ref{tab:D23_absentee}, after eliminating Hammermeister (who received the fewest first-place votes in this group). This sub-election is interesting because it exhibits a Condorcet top cycle: Arlington defeats Allard 822 votes to 736, Allard defeats Jones 650 votes to 624, and Jones defeats Arlington 733 votes to 697. In an RCV tabulation, the initial first-place vote totals are 612 for Allard, 680 for Arlington, and 385 for Jones. Thus, Jones is eliminated, 124 ballots transfer to Allard, 142 ballots transfer to Arlington, and 119 ballots exhaust. Arlington wins the final round of the sub-election 822 votes to 736. A noteworthy feature of this sub-election is that it contains a Condorcet top cycle despite the substantial disparity in first-place vote totals: Jones receives only 23.0\% of the first-place votes, compared to 36.5\% for Allard and 40.5\% for Arlington.

\begin{table}
{\small
\begin{tabular}{c|ccccccccc}
\hline
Num. voters & 17 & 348 & 247 & 38 & 239 & 403 & 124 & 142 & 119 \\
\hline
1st & Allard & Allard & Allard & Arlington & Arlington & Arlington & Jones & Jones & Jones \\
2nd & Arlington & Jones & -- & Allard & Jones & -- & Allard & Arlington & -- \\
3rd & Jones & Arlington & -- & Jones & Allard & -- & Arlington & Allard & -- \\
\hline
\end{tabular}
}
\caption{The reduced preference profile for absentee ballots
in the House District 23 election, obtained by eliminating
Hammermeister.}
\label{tab:D23_absentee}
\end{table}

The existence of a Condorcet top cycle in this sub-election is particularly interesting because the only two previously documented single-winner RCV elections with a Condorcet top cycle exhibit both upward and downward monotonicity paradoxes \cite{GrahamSquireMcCune2023}. Neither type of monotonicity paradox is possible in the reduced profile in Table \ref{tab:D23_absentee}. For an upward monotonicity paradox to occur, raising Arlington on some ballots must cause Allard to be eliminated before Jones, since raising Arlington cannot worsen his performance in a head-to-head contest against Allard. However, accomplishing this requires moving at least 228 first-place votes from Allard to Arlington, thereby giving Arlington an outright majority of first-place votes. A downward monotonicity paradox is similarly impossible. Lowering Jones cannot prevent her elimination, and lowering Allard cannot cause Arlington to be eliminated before both Allard and Jones, since Arlington initially has more first-place votes than either candidate. Thus, despite the existence of a Condorcet top cycle, the disparity in first-place vote totals precludes both types of monotonicity paradoxes.

\vspace{.1 in}
\end{example}

\begin{example}\label{example:HD37}
\textbf{House District 37, Precincts Ekwok, King Salmon, and Levelock}. The House district 37 election contained the candidates Mark Smith (Und), Evelynn Trefon (Dem), Brenda Wilson (Rep), and Cade Woods (Und).  In the actual election Woods received relatively few first-place votes and is eliminated first. Table \ref{tab:D37_union} shows the preference profile for the ballots from the precincts of Ekwok, King Salmon, and Levelock, after eliminating Woods. In this sub-election Smith is the Condorcet winner, defeating Trefon 61 votes to 54 and Wilson 64 votes to 52. However, the initial first-place vote totals are 47 for Smith, 53 for Trefon, and 51 for Wilson. Thus, Smith is eliminated in the first round, eight ballots transfer to Trefon, twelve ballots transfer to Wilson, and 27 ballots exhaust. Wilson wins in the final round 63 votes to 61.

The reduced profile exhibits an upward monotonicity paradox. If seven ballots that rank only Trefon are changed to ballots of the form Wilson$>$Trefon, then the first-place vote totals for Smith, Trefon, and Wilson become 47, 46, and 58, respectively. Trefon is now eliminated first, and Smith defeats Wilson in the final round 64 votes to 59. Thus, increasing Wilson's first-place support causes Wilson to lose.

The reduced profile also exhibits a no-show paradox. If seven ballots of the form Trefon$>$Smith$>$Wilson are removed from the profile, then Trefon is eliminated first with 46 first-place votes, and Smith defeats Wilson in the final round 57 votes to 52. Since these seven voters prefer Smith to Wilson, they would have obtained a preferable outcome by abstaining.

We note that the full profile containing all four candidates also demonstrates these paradoxes, using ballots similar to what is described above.

\begin{table}
{\small
\begin{tabular}{c|ccccccccc}
\hline
Num. voters & 8 & 12 & 27 & 17 & 1 & 35 & 14 & 1 & 36 \\
\hline
1st & Smith & Smith & Smith & Trefon & Trefon & Trefon & Wilson & Wilson & Wilson \\
2nd & Trefon & Wilson & -- & Smith & Wilson & -- & Smith & Trefon & -- \\
3rd & Wilson & Trefon & -- & Wilson & Smith & -- & Trefon & Smith & -- \\
\hline
\end{tabular}
}
\caption{The reduced preference profile for the union of the Ekwok, King Salmon, and Levelock precincts in House District 37, obtained by eliminating Woods.}
\label{tab:D37_union}
\end{table}
\end{example}

\begin{figure}[H]
    \includegraphics[width=\textwidth]{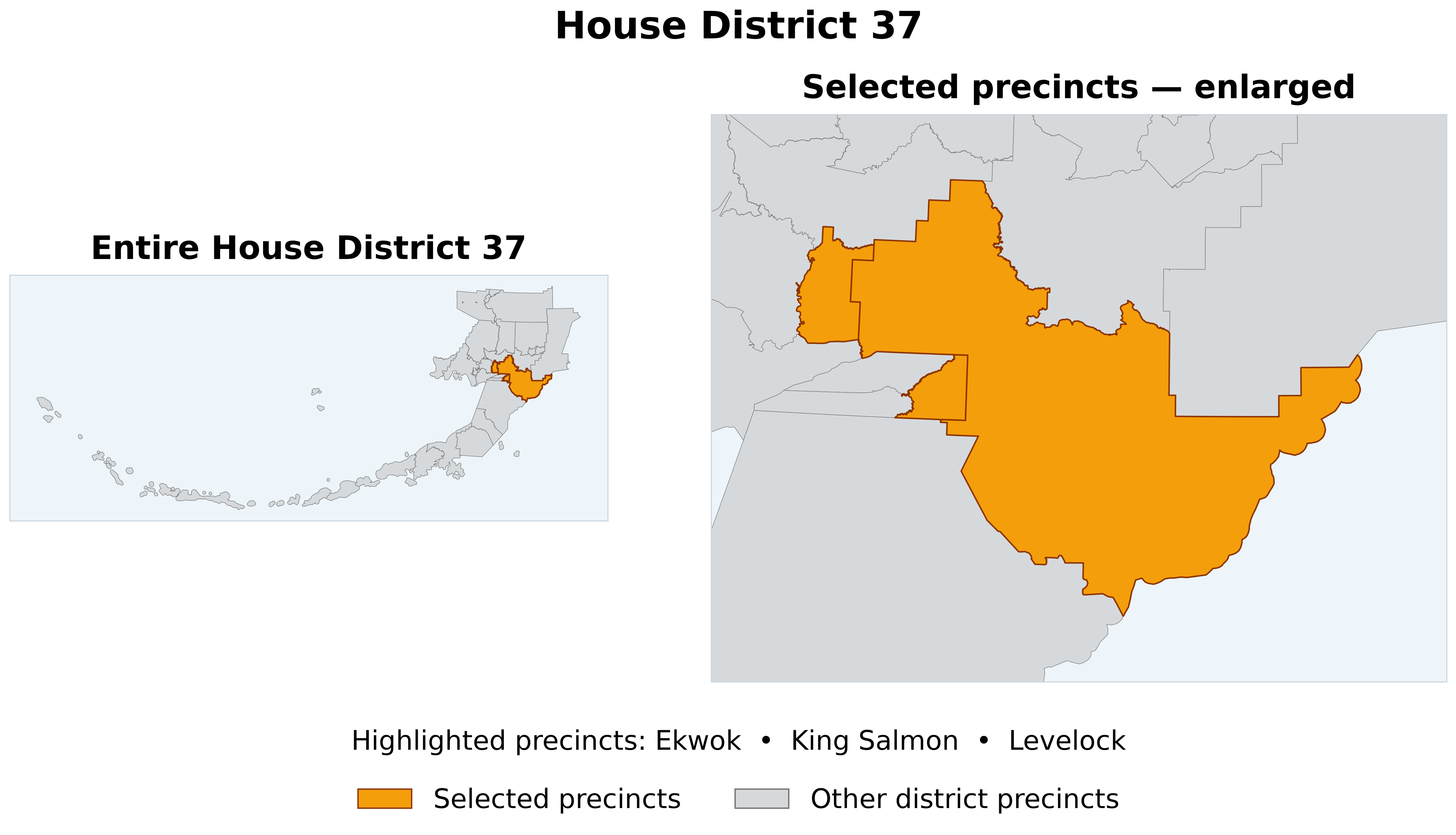}
    \caption{The geographic region corresponding to the preference profile in Table \ref{tab:D37_union}.}
    \label{fig:D37_union}
\end{figure}

\section{Ballot Truncation and Mismarking}\label{sec:ballot_truncation_mismarking}

Much of classical social choice theory assumes that voters submit complete rankings of the candidates and fill out their ballots without errors. As we have already seen, this idealized situation is not reflected in the 2026 Alaska elections (Figure \ref{fig:bullet_voting} in Appendix A shows very high levels of bullet voting in these elections). The differences between theory and practice are worth investigating both because they can affect the extent to which the theoretical properties of a voting method manifest themselves in practice and because the manner in which voters fill out their ballots may itself provide information about their attitudes and behavior.

In this section we investigate several aspects of ballot marking behavior in the Alaska elections. In Section \ref{sec:bullet_vote_extension} we examine the extent to which the prevalence of bullet voting contributes to the rarity of voting paradoxes observed in Section \ref{sec:results}. In Section \ref{sec:bullet_voting_attitudes} we investigate the relationship between bullet voting and voters' attitudes toward RCV. Section \ref{sec:functionally_complete_vs_actually_complete} examines an interesting distinction between two types of ballots that are mathematically equivalent for tabulation purposes but whose voters exhibit substantially different voting behavior. Finally, in Section \ref{sec:ballot_mismarking} we investigate the extent to which so-called ballot ``mismarking'' is a consistent behavior across ranked-choice contests, how it varies with geography and voters' partisan preferences, and whether it is associated with reduced participation in the non-RCV contests in the same election.

\subsection{Extending bullet votes to ballots of length two}\label{sec:bullet_vote_extension}

We use two methods for turning bullet votes into ballots of length two. For simplicity, we apply each method only to cleaned profiles, profiles obtained by processing ballots as done by the Alaska Division of Elections prior to tabulation. Since we are interested primarily in the role of bullet votes, we do not attempt to infer the third-ranked preference of a bullet voter (the distinction between extending to length two and extending further of course disappears for three-candidate elections).

\begin{itemize}
\item \textbf{Geographic proportional extension.}
For each candidate $A$, we distribute bullet votes for $A$ among ballots of the form $A>B$ in proportion to the 
observed second-place preferences of voters in the same precinct who rank $A$ first. When such information is 
unavailable, we use the corresponding distribution from the state House district, state Senate district, or entire electorate, in that order. We use Hamilton's apportionment method to convert the proportional allocations into integer ballot counts.

For example, if there are 10 bullet votes for $A$ at a precinct where there are 5 ballots of the form $A>B>\cdots$, 15 ballots of the form $A>C>\cdots$, and 20 ballots of the form $A>D>\cdots$, then the proportional allocation of second-place rankings to the 10 bullet votes is $(1.25,3.75,5)$ for candidates $B$, $C$, and $D$, respectively. Applying Hamilton's method yields 1 ballot of the form $A>B$, 4 ballots of the form $A>C$, and 5 ballots of the form $A>D$.

\item \textbf{Multinomial logistic regression model.}
For each election and each candidate $A$, we train a 
multinomial logistic regression model using the ballots 
that rank $A$ first and at least one other candidate. 
The response variable is the second-ranked candidate, 
and the explanatory variables are the voter's precinct 
and first-ranked candidates in the U.S. Senate, U.S. House, 
and gubernatorial elections (excluding the election under 
consideration). All explanatory variables are categorical 
and are one-hot encoded. We then apply the fitted model 
to each voter who bullet votes for $A$, obtaining a 
probability distribution over the possible second-place 
candidates. We sum these probabilities within each 
combination of precinct portion and counting group to 
obtain the expected number of ballots of each type, 
and use Hamilton's method to convert these expected 
counts into integer ballot counts.

\end{itemize}

The motivation for considering two models is that the 
geographic proportional model provides arguably the simplest approach to extending bullet votes, whereas the multinomial 
model takes advantage of the additional information available in the cast vote records, particularly the ability to observe individual voting behavior across multiple contests. By considering both models, we can assess the extent to which our findings are sensitive to the choice of ballot extension procedure. 

We emphasize that we do not claim either model accurately captures voters' latent preferences. In particular, some bullet voters may be truly indifferent about the unranked candidates on their ballots. We view these two models as reasonable attempts to infer how preference profiles might look if there were no bullet votes.

The results are shown in Tables \ref{tab:alaska_paradoxes_hamilton} and \ref{tab:alaska_paradoxes_multinomial}. In contrast to Table \ref{tab:alaska_paradoxes}, the tables omit violations of bullet vote independence because the profiles do not have bullet votes. Furthermore, since we use only cleaned preference profiles, we omit overvote winner changes. These tables also show the number of elections in which the RCV winner changes after extending bullet votes.

\begin{table}[htbp]
\centering
\begin{tabular}{lrrr}
\hline
& Full elections & Individual units & Unions of units \\
Outcome
& $(N=21)$ & $(N=2{,}163)$ & $(N=44{,}038)$ \\
\hline
Condorcet top cycle           & 0 & 8  & 89 \\
RCV $\neq$ Condorcet           & 1 & 31 & 480 \\
Spoiler effect                & 1 & 40 & 569 \\
Upward monotonicity paradox   & 0 & 20 & 127 \\
Downward monotonicity paradox & 0 & 3  & 40 \\
No-show paradox               & 0 & 7  & 64 \\
Negative participation paradox& 3 & 41 & 316 \\
Favorite betrayal             & 2 & 51 & 748 \\
Reinforcement paradox & 0 & $-$ & $-$\\
\hline
RCV outcome change & 1 & 80 & 1177 \\
No majority candidate & 13 & 684 & 14,509 \\
\hline
\end{tabular}
\caption{Social choice outcomes after geographic proportional extension of bullet votes.}
\label{tab:alaska_paradoxes_hamilton}
\end{table}

\begin{table}[htbp]
\centering
\begin{tabular}{lrrr}
\hline
& Full elections & Individual units & Unions of units \\
Outcome
& $(N=21)$ & $(N=2{,}163)$ & $(N=44{,}038)$ \\
\hline
Condorcet top cycle           & 0 & 3  & 65 \\
RCV $\neq$ Condorcet          & 1 & 32 & 482 \\
Spoiler effect                & 1 & 35 & 554 \\
Upward monotonicity paradox   & 0 & 17 & 133 \\
Downward monotonicity paradox & 0 & 1  & 29 \\
No-show paradox               & 0 & 8  & 58 \\
Negative participation paradox & 3 & 32 & 285 \\
Favorite betrayal             & 2 & 45 & 703 \\
Reinforcement paradox & 0 & $-$ & $-$\\
\hline
RCV outcome change & 1 & 77 & 1174 \\
No majority candidate & 13 & 684 & 14,509 \\
\hline
\end{tabular}
\caption{Social choice outcomes after extension of bullet votes by multinomial logistic regression.}
\label{tab:alaska_paradoxes_multinomial}
\end{table}

Perhaps the most noteworthy feature of the results in Tables \ref{tab:alaska_paradoxes_hamilton} and \ref{tab:alaska_paradoxes_multinomial} is their similarity. Even though the multinomial model uses considerably more information about individual voters than the geographic proportional model, the two models produce similar aggregate results and identical results with respect to the phenomena exhibited by the 21 full elections. Thus, our main findings do not appear to be particularly sensitive to the choice of ballot extension procedure. Of course, other bullet vote extension models are reasonable, and may produce substantially different results.

Comparing these results with those in Table \ref{tab:alaska_paradoxes}, extending bullet votes substantially increases the frequency of several of the phenomena under consideration. For example, among unions of geographic units, the number of instances in which RCV fails to elect the Condorcet winner increases by a factor of approximately 32 under both models, while the number of spoiler effects increases by a factor of more than eight. The former finding is consistent with the findings of \cite{McCuneEtAl2026} where the authors, using preference profiles constructed from Cooperative Election Study data, find that in generated profiles that resemble real-world data, the Condorcet winner when using full ballots often is not the Condorcet winner once realistic truncation is introduced. Furthermore, as the amount of ballot truncation increases, RCV tends to elect the Condorcet winner (as expressed through the truncated preferences) more frequently. 

Not all phenomena are affected by ballot extension in the same way. For example, the geographically-based reinforcement paradox in House District 30 disappears, and no new such paradoxes arise.  Interestingly, although negative participation paradoxes are considerably more common than violations of favorite betrayal in the original profiles, this relationship is reversed under both ballot extension procedures. Even though the numbers of instances tend to experience large relative increases, the various voting paradoxes remain relatively rare even after extending bullet votes. Finally, creating longer ballots changes the RCV winner in a non-trivial number of elections. For the geographic proportional model, the winner changes in 7.7\% of full elections with no majority candidate, 11.7\% of individual unit sub-elections with no majority candidate, and 8.1\% of sub-elections obtained from unions with no majority candidate.

With respect to the full elections, under both models the House District 30 election discussed in Section \ref{sec:House_D30_analysis} continues to exhibit a negative participation paradox and a violation of favorite betrayal. Negative participation paradoxes also arise in the House District 28 and 29 elections, while the House District 23 election now exhibits a violation of favorite betrayal, a spoiler effect, and a failure to elect the Condorcet winner. The only full election for which the RCV winner changes under either model is the House District 28 election, where Moore wins instead of Wright. We examine how paradoxes arise due to ballot extension in the  House District 23 election in the following example.
\begin{table}
\centering
\small
\setlength{\tabcolsep}{4pt}
\begin{tabular}{c|ccccccccc}
\hline
Original
  & 118 & 1686 & 1558
  & 200 & 956 & 1688
  & 813 & 703 & 823 \\
Geo. Prop.
  & 189 & 3105 & 84
  & 238 & 1266 & 1488
  & 1223 & 1003 & 144 \\
Multinomial
  & 196 & 3099 & 83
  & 247 & 1271 & 1474
  & 1262 & 968 & 140 \\
\hline
1st
  & Allard & Allard & Allard
  & Arlington & Arlington & Arlington
  & Jones & Jones & Jones \\
2nd
  & Arlington & Jones & --
  & Allard & Jones & --
  & Allard & Arlington & -- \\
3rd
  & Jones & Arlington & --
  & Jones & Allard & --
  & Arlington & Allard & -- \\
\hline
\end{tabular}
\caption{Preference profiles for the House District 23
election before and after extending bullet votes to length two, with Hammermeister removed from all ballots.}
\label{tab:house23completion}
\end{table}

\begin{example}
The preference profile for the House District 23 original election, the modified profile after applying the geographic proportional model, and the modified profile after applying the multinomial logistic regression model are shown in Table \ref{tab:house23completion}. To make the table compact, we eliminate Hammermeister (who received the fewest first-place votes) from the ballots. Thus, even though the profiles shown in Table \ref{tab:house23completion} contain bullet votes, the two full modified profiles do not because of the presence of Hammermeister.

As can be seen in the profiles, the ballots which rank at least two candidates suggest that Democratic voters (those who rank Arlington or Hammermeister first) tend to view Jones as ``ideologically closer'' to them than Allard, who is the RCV and Condorcet winner in the original election. After extending bullet votes, enough Democratic-leaning voters rank Jones second that she becomes the Condorcet winner, although Allard remains the RCV winner under both models. This example illustrates a difficulty with empirical investigations of how often a voting method chooses the Condorcet winner, a point raised by \cite{ParsonsHutchinson2025}. The Condorcet winner as determined by the preferences expressed on the ballots need not be the Condorcet winner with respect to the latent preferences of the electorate. If the unexpressed preferences of bullet voters in this election resemble the expressed preferences of voters who rank multiple candidates, then it is plausible that Jones, rather than Allard, is the Condorcet winner with respect to the underlying preferences of the electorate. Thus, the prevalence of ballot truncation in real-world RCV elections complicates the interpretation of empirical estimates of the Condorcet efficiency of RCV.

Both modified profiles also exhibit a spoiler effect and a violation of favorite betrayal, neither of which occurs in the original profile. To see how these  arise, note that removing Arlington from either of the modified profiles in Table \ref{tab:house23completion} causes Jones to defeat Allard, demonstrating that Arlington is a spoiler candidate. Furthermore, if 312 voters who cast ballots of the form Arlington$>$Jones$>$Allard instead cast ballots of the form Jones$>$Arlington$>$Allard, then Arlington is eliminated before Jones and Jones defeats Allard, demonstrating a violation of favorite betrayal.


\end{example}

\subsection{Bullet voting and attitudes towards RCV}\label{sec:bullet_voting_attitudes}

As previously stated in Section \ref{sec:US_Senate_analysis}, the rates of bullet votes in these elections tend to be quite large  (recall Figure \ref{fig:bullet_voting} in Appendix A). Why do so many Alaskan voters cast a ballot that is maximally truncated, refusing to meaningfully engage with the ranked ballot? One possible explanation is that some voters engage in bullet voting as a form of protest against the voting method itself. Given the political context in Alaska described above, this explanation is \emph{a priori} plausible. This hypothesis has been articulated in the literature: for example, the authors of \cite{PettigrewRadley2026} state, ``In the context of RCV, a voter may protest the RCV system overall by only selecting a first-choice candidate and not utilizing the remaining rankings.'' However, without direct information about individual voters' attitudes toward RCV, it is difficult to disentangle the relationship between bullet voting and opposition to RCV from the relationship between bullet voting and preferences towards candidates. The inclusion of a ballot measure concerning the repeal of RCV in the 2026 Alaska general election provides an unusual opportunity to investigate this hypothesis more directly. As a means of assessing the plausibility of the RCV protest hypothesis, in this section we examine the question: Are voters who oppose RCV more likely to bullet vote? 

\begin{figure}
\includegraphics[width=\textwidth]{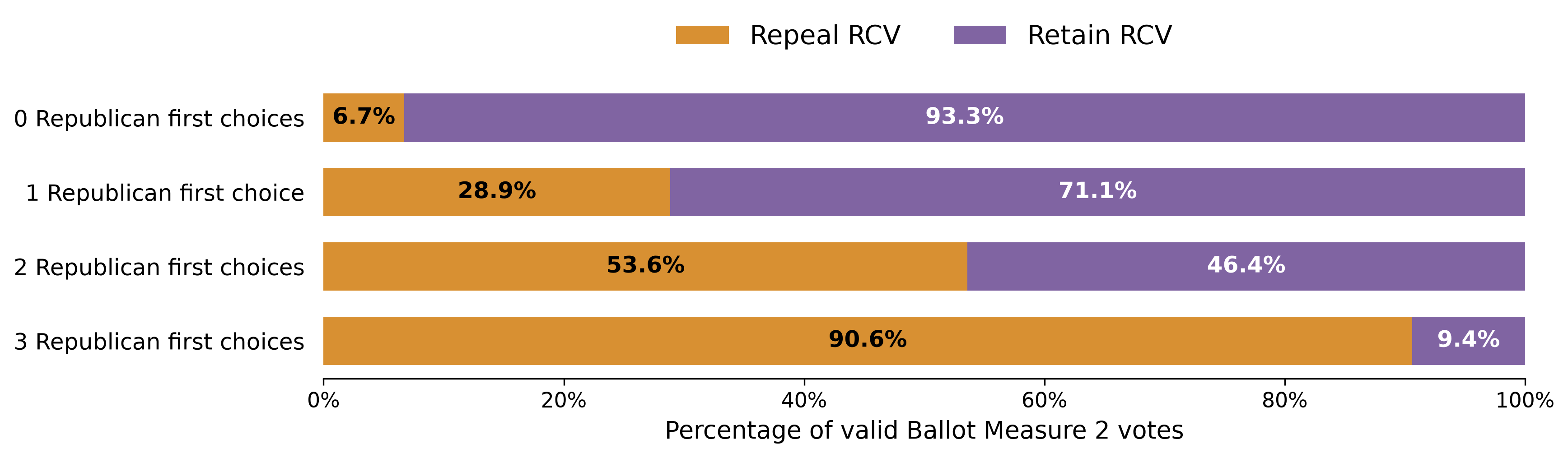}
\caption{The percentage of voters who support repealing or retaining RCV, separated by the number of Republicans ranked first in the three statewide races.}
\label{bm2_partisan_preferences}
\end{figure}

Before providing our analysis of this question, we note the Alaskan context presents several challenges to a clean analysis. First, attitudes towards RCV are highly polarized along party lines. This can clearly be seen in Figure \ref{bm2_partisan_preferences}, which shows the percentage of Ballot Measure 2 participants who voted in favor of repeal as a function of the number of Republican candidates they ranked first across the three statewide elections. Support for repeal increases monotonically from 6.7\% among voters who ranked no Republicans first to 90.6\% among voters who ranked Republicans first in all three elections. Furthermore, many races feature multiple Republican candidates but only one non-Republican candidate. Thus, it is possible that a Democratic-leaning voter who supports RCV might frequently bullet vote simply because they do not like any Republican candidate. We try to account for these partisan dynamics in our analysis, and our work is descriptive and exploratory rather than attempting to isolate a causal effect. Finally, we acknowledge that Ballot Measure 2 asks about repealing RCV and also open primaries and campaign disclosures, and thus we cannot know with certainty if a voter who votes Yes (for repeal) is against RCV: it is possible that some voters do not mind RCV but are against open primaries, for example.

For our analysis, we use a strict definition of ``bullet vote'' to disentangle these results from those about ballot errors or ``mismarks.'' That is, a bullet vote is a ballot of the form $A>$blank$>\dots$ or blank$>A>$blank$>\dots$. For example, ballots of the form $A>A>$blank$>\dots$ or $A>$blank$>A>$overvote are excluded because, even though the cleaned version of them are bullet votes, the raw ballot shows a mismarked ballot rather than a ``pure'' bullet vote. There are relatively few such mismarked ballots compared to the large number of bullet votes.

We begin with an examination of individual elections. For each of the 21 races, we partition voters according to their first-choice candidate and, within each group, compare the bullet voting rates of voters who voted in favor of repeal and voters who voted against repeal. We restrict our analysis to voters who cast a valid vote on Ballot Measure 2 and whose ballot in the election under consideration is classifiable as either a bullet vote or a ballot ranking multiple candidates. Figure \ref{fig:bm2_candidate_differences} in Appendix A displays the differences in these bullet voting rates (repeal RCV minus keep RCV) for each candidate in each election. As an example of how to interpret Figure \ref{fig:bm2_candidate_differences}, consider voters who ranked Kreiss-Tomkins/Johnson first in the gubernatorial election. Of the 12,891 such voters included in our analysis who voted in favor of repeal, 8,571 (66.49\%) bullet voted in the gubernatorial election. Of the 124,028 such voters who voted against repeal, 93,111 (75.07\%) bullet voted. The corresponding bar in the figure thus has a value of $66.49-75.07=-8.58$ percentage points, indicating that bullet voting was more prevalent among supporters of RCV within this group of voters who ranked Kreiss-Tomkins/Johnson in first.

At the level of individual elections, there is no consistent association between bullet voting and voting to repeal RCV. For many elections, voters who vote to retain RCV are more likely to bullet vote than voters who vote to repeal RCV, for example. Interestingly, this pattern holds for all four candidates in the gubernatorial election, whereas the reverse pattern holds for all four candidates in the U.S. Senate election.

If some voters choose to bullet vote as a way to protest RCV, we might expect to see this behavior manifest across multiple contests. Thus, we next examine the relationship between opposition to RCV and what we call \emph{consistent bullet voting}. We define a consistent bullet voter to be a voter who bullet votes in all three statewide elections. We restrict our analysis to the 260,635 voters who cast a valid vote on Ballot Measure 2 and whose ballot in each of the three statewide elections is classifiable as either a bullet vote or a ballot ranking multiple candidates. Of the 120,192 such voters who voted in favor of repeal, 34,111 (28.4\%) were consistent bullet voters. Of the 140,443 such voters who voted to retain RCV, 56,511 (40.2\%) were consistent bullet voters. At face value, this finding seems to provide strong evidence against the RCV protest hypothesis.

However, given the partisan dynamics described above, these aggregate percentages might obscure important differences in voting behavior among voters with different partisan preferences. Thus, we partition the 260,635 voters into four groups according to the number of Republican candidates they ranked first across the three statewide elections. Within each group, we compare the rates of consistent bullet voting among voters who support and oppose repeal. The results are displayed in Table \ref{tab:partisan_consistent}. Interestingly, among voters who ranked zero, one, or two Republican candidates first, consistent bullet voting is more prevalent among repeal supporters, with differences of 9.7, 6.2, and 6.9 percentage points, respectively. However, among voters who ranked Republican candidates first in all three elections, consistent bullet voting is more prevalent among retention supporters, with a difference of 6.8 percentage points. Thus, the direction of the association between opposition to RCV and consistent bullet voting depends on voters' partisan first-choice preferences.

\begin{table}
\centering
\small
\setlength{\tabcolsep}{4pt}
\begin{tabular}{c|ccc|ccc|c}
\hline
& \multicolumn{3}{c|}{\textbf{Oppose RCV}}
& \multicolumn{3}{c|}{\textbf{Support RCV}}
& \\
Republican & Total & Consistent & & Total & Consistent & & Difference \\
first choices & voters & bullet & Rate & voters & bullet & Rate & (pp) \\
\hline
0 & 8,074 & 4,180 & 51.8\%
  & 115,044 & 48,394 & 42.1\% & $+9.7$ \\
1 & 3,346 & 1,288 & 38.5\%
  & 8,296 & 2,683 & 32.3\% & $+6.2$ \\
2 & 7,686 & 2,919 & 38.0\%
  & 6,677 & 2,072 & 31.0\% & $+6.9$ \\
3 & 101,086 & 25,724 & 25.4\%
  & 10,426 & 3,362 & 32.2\% & $-6.8$ \\
\hline
Overall & 120,192 & 34,111 & 28.4\%
        & 140,443 & 56,511 & 40.2\% & $-11.9$ \\
\hline
\end{tabular}
\caption{Consistent bullet voting rates among voters who
oppose and support RCV, grouped by the number of Republican
candidates ranked first across the three statewide elections.
The analysis includes only voters who cast a valid vote on
Ballot Measure 2 and whose ballot in each statewide election
is classifiable as either a bullet vote or a ballot ranking
multiple candidates. Differences are calculated as the rate
among repeal supporters minus the rate among retention
supporters, before rounding.}
\label{tab:partisan_consistent}
\end{table}

Of course, the number of Republican candidates a voter ranks first is a crude proxy for the voter's political preferences. Two voters who rank the same number of Republican candidates first across the three statewide elections may have substantially different political preferences. Thus, we refine the above analysis by partitioning voters according to their exact combination of first-choice candidates across the three statewide elections. Within each group, we again compare the rates of consistent bullet voting among repeal and retention supporters. We restrict our attention to the 12 first-choice combinations containing at least 1,000 voters; the results are shown in Figure \ref{fig:statewide_joint_differences} in Appendix A. The results reinforce the pattern observed in Table \ref{tab:partisan_consistent}: consistent bullet voting is more prevalent among retention supporters for each of the three combinations consisting exclusively of Republican candidates, whereas the reverse holds for every other combination. Thus, the relationship between opposition to RCV and consistent bullet voting differs systematically depending on whether voters exclusively support Republican candidates across the three statewide elections, and this pattern persists even when we account for more fine-grained differences in first-choice preferences.

Ultimately, these findings provide mixed evidence for the hypothesis that voters who oppose RCV are more likely to cast bullet votes as a protest. Although the voting behavior of some groups of voters is consistent with this hypothesis, the opposite pattern holds among voters who rank Republican candidates first in all three statewide elections. Of course, our analysis cannot establish the motivations of individual bullet voters, and we cannot entirely disentangle voters' attitudes towards RCV from their attitudes towards open primaries. Perhaps the strongest evidence for the bullet protest hypothesis comes from the elections in Senate District S and House Districts 23, 29, and 37, in which the ideological composition of the candidate sets arguably provides voters on both sides of the partisan divide with  appealing opportunities to rank multiple candidates. Across these four elections, bullet voting is more prevalent among repeal supporters for 13 of the 16 first-choice candidate groups (see Figure \ref{fig:bm2_candidate_differences} in Appendix A), with House District 29 accounting for two of the three exceptions (both Republican candidates). Thus, the evidence for the RCV protest hypothesis appears stronger in elections in which partisan preferences might otherwise be less of an impediment to ranking multiple candidates. But these four non-statewide elections alone are not sufficient to justify that voters who oppose RCV cast protest bullet votes.


\subsection{Functionally complete versus actually complete ballots}\label{sec:functionally_complete_vs_actually_complete}

Throughout this article, when presenting preference profiles we combine ballots of the form $A>B$ and $A>B>C$ in three-candidate elections because these ballots are functionally equivalent under RCV and other standard ranked-ballot voting methods. Similarly, in four-candidate elections we combine ballots of the form $A>B>C$ and $A>B>C>D$. We refer to ballots which rank all but one candidate as \emph{functionally complete} and ballots which rank all candidates as \emph{actually complete}.

Although these two types of ballots are mathematically equivalent under RCV (and therefore the social choice analysis would yield the same results if the functionally complete ones were extended to actually complete), the voters who cast them may differ substantially in their political preferences and voting behavior. We first observed evidence of this distinction in our survey work with the Election Competition Center \cite{McCuneSchultzVolic2026}. In particular, survey participants were asked to rate each candidate on a scale from 0 to 100, and the distributions of these ratings often differed considerably between participants who cast functionally complete ballots and those who cast actually complete ballots. Although the Alaska CVR does not provide direct information about how voters feel about individual candidates, it does allow us to investigate whether these two groups of voters exhibit systematically different voting behavior across other contests on the same ballot.

We select five elections for this analysis based on the partisan composition of their candidate sets: House Districts 28, 30, 33, and Senate Districts M and S. See Table \ref{tab:election_overview} for the candidate sets. House Districts 28 and 30 each feature two Republicans and one Democrat, allowing us to compare the voting behavior of voters who rank both Republicans and leave the Democrat unranked with that of voters who rank both Republicans ahead of the Democrat but explicitly rank the Democrat last. Senate District M allows for an analogous comparison in an election with three Republicans and one Democrat. House District 33 provides a variation on this setting, featuring two Republicans and an undeclared candidate rather than a Democrat. Ideally, we would also conduct a corresponding analysis in an election featuring multiple Democratic candidates, but only one such election occurred in this election cycle (House 23). We choose not to include this election because one of the Democratic candidates (Hammermeister) received very little electoral support. Instead we use Senate District S, which features one Democrat and one undeclared candidate, Edgmon, who was formerly a Democrat. Both Edgmon and the Democratic candidate Wassilie Guy received many first-place votes. Because Republican candidates are much more prevalent in Alaskan elections than Democrats, our analysis is necessarily asymmetric with respect to parties. For this analysis we restrict attention to ballots which require no cleaning, since we are interested in the rankings as explicitly expressed by the voters.

For each pair of mathematically equivalent functionally 
and actually complete ballot types, we compare the 
corresponding groups of voters along three dimensions: 
ranking behavior, political preferences, and contest 
participation. For the three statewide RCV elections, 
we compare the rates at which voters submit actually 
complete rankings, cast bullet votes, and rank particular candidates first. We also compare participation rates and voting choices in the three statewide Yes/No elections described in Section \ref{sec:description_of_elections}. These elections provide an interesting contrast: while Ballot Measure 2 directly addresses attitudes toward RCV, Ballot Measure 3 and the retention vote for Justice Pate are ``neutral'' with respect to RCV. For voters in House District 33, we additionally examine voting behavior in the two-candidate Senate District Q election. This allows us to investigate whether the two groups differ in their propensity to rank both candidates when doing so is mathematically redundant under RCV.

To avoid comparisons involving small groups of voters, we exclude a pair of functionally and actually complete ballot types from the analysis if either group contains fewer than 50 voters. For each cross-contest comparison, we test for equality of proportions between the two groups using a two-sided Fisher's exact test. When comparing voting behavior, we restrict attention to voters who participate in the relevant contest; when comparing participation rates, we include all voters in each group. Given the exploratory nature of this analysis, we report unadjusted $p$-values.

Figures \ref{fig:similar_ballot_heatmap_ranking_behavior}--\ref{fig:similar_ballot_heatmap_participation} in Appendix A summarize the results of our analysis. Each row corresponds to a pair of mathematically equivalent ballot types, with the row label indicating the rankings common to both types. For example, the row labeled Wright $>$ Moore corresponds to a comparison between voters who rank only Wright and Moore and voters who additionally rank Kennedy last. Each entry gives the percentage-point difference between the two groups for the indicated variable, calculated by subtracting the percentage for the functionally complete group from that for the actually complete group. Thus, green cells indicate higher percentages among voters who cast actually complete ballots, while purple cells indicate the reverse. The colors of the row labels indicate the 
partisan orientation of the ballot types.

Figure \ref{fig:similar_ballot_heatmap_ranking_behavior} 
demonstrates a consistent and perhaps unsurprising pattern: voters who cast actually complete ballots in one election are much more likely to cast actually complete ballots in other elections. The differences in ballot completion rates are particularly large, exceeding 50 percentage points in nearly every comparison. This pattern persists even in the two-candidate Senate District Q election, where a bullet vote is functionally complete. Thus, the propensity to explicitly rank every candidate appears to be a feature of individual voting behavior that persists across elections, even when ranking additional candidates cannot affect the election outcome.

Perhaps more interesting are the differences in political preferences shown in Figure 
\ref{fig:similar_ballot_heatmap_political_preferences}. 
Among all ten Republican-oriented pairs of ballot types, voters who cast functionally complete ballots are more likely to rank Begich first, less likely to rank Peltola 
or Kreiss-Tomkins/Johnson first, and more likely to support the repeal of RCV. The differences in support for RCV repeal range from 15.6 to 26.9 percentage points. Furthermore, these voters are consistently less likely to support the retention of Justice Pate. The patterns among the Democratic-oriented ballot types are less uniform, but some of these pairs do exhibit substantial differences in voting behavior. The differences in contest participation shown in Figure 
\ref{fig:similar_ballot_heatmap_participation} are generally smaller. However, one particularly interesting pattern emerges: across all 18 pairs of ballot types, voters who cast actually complete ballots are more likely to participate in the judicial retention election, with differences as large as 14.4 percentage points. No similarly consistent pattern emerges for participation in the other contests.

The remaining figures in Appendix A (Figures \ref{fig:house28_kennedy_moore}--\ref{fig:senatem_tilton_berry_vrvilo}) provide more detailed comparisons for each pair of ballot types, including information about the relative sizes of the two groups and the underlying percentages rather than just their differences. 

The main takeaway from this analysis is that voters who cast functionally complete ballots can exhibit significantly different behavior from voters who cast actually complete ballots across many different variables. It is not clear why this is the case, and the CVRs do not provide enough information to make any firm conclusions. One possibility is that voters who cast functionally complete ballots dislike the one unranked candidate so much that the voter refuses to acknowledge that candidate, and may view ranking them (even in last) as ``voting'' for them somehow. Our work with the survey data from the Election Competition Center \cite{McCuneSchultzVolic2026} provides some anecdotal evidence for this hypothesis. For example, in one survey participants were asked to fill out a ranked ballot for a hypothetical election featuring the Texas politicians Cornyn (Rep), Paxton (Rep), and Talarico (Dem). As part of the survey design, participants were required to provide a complete ranking. One participant provided the ranking Talarico$>$Cornyn$>$Paxton, and from other questions in the survey we know this participant disliked Cornyn and Paxton, but did view Cornyn more favorably than Paxton. This person commented, ``I did not like that I had to make a second choice in the vote section $[$of the survey$]$. I would never have voted for Cornyn nor Paxton.'' This participant seems to view providing a  ranking for a candidate as ``voting for'' that candidate in some sense. Several other participants expressed this same sentiment in their comments. This attitude could explain why voters who cast functionally complete ballots leave off the final candidate, and why there are differences between the functionally complete and actually complete ballot groups. Ultimately, these observations call for more research about how voters interact with and understand ranked ballots.

\subsection{Ballot mismarking}\label{sec:ballot_mismarking}

In addition to truncating their ballots, voters in ranked-choice elections sometimes mark their ballots in ways that do not correspond to a well-defined ranking of the candidates. Following \cite{PettigrewRadley2026}, we distinguish between three types of ballot \emph{mismarks}:

\begin{itemize}
\item \textbf{Overvote}: A voter assigns the same rank to two or more candidates.
\vspace{-6pt}
\item \textbf{Overrank}: A voter assigns multiple ranks to the same candidate.
\vspace{-6pt}
\item \textbf{Skip}: A voter leaves a ranking blank but marks a subsequent ranking.
\end{itemize}
Note that these three types of mismarks are not mutually exclusive. Furthermore, a mismarked ballot need not be invalidated during tabulation. For example, an overrank ballot of the form $A>A>A>$blank is interpreted as a bullet vote for $A$ by the Alaska election software and is counted in the election.

We use the Alaska CVRs to investigate three questions concerning ballot mismarking. First, to what extent is mismarking a consistent behavior across ranked-choice elections, and how does this consistency vary by type of mismark? Second, is there an association between ballot mismarking and partisan orientation? Third, are voters who mismark their ranked-choice ballots less likely to participate in non-ranked-choice elections? The third question is motivated by the findings of \citet{PettigrewRadley2026}, who document an association between ballot mismarking and down-ballot roll-off in previous Alaska elections and discuss this association in the context of political engagement. In our work, we focus on the statewide elections, measuring participation rates in the Yes/No statewide elections of voters who mismark their ballots in at least one of the statewide RCV elections. Also, note that while the three statewide RCV elections  feature four candidates, voters could rank up to five candidates because voters are given the option to write-in a candidate. Thus, in the Senate election it is possible for a voter to cast a ballot with Peltola ranked 1st, 2nd, 3rd, 4th, and 5th, for example.

Table \ref{tab:mismark_rates} shows the mismarking rates for the three statewide RCV elections. Overranks are the most common type of mismark in all three elections, followed by skips, with overvotes occurring much less frequently. While mismarking rates are relatively low, Table \ref{tab:conditional_mismarking} demonstrates that mismarking is remarkably persistent across elections. For every ordered pair of elections, the mismarking rate in the second election exceeds 50\% among voters who mismark their ballots in the first election, whereas the corresponding rate among voters who properly mark their ballots in the first election is less than 3\%.

\begin{table}
\centering
\begin{tabular}{l|ccc}
\hline
Mismark & Senate & House & Governor \\
\hline
Skip        & 2.67\% & 1.87\% & 1.66\% \\
Overrank    & 2.80\% & 2.26\% & 2.12\% \\
Overvote    & 0.49\% & 0.30\% & 0.38\% \\
\hline
Any mismark & 5.47\% & 4.12\% & 3.84\% \\
\hline
\end{tabular}
\caption{Percentage of (non-blank) ballots exhibiting each type of
mismark in the three statewide RCV contests. The three types
of mismarks are not mutually exclusive.}
\label{tab:mismark_rates}
\end{table}

\begin{table}
\centering
\begin{tabular}{ll|cc}
\hline
& & \multicolumn{2}{c}{Mismarking rate in $B$} \\
Contest $A$ & Contest $B$ 
& Mismarked $A$ & Properly marked $A$ \\
\hline
Senate   & House    & 58.75\% & 0.96\% \\
Senate   & Governor & 51.58\% & 1.09\% \\
\hline
House    & Senate   & 77.87\% & 2.35\% \\
House    & Governor & 66.93\% & 1.14\% \\
\hline
Governor & Senate   & 73.07\% & 2.74\% \\
Governor & House    & 71.61\% & 1.41\% \\
\hline
\end{tabular}
\caption{Percentage of voters who mismark their ballots in
contest $B$, conditional on whether they mismark their ballots
in contest $A$. For each pair of contests, we restrict attention
to voters who cast nonblank ballots in both contests.}
\label{tab:conditional_mismarking}
\end{table}

\begin{figure}
\includegraphics[width=\textwidth]{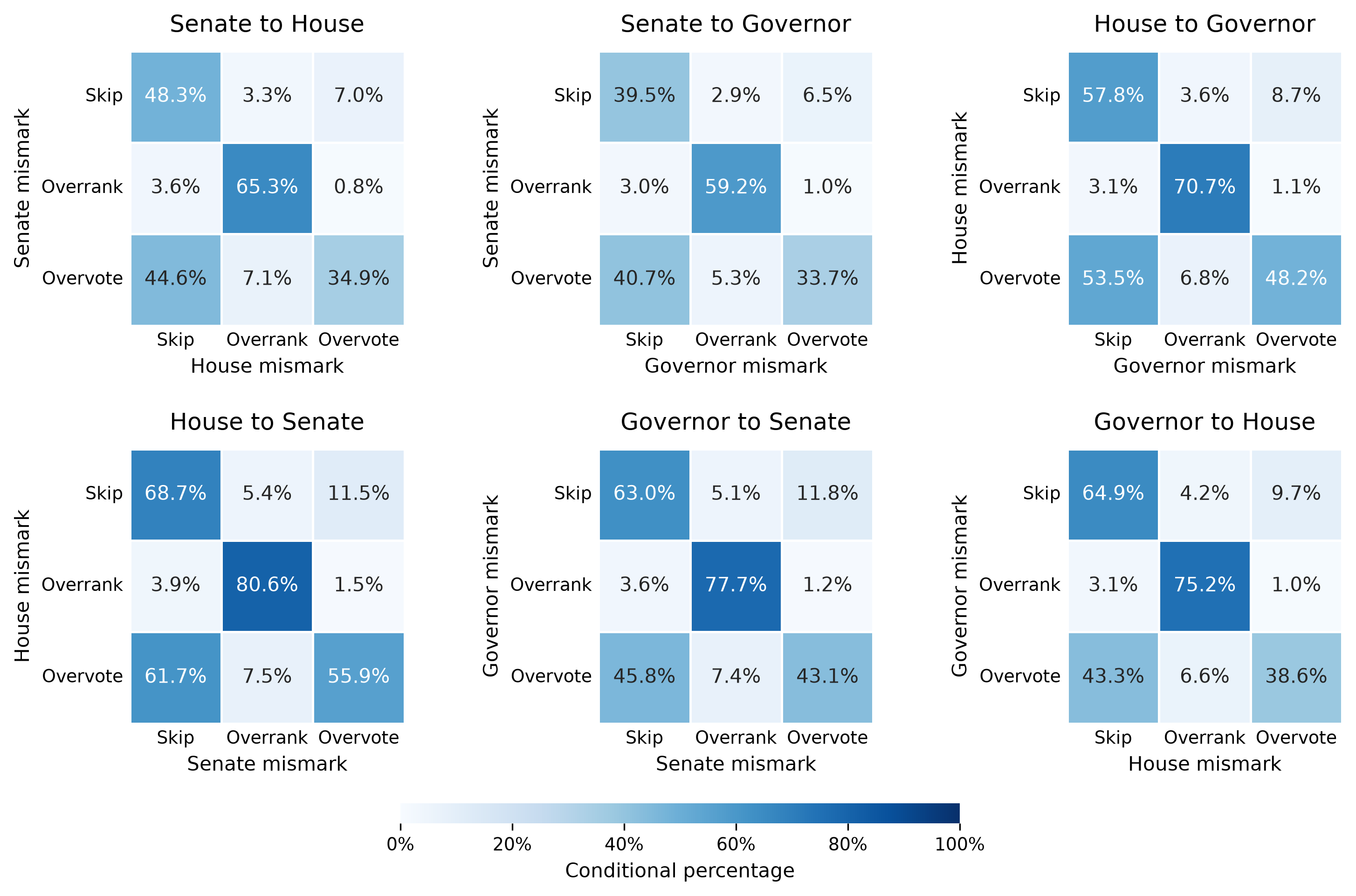}
\caption{Percentage of voters exhibiting each type of mismark
in a second contest (columns), conditional on exhibiting a
particular type of mismark in a first contest (rows).
For each pair of contests, we restrict attention to voters
who cast nonblank ballots in both contests.}
\label{fig:conditional_mismarking_heatmaps}
\end{figure}

The persistence of ballot mismarking is particularly striking when we examine specific ballot marking patterns rather than simply the types of mismarks exhibited by voters. For example, 2,358 voters rank a single candidate in all five available rankings in each of the three statewide RCV contests. That is, 2,358 voters cast a ballot of the form $A>A>A>A>A$ in all three statewide contests (such a ballot is interpreted by the voting software as a bullet vote for $A$). Another 134 voters mark exactly one candidate in the first ranking and at least one candidate in the fifth ranking, leaving the intervening three rankings blank, in all three contests. Finally, 21 voters mark exactly one candidate in the fifth ranking and leave all other rankings blank in each of the three contests. Although we cannot determine the motivations underlying these marking patterns, their consistency across contests suggests that at least some ballot mismarks reflect systematic differences in how voters interpret or use ranked ballots, rather than isolated marking errors. Voters who rank a candidate in first and a candidate in fifth but skip the intermediate rankings may be expressing disapproval for the candidates ranked in fifth, and these voters may not understand that RCV does not allow for such expression in the tabulation.

\begin{table}
\centering
\begin{tabular}{l|r|ccc}
\hline
& & \multicolumn{3}{c}{Participation rate} \\
Voter group & Number & BM 2 & BM 3 & Justice Pate \\
\hline
No mismarks & 264,136 & 95.62\% & 95.64\% & 82.65\% \\
Any mismark & 20,230  & 90.15\% & 94.51\% & 87.68\% \\
\hline
Skip        & 10,312  & 89.25\% & 94.14\% & 88.57\% \\
Overrank    & 10,332  & 91.20\% & 94.95\% & 87.35\% \\
Overvote    & 2,292   & 85.21\% & 92.54\% & 87.65\% \\
\hline
\end{tabular}
\caption{Participation rates in the three statewide Yes/No
contests among voters who participate in all three statewide
RCV contests, grouped according to the types of mismarks
they exhibit in at least one RCV contest. The last three
groups are not mutually exclusive.}
\label{tab:mismark_participation}
\end{table}

Given the persistence of ballot mismarking across elections, it is natural to ask whether voters tend to exhibit the same types of mismarks across elections. Figure \ref{fig:conditional_mismarking_heatmaps} shows that this is generally the case, particularly for overranks. Across the three pairs of elections shown, approximately 59--81\% of voters who overrank in the first election also overrank in the second election, while relatively few of these voters exhibit skips or overvotes in the second election. In contrast, voters who overvote in the first election are typically more likely to exhibit a skip than an overvote in the second election. These results suggest that overranks may arise from somewhat different underlying voter behaviors than the other two types of mismarks. We also note that it makes sense for skips and overvotes to have a strong association. A voter who casts an overvote such as $A>\text{blank}>\{B,C\}$ likely meant to rank $B$ or $C$ in second, but mistakenly ranked both in third, creating both an overvote and a skip. 

We also examine the geographic distribution of ballot mismarking. Restricting attention to voters who cast nonblank ballots in all three statewide RCV elections, for each House district and each type of mismark we calculate the percentage of voters who exhibit the mismark in at least one of the three elections. The resulting choropleths are shown in Figures \ref{fig:choropleth_overvotes}--\ref{fig:choropleth_skipped_rankings} in Appendix A. All three types of mismarks are particularly prevalent in the largely rural districts of western and northern Alaska, with considerably lower rates in districts containing the state's larger population centers. The geographic distributions of skips and overvotes are quite similar, whereas the geographic distribution of overranks is somewhat different. This observation is consistent with our earlier finding that skips and overvotes are more closely associated with each other at the individual level than either is with overranks. Because ballot mismarks tend to be more prevalent in rural areas, perhaps the solution to the problem of mismarks is enacting targeted voter education campaigns and language assistance in these isolated areas.

We now turn to examining the relationship between ballot mismarking and partisan lean. To perform this analysis, we divide the voters who cast non-empty ballots in the three statewide RCV races into five groups. We say a voter is \emph{strongly Democratic} if all candidates marked at the highest non-skipped rank are Democratic-aligned (this includes Hill in the U.S. House race) in all three elections. Thus, a voter who overvotes for two Democratic candidates in the first rank in the U.S. House race can still be considered strongly Democratic. A voter \emph{leans Democratic} if their highest non-skipped rank in exactly two of the three statewide RCV races corresponds to Democratic-aligned candidates. We define \emph{strongly Republican} and \emph{lean Republican} similarly.  The last group consists of voters who do not fit into any of these four categories. We do not associate write-in candidates with either major party, and thus a voter who always ranks a write-in first but a Republican second counts as ``other'' for this analysis instead of strongly Republican.

\begin{figure}
    \includegraphics[width=\textwidth]{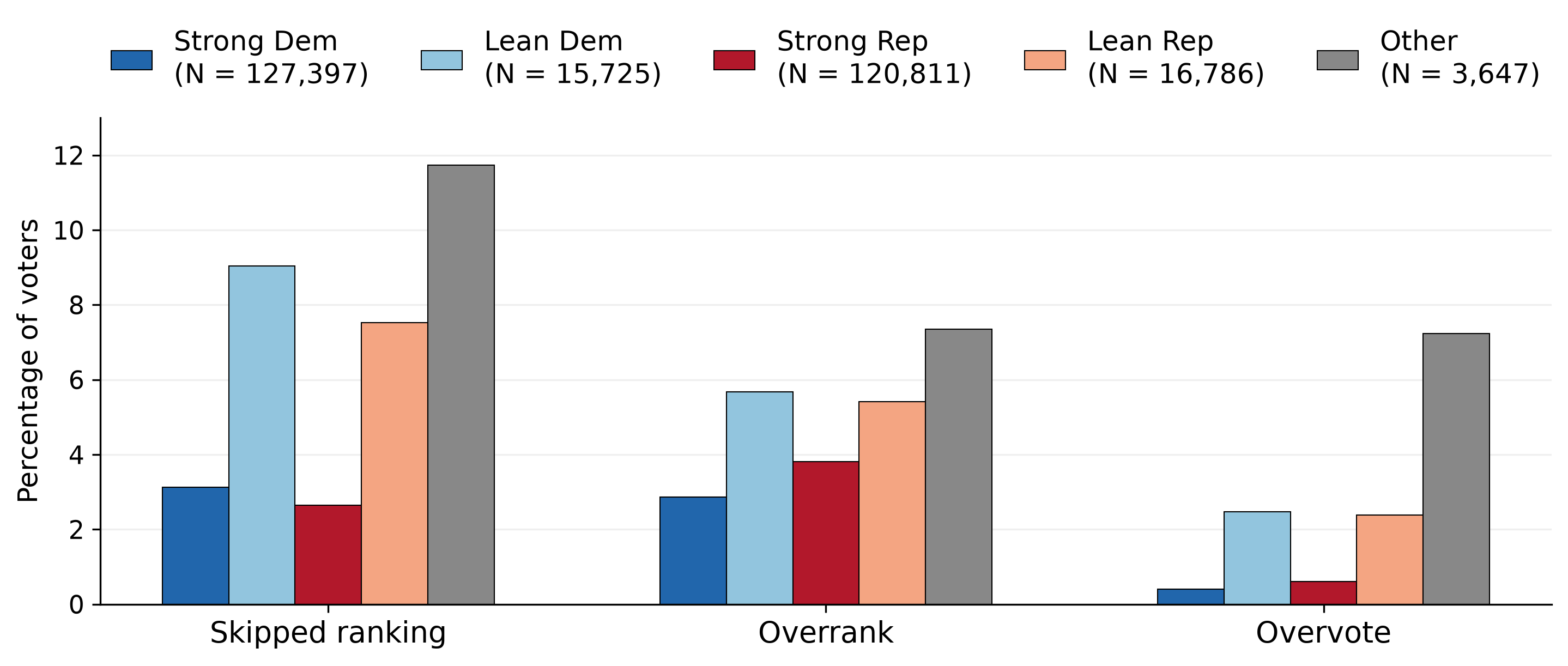}
    \caption{Percentage of voters in each partisan group who exhibit each type of mismark in at least one of the three statewide RCV elections.}
    \label{partisan_mismarking}
\end{figure}

The results from this analysis are shown in Figure \ref{partisan_mismarking}. Interestingly, strongly partisan voters are much less likely to mismark than voters who lean toward either party, who in turn are much less likely to mismark than voters in the Other category. Furthermore, partisan consistency seems to matter more than a voter's partisan lean in explaining differences in mismarks. That is, strongly Democratic and strongly Republican voters exhibit mismarks at similar rates, while Republican and Democratic ``ticket-splitters'' exhibit similar but much higher rates. One potential concern with this analysis is that an overvote involving candidates from different parties at the highest marked rank precludes a voter from being classified as strongly Democratic or strongly Republican, which could partially explain the differences in overvoting rates. However, we checked that restricting attention to voters who express an unambiguous major-party preference in each of the three elections yields qualitatively similar results. Among these voters, those who favor candidates of the same party in exactly two elections exhibit substantially higher rates of all three types of mismarks than those who consistently favor candidates of the same party.

Finally, we turn to our third question concerning ballot mismarking: when voters mismark their rankings, are they less likely to vote in the non-RCV contests on that same ballot? We restrict attention to the 284,366 voters who participate in all three statewide RCV contests and examine their participation rates in the three statewide Yes/No contests. Given the different patterns of ballot marking behavior associated with the three types of mismarks, we also examine participation rates separately for voters who exhibit each type of mismark. The results are shown in Table \ref{tab:mismark_participation}. Regardless of the type of mismark considered, voters who mismark their ranked ballots are less likely to participate in either of the two ballot measure elections than voters who properly mark all three of their ranked ballots, although the participation rates for Ballot Measure 3 are quite close between voters who mismark and those who do not. Interestingly, however, the relationship is reversed for the judicial retention election: voters who mismark their ranked ballots are more likely to participate in this election. Thus, although the results for the two ballot measures are consistent with the interpretation that ballot mismarking is associated with lower political engagement, the results for the judicial retention election suggest that the relationship between ballot mismarking and electoral participation is not as clear-cut. It is notable that the largest discrepancy shown in the table is for Ballot Measure 2 between voters who overvote in at least one race and voters who have no mismarks; this 10 percentage point difference is the strongest single finding in favor of the hypothesis that voters who mismark their ballots are less politically engaged, at least regarding the question of RCV usage.

As with bullet votes, the existence of mismarked ballots calls for more research into what voters understand about how ranked ballots are tabulated, and what voters are trying to communicate with their rankings. For example, if a voter casts a ballot of the form $A>A>A>A>A$ in several races, how are we to interpret their intention? What does that voter understand about the RCV tabulation process? At the moment, we can only speculate.

\section{Discussion and Conclusion}\label{sec:conclusion}

Our analysis of the 2026 Alaska elections provides further empirical evidence that many of the voting paradoxes to which RCV is theoretically susceptible occur relatively infrequently in practice. This observation holds even when we substantially expand the collection of preference profiles under consideration by constructing geographically or administratively defined sub-elections. Although extending bullet votes to ballots of length two increases the frequency of voting paradoxes, the numbers are still relatively quite small. 

Our findings also highlight the importance of studying how voters actually use ranked ballots, rather than focusing exclusively on the mathematical properties of the voting method. As mathematicians, it is easy to assume that a functionally complete ballot is ``equivalent'' to an actually complete ballot; our cross-contest analyses cast strong doubt on such assumptions. Furthermore, our analysis of ballot mismarking reveals that such behavior is far from random, with voters who mismark their ballots in one election being particularly likely to mismark their ballots
in other elections. Thus, even aspects of ranked ballots that are disregarded during tabulation can provide valuable information about voter behavior.

Although our analysis is specific to Alaska, the methodological approaches developed in this article can be applied to ranked-choice elections in other jurisdictions. Of particular interest is whether
the relationships between ballot truncation, ballot mismarking, and political preferences that we observe in Alaska persist in different political environments. As more detailed cast vote records become available, we hope that empirical investigations of voter behavior will increasingly complement theoretical investigations of the
properties of voting methods.
\bibliographystyle{plainnat}
\addcontentsline{toc}{section}{\refname}
\bibliography{alaska_rcv_references}

\clearpage

\section*{Appendix A: Figures}
\addcontentsline{toc}{section}{Appendix A: Figures}

\begin{figure}[htbp]
\centering
\includegraphics[width=0.9\textwidth]{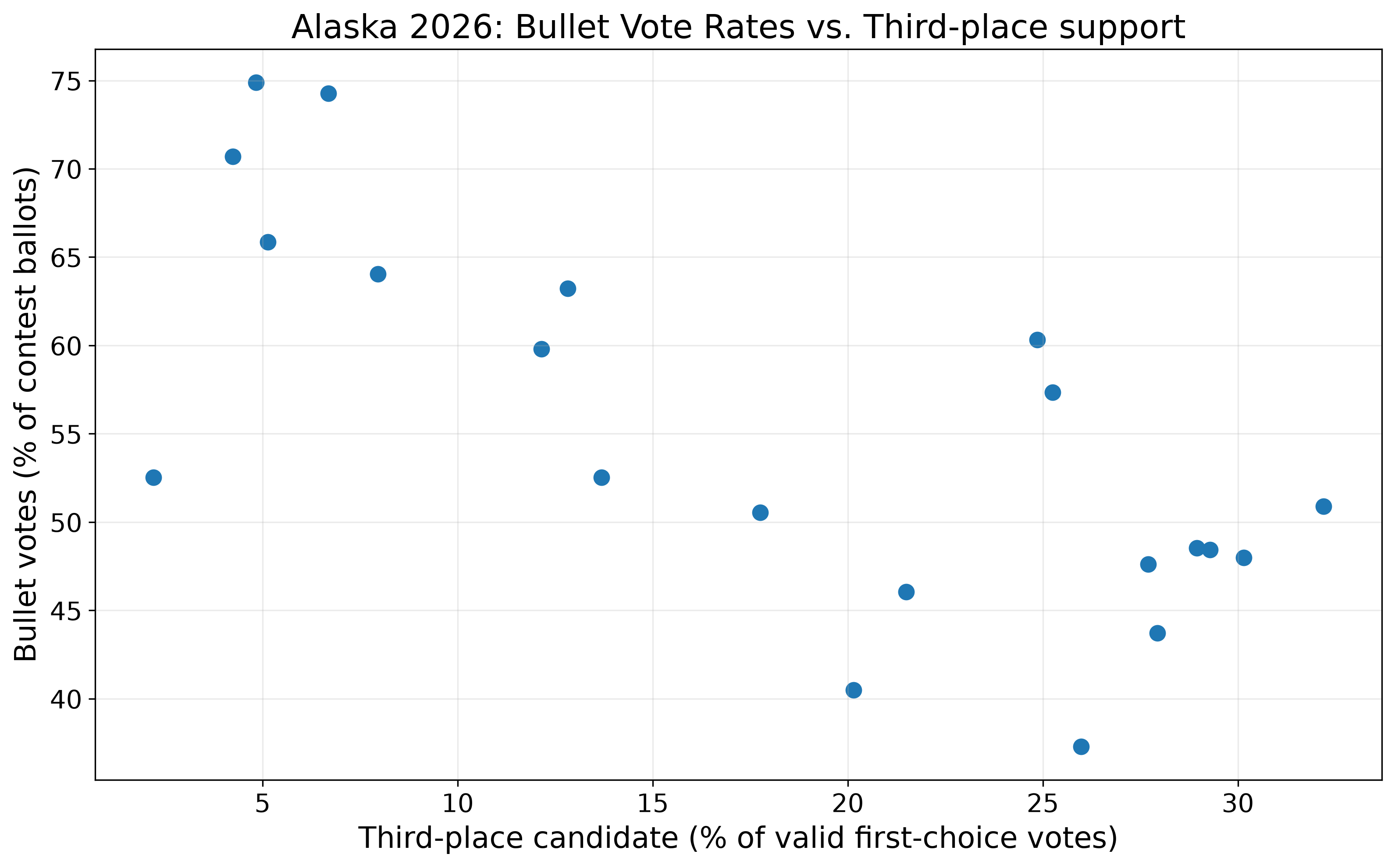}
\caption{A scatterplot showing, for each of the 21 full elections, the percentage of voters who cast a bullet vote and percentage of first-place votes earned in the first round by the candidate with the third-most first-place votes.}
\label{fig:bullet_voting}
\end{figure}

\begin{figure}[htbp]
\centering
\includegraphics[width=0.77\textwidth]{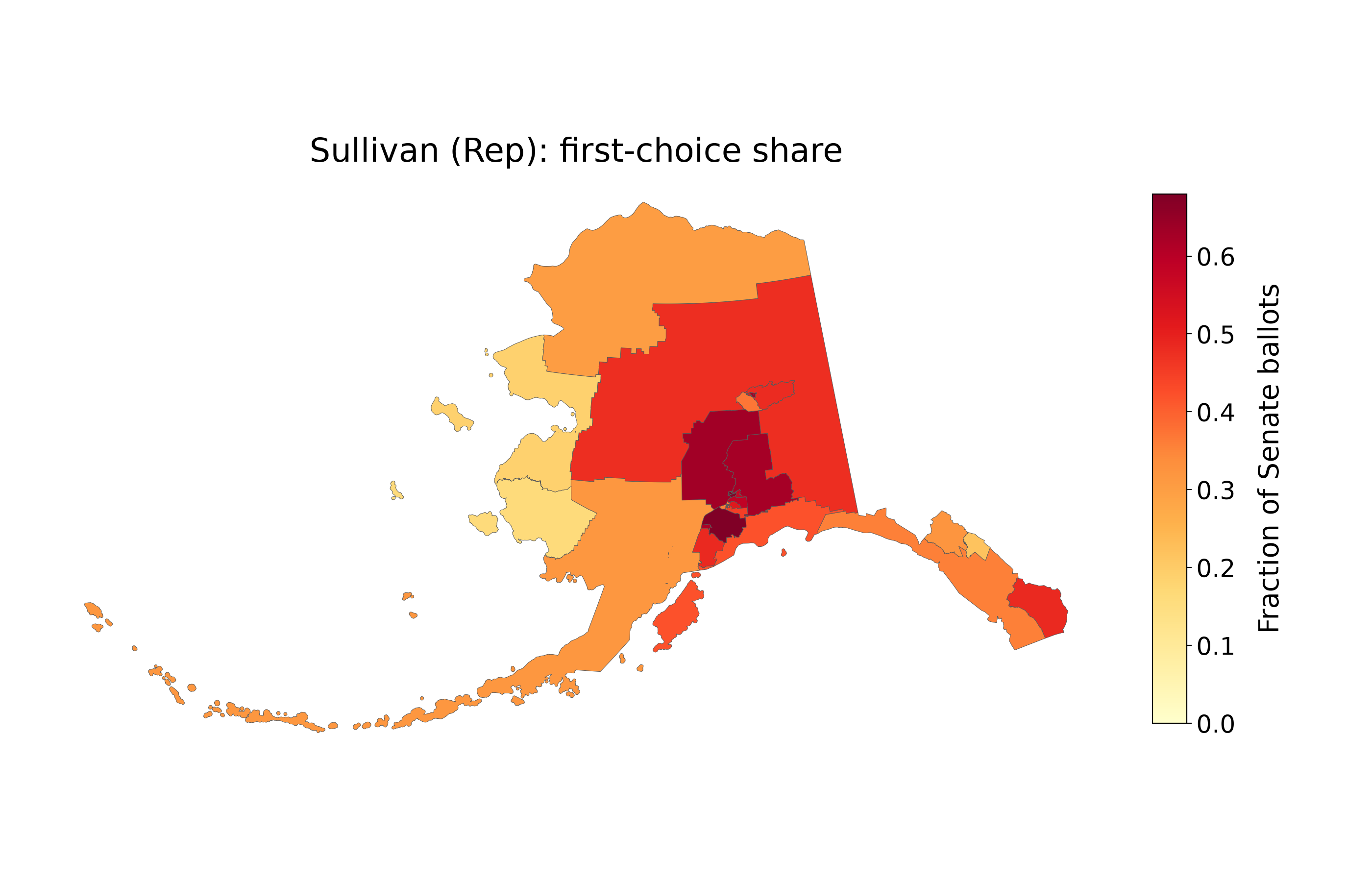}

\includegraphics[width=0.77\textwidth]{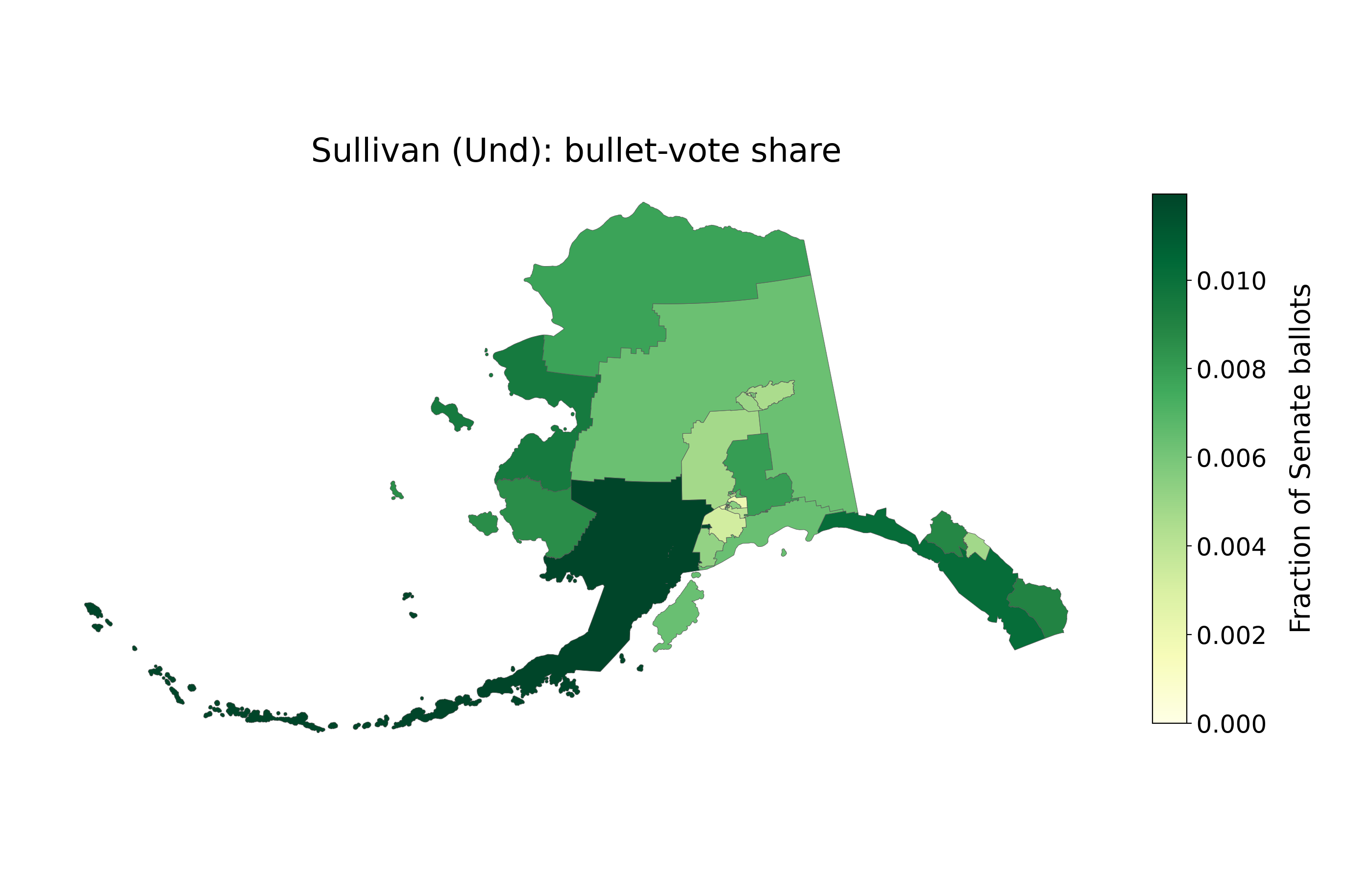}
\caption{Choropleths showing the concentration of first-choice votes for the Republican Sullivan (top) and the concentration of bullet votes for the undeclared candidate Sullivan (bottom). The geographic units are state House districts.}
\label{fig:sullivan_maps}
\end{figure}

\begin{figure}[htbp]
\includegraphics[width=\textwidth]{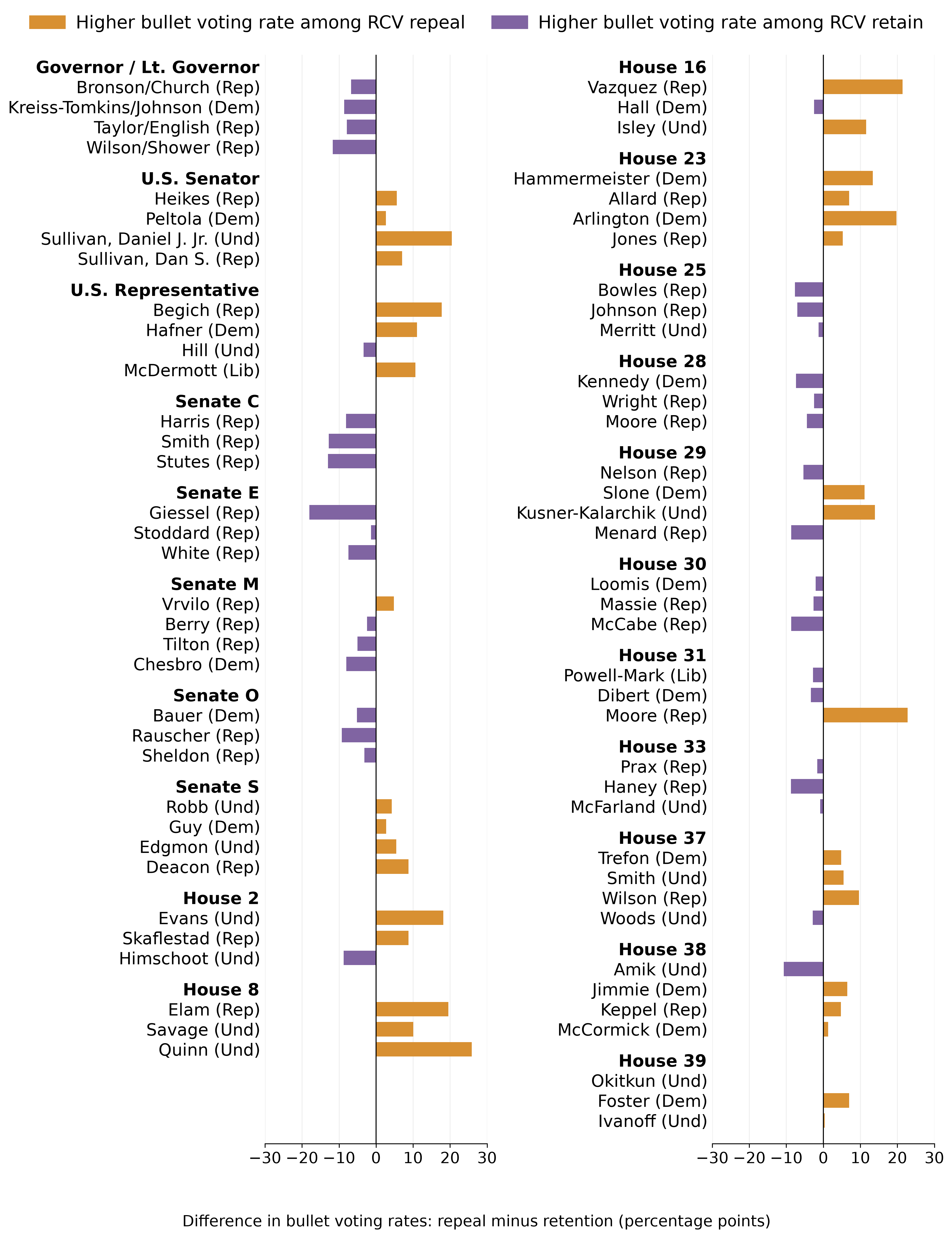}
\caption{Differences in candidate-specific bullet voting rates
between voters who supported and opposed the repeal of RCV.
For each candidate, we restrict attention to voters who ranked
that candidate first. Positive values indicate higher bullet
voting rates among supporters of repeal, and negative values
indicate higher rates among supporters of retention.
Differences are expressed in percentage points.}
\label{fig:bm2_candidate_differences}
\end{figure}

\begin{figure}[htbp]
\includegraphics[width=\textwidth]{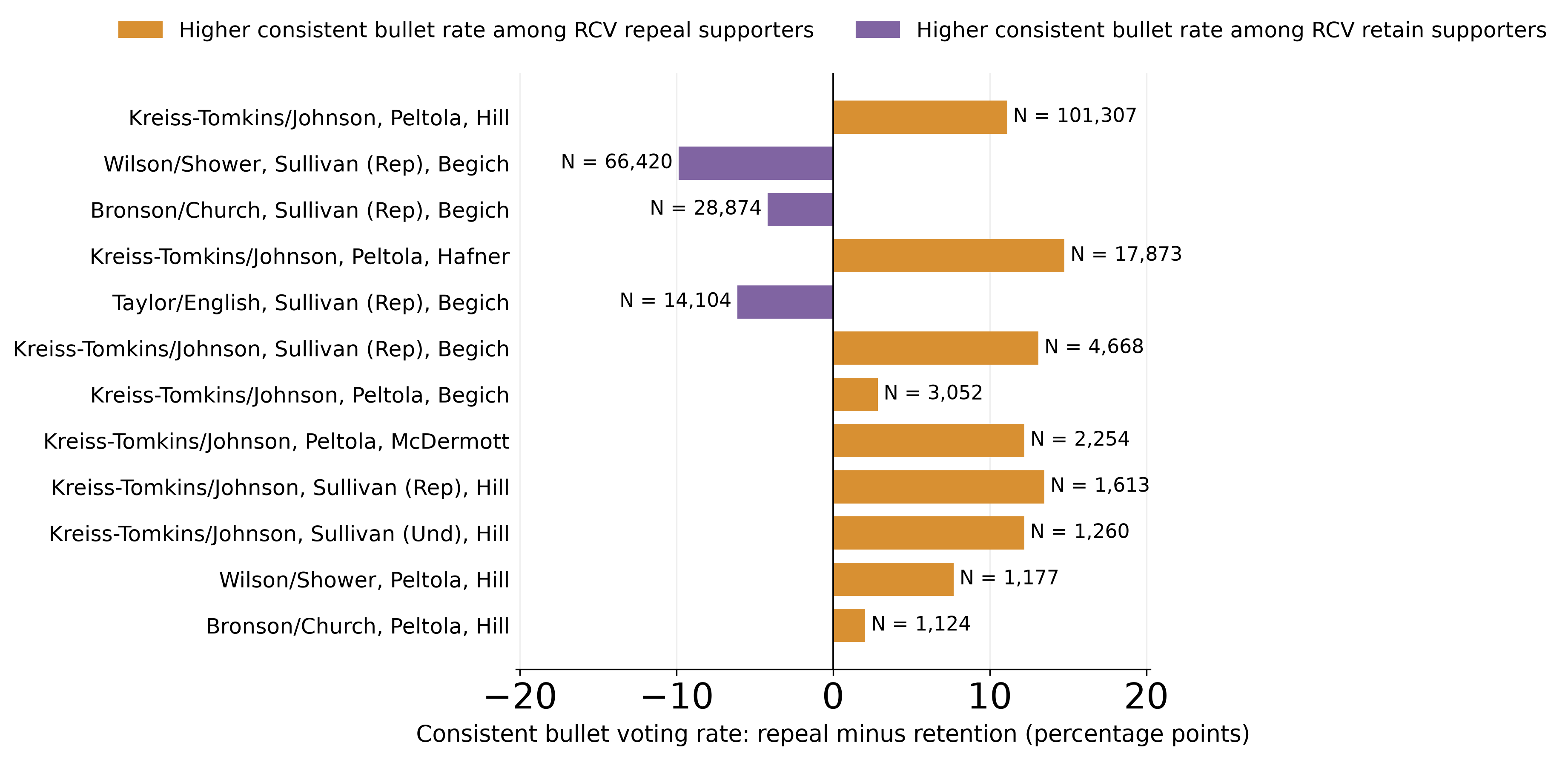}
\caption{Differences in consistent bullet voting rates between
supporters and opponents of RCV repeal, conditional on voters'
first-place choices in the three statewide RCV elections.}
\label{fig:statewide_joint_differences}
\end{figure}

\begin{figure}[htbp]
\includegraphics[width=\textwidth]{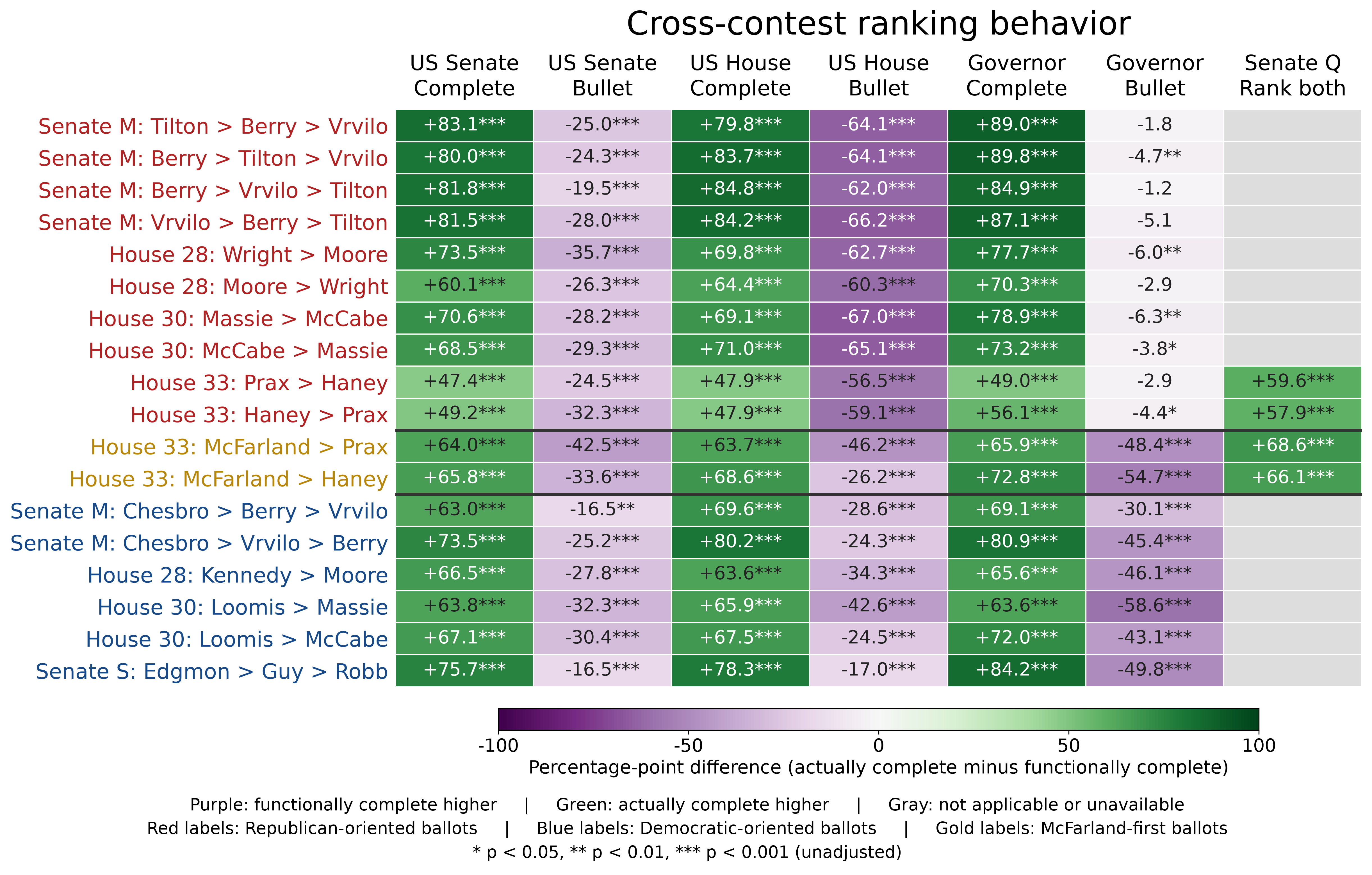}
\caption{Differences in cross-contest ranking behavior between
voters who cast actually complete ballots and those who cast the corresponding functionally complete ballots. Each entry represents the percentage-point difference between the two groups, computed by subtracting the rate among functionally complete voters from the rate among actually complete voters. Green indicates a higher rate among actually complete voters, while purple indicates the reverse.}
\label{fig:similar_ballot_heatmap_ranking_behavior}
\end{figure}

\begin{figure}[htbp]
\includegraphics[width=\textwidth]{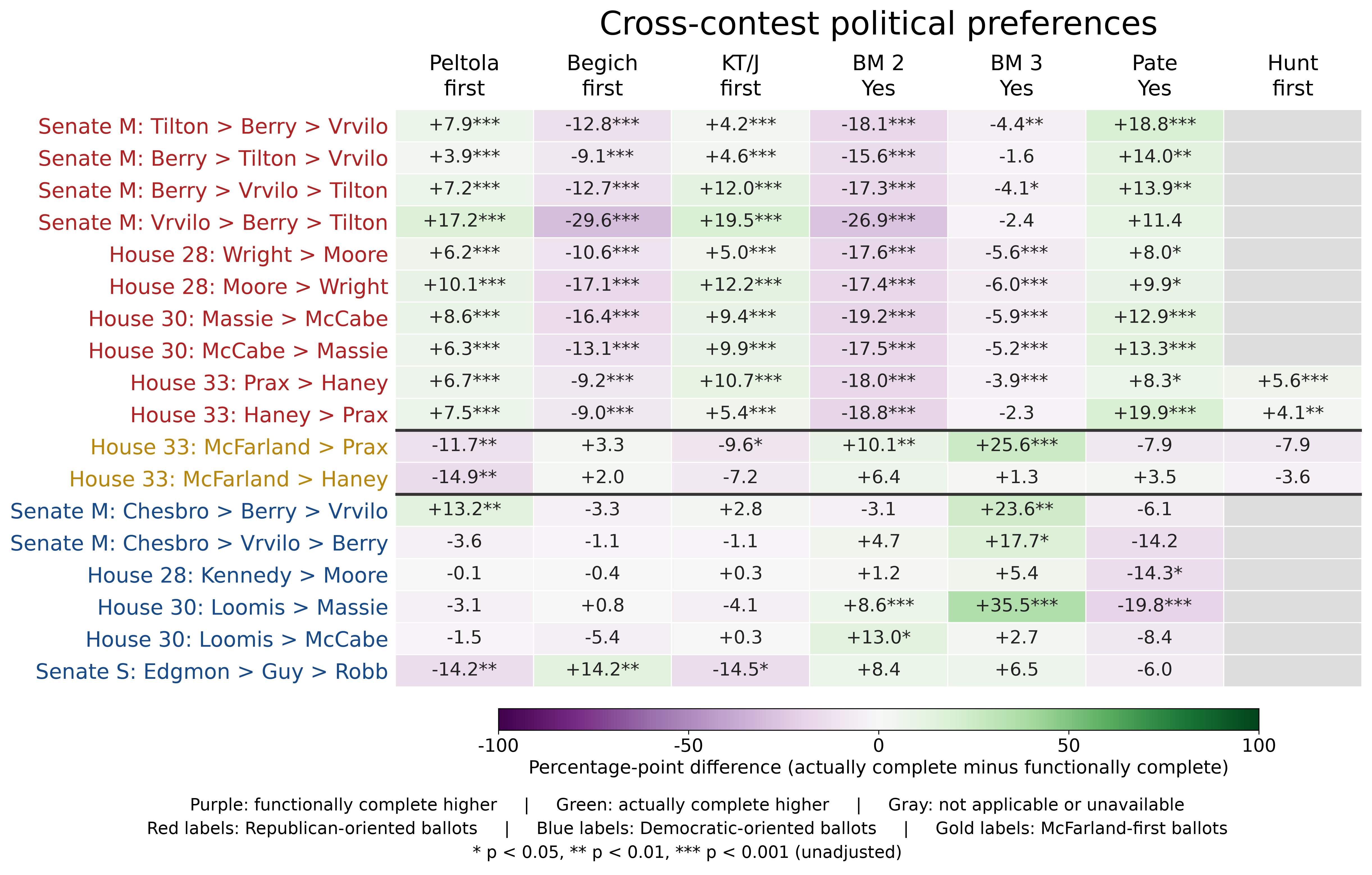}
\caption{Differences in cross-contest political preferences
between voters who cast actually complete ballots and those
who cast the corresponding functionally complete ballots.
Each entry represents the percentage-point difference in
support for the indicated candidate or ballot question, computed as the rate among actually complete voters minus the rate among functionally complete voters. Green indicates a higher rate among actually complete voters, while purple indicates the reverse.}
\label{fig:similar_ballot_heatmap_political_preferences}
\end{figure}

\begin{figure}[htbp]
\includegraphics[width=\textwidth]{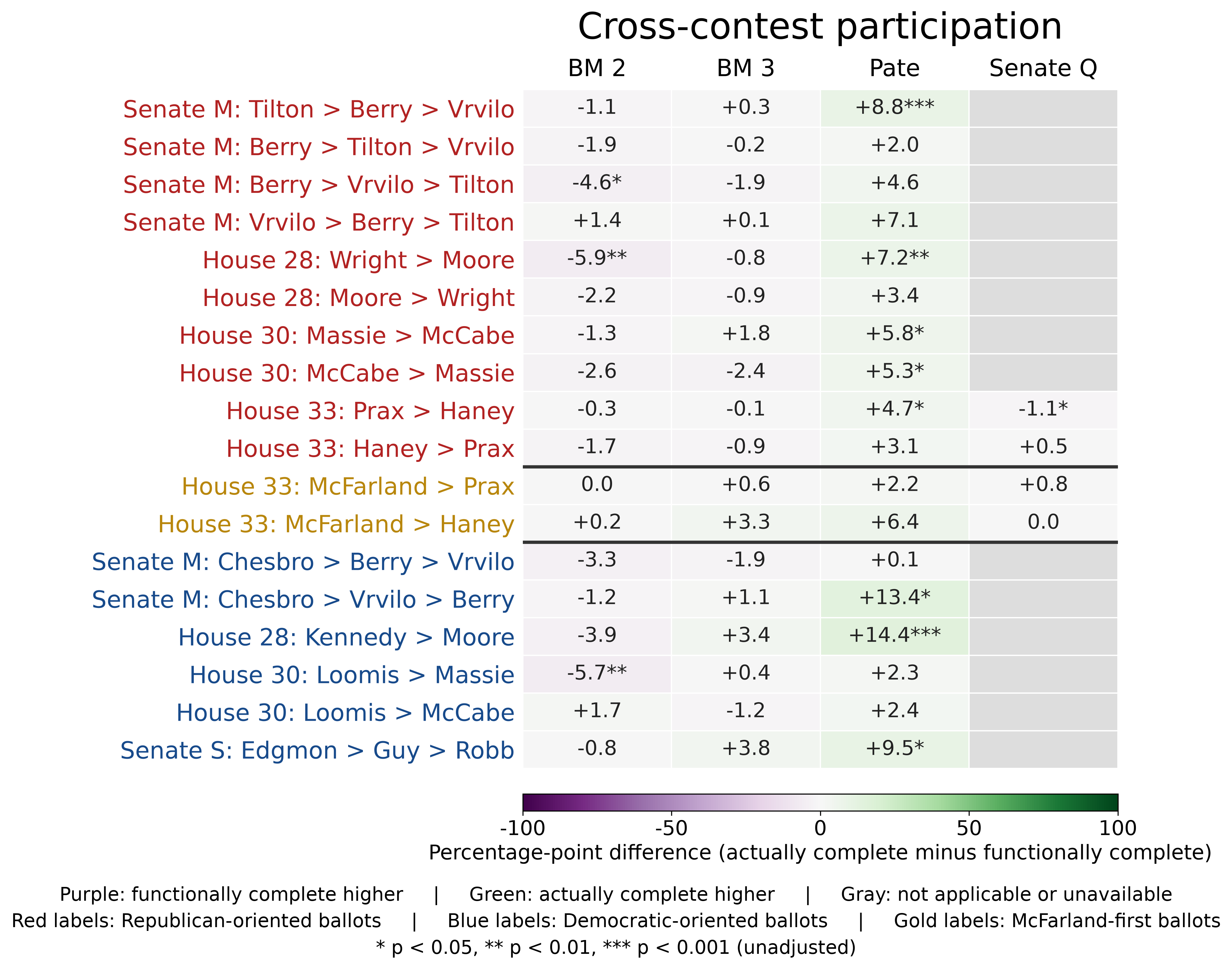}
\caption{Differences in cross-contest participation rates between voters who cast actually complete ballots and those who cast the corresponding functionally complete ballots. Each entry represents the percentage-point difference in participation, computed as the rate among actually complete voters minus the rate among functionally complete voters. Green indicates a higher rate among actually complete voters,
while purple indicates the reverse.}
\label{fig:similar_ballot_heatmap_participation}
\end{figure}

\begin{figure}[htbp]
\centering
\includegraphics[width=\textwidth]{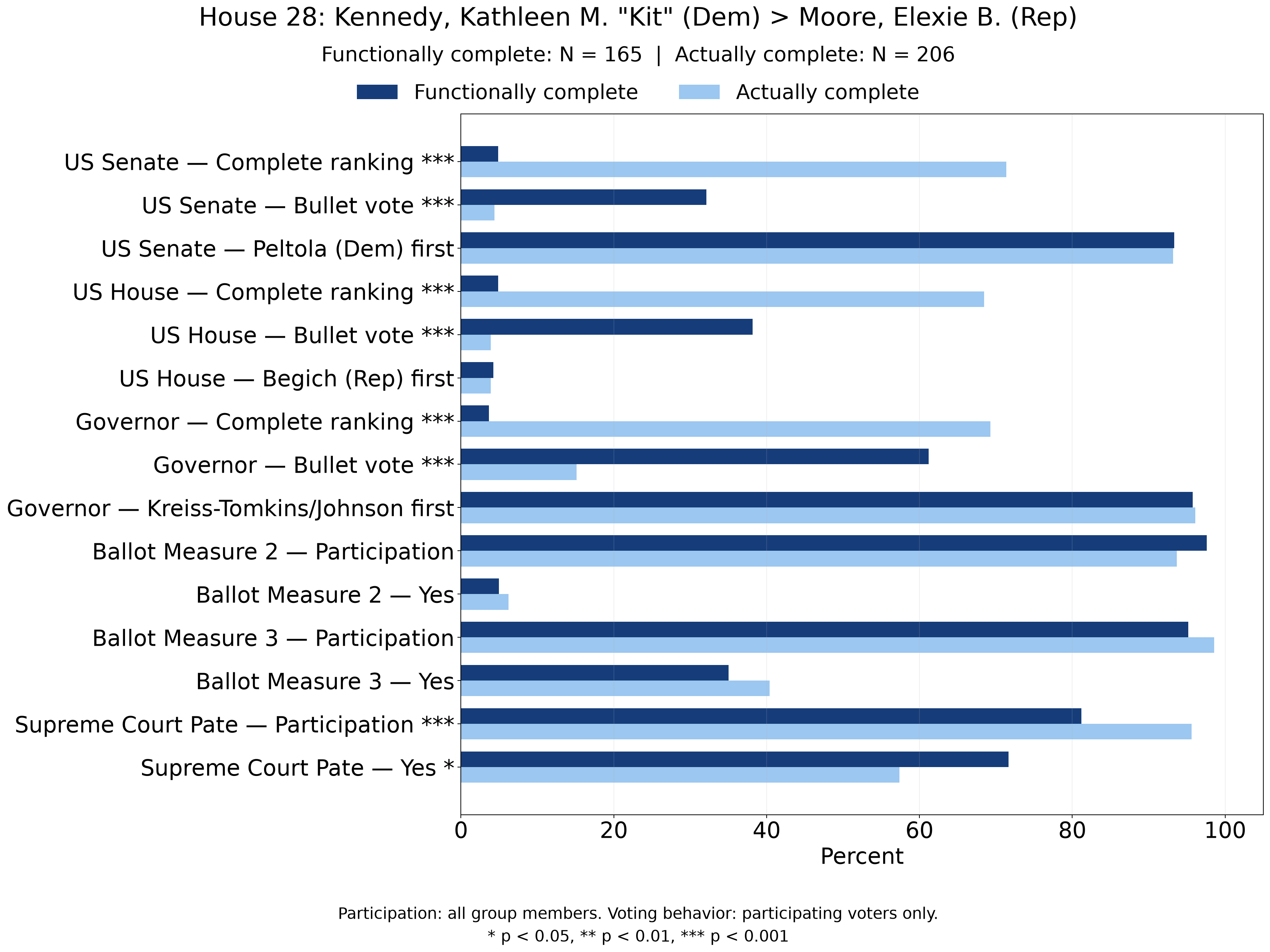}
\caption{House 28: Kennedy $>$ Moore.}
\label{fig:house28_kennedy_moore}
\end{figure}

\begin{figure}[htbp]
\centering
\includegraphics[width=\textwidth]{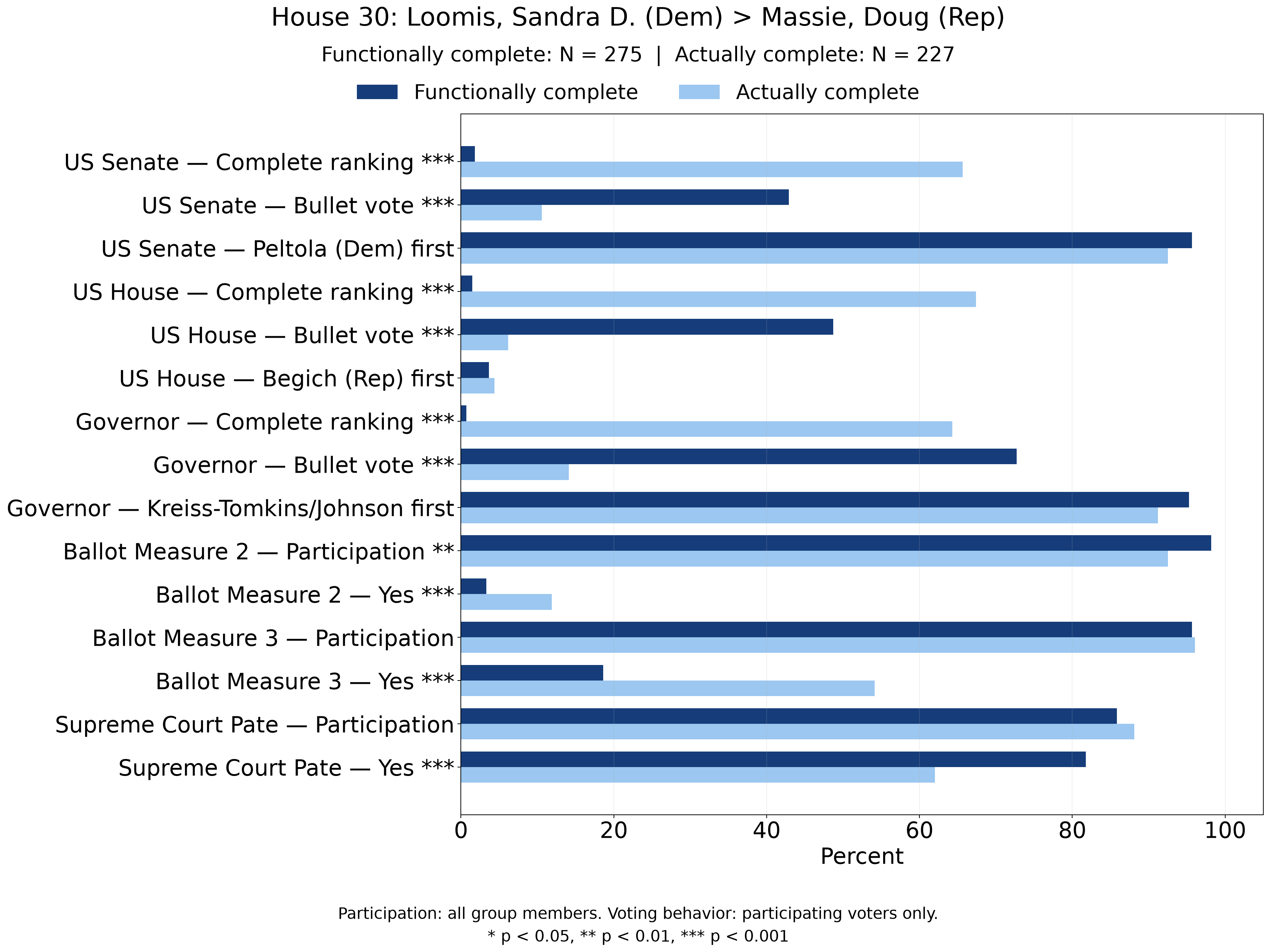}
\caption{House 30: Loomis $>$ Massie.}
\label{fig:house30_loomis_massie}
\end{figure}

\begin{figure}[htbp]
\centering
\includegraphics[width=\textwidth]{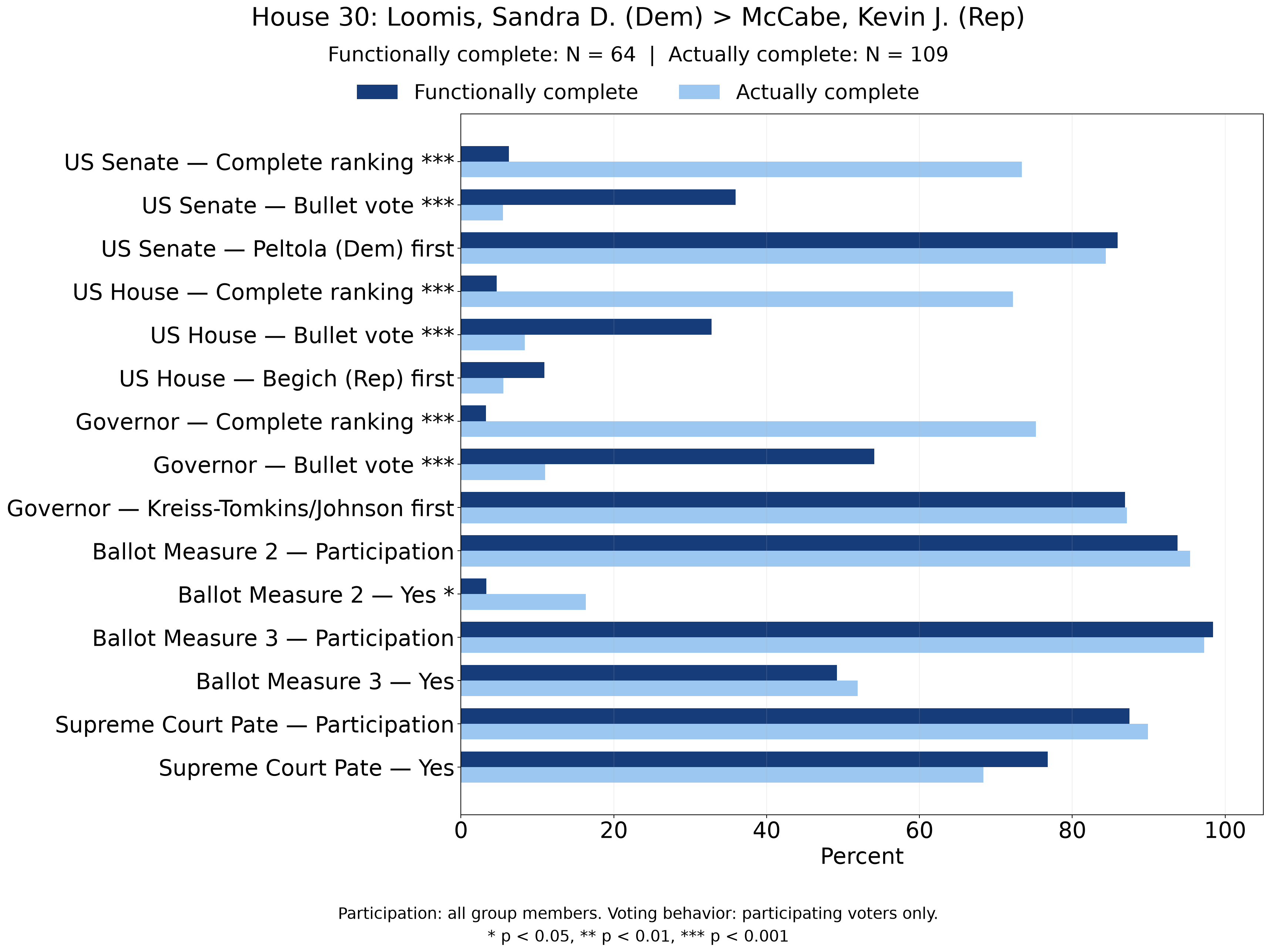}
\caption{House 30: Loomis $>$ McCabe.}
\label{fig:house30_loomis_mccabe}
\end{figure}

\begin{figure}[htbp]
\centering
\includegraphics[width=\textwidth]{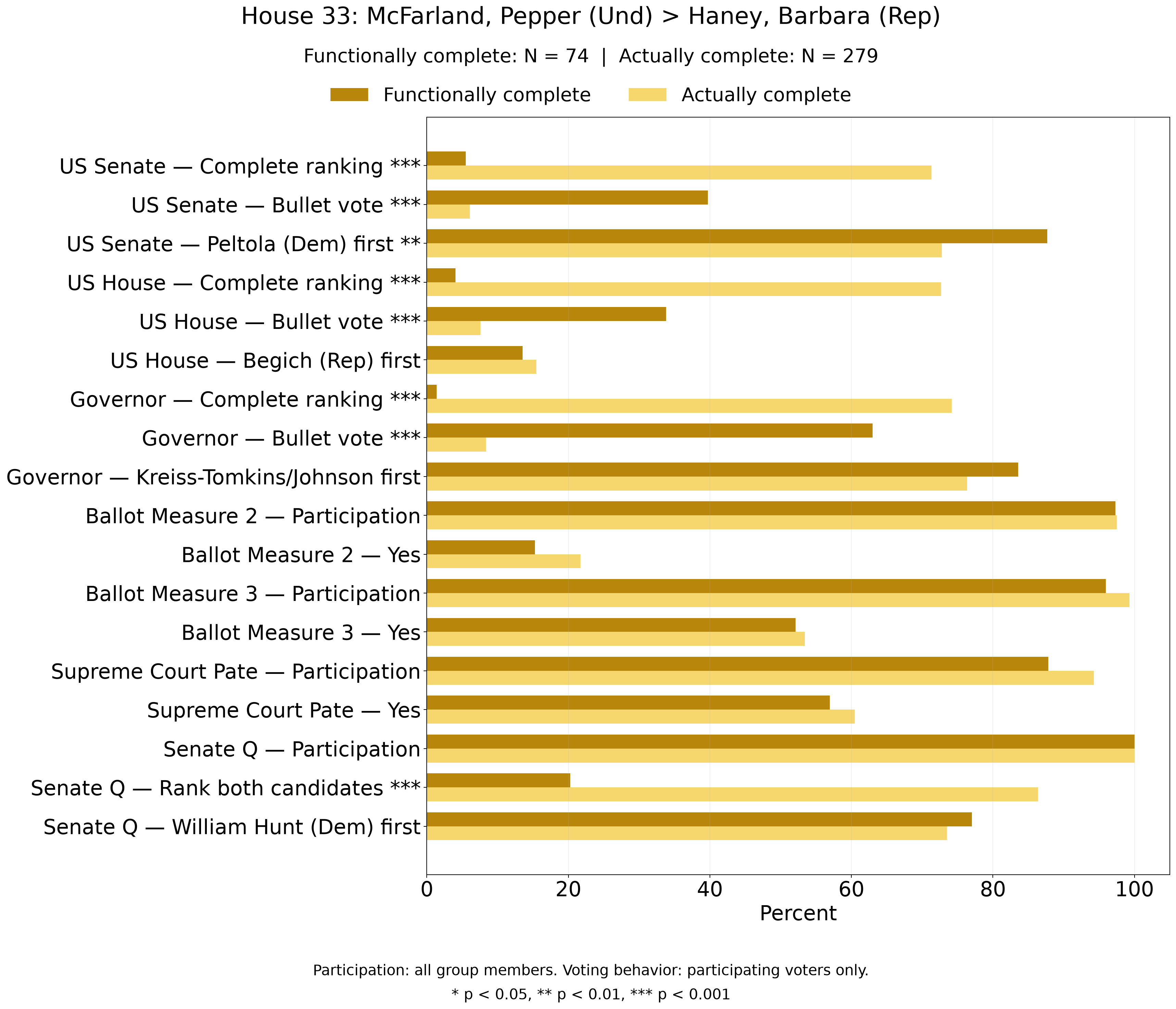}
\caption{House 33: McFarland $>$ Haney.}
\label{fig:house33_mcfarland_haney}
\end{figure}

\begin{figure}[htbp]
\centering
\includegraphics[width=\textwidth]{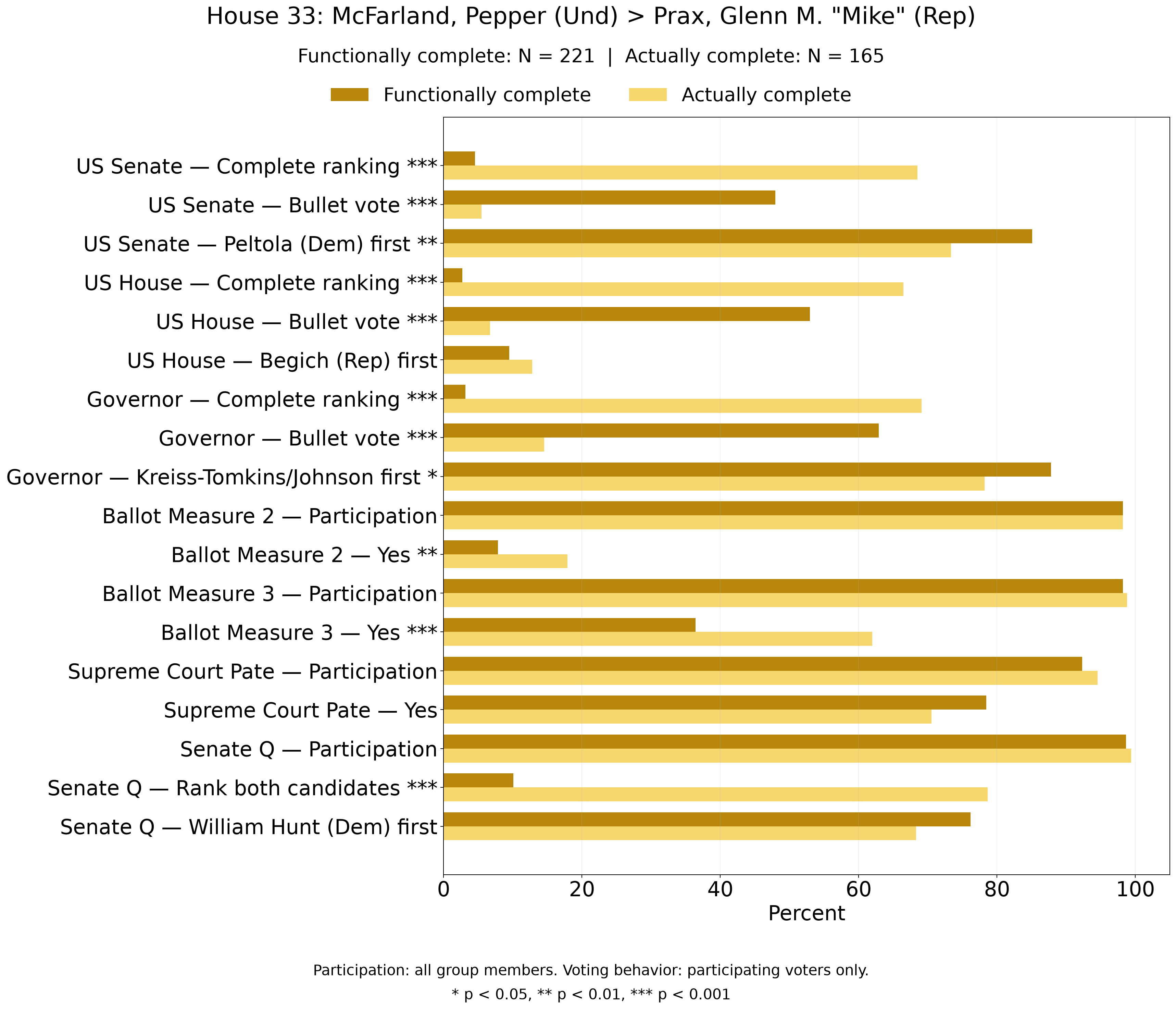}
\caption{House 33: McFarland $>$ Prax.}
\label{fig:house33_mcfarland_prax}
\end{figure}

\begin{figure}[htbp]
\centering
\includegraphics[width=\textwidth]{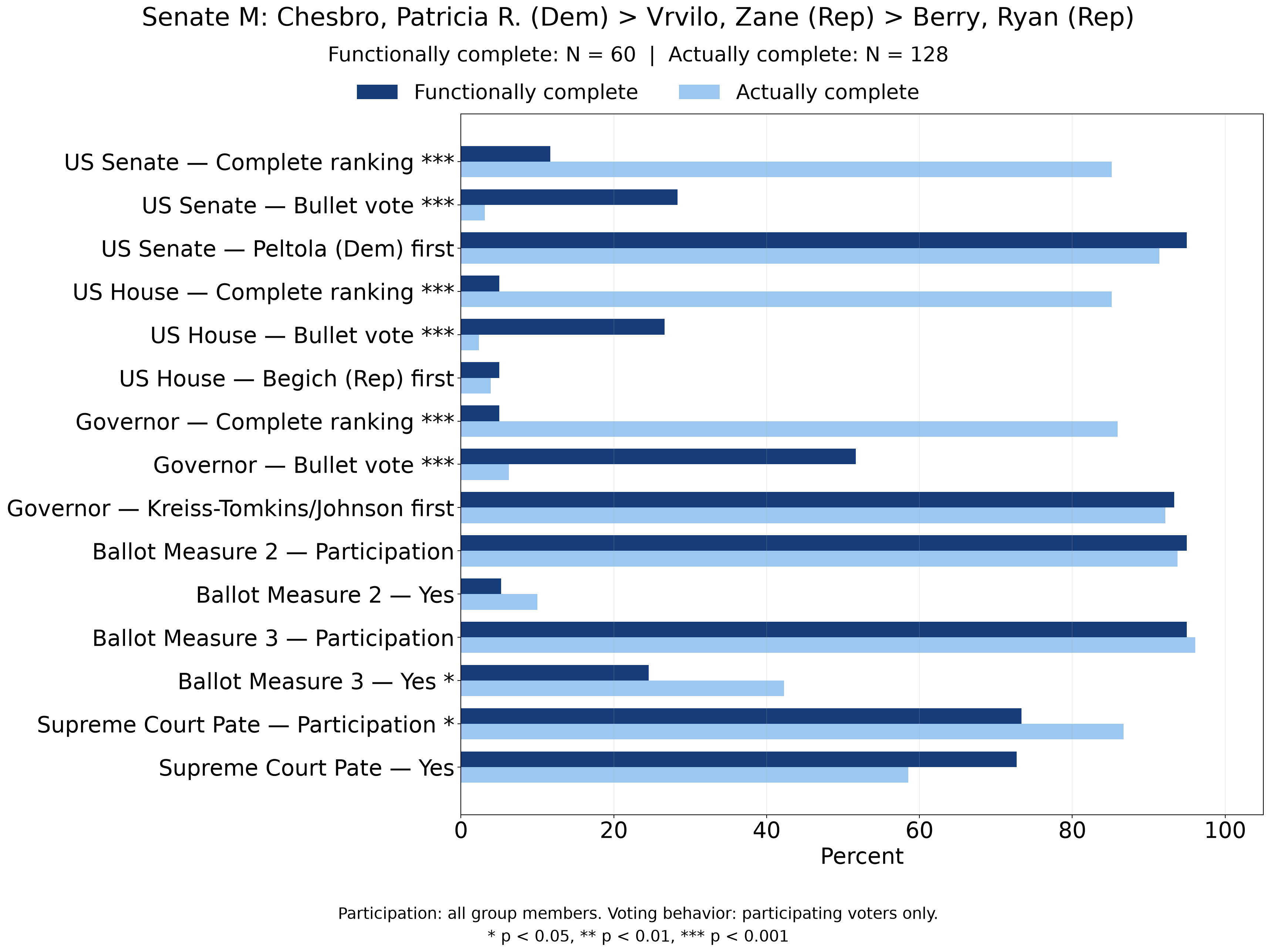}
\caption{Senate M: Chesbro $>$ Vrvilo $>$ Berry.}
\label{fig:senatem_chesbro_vrvilo_berry}
\end{figure}

\begin{figure}[htbp]
\centering
\includegraphics[width=\textwidth]{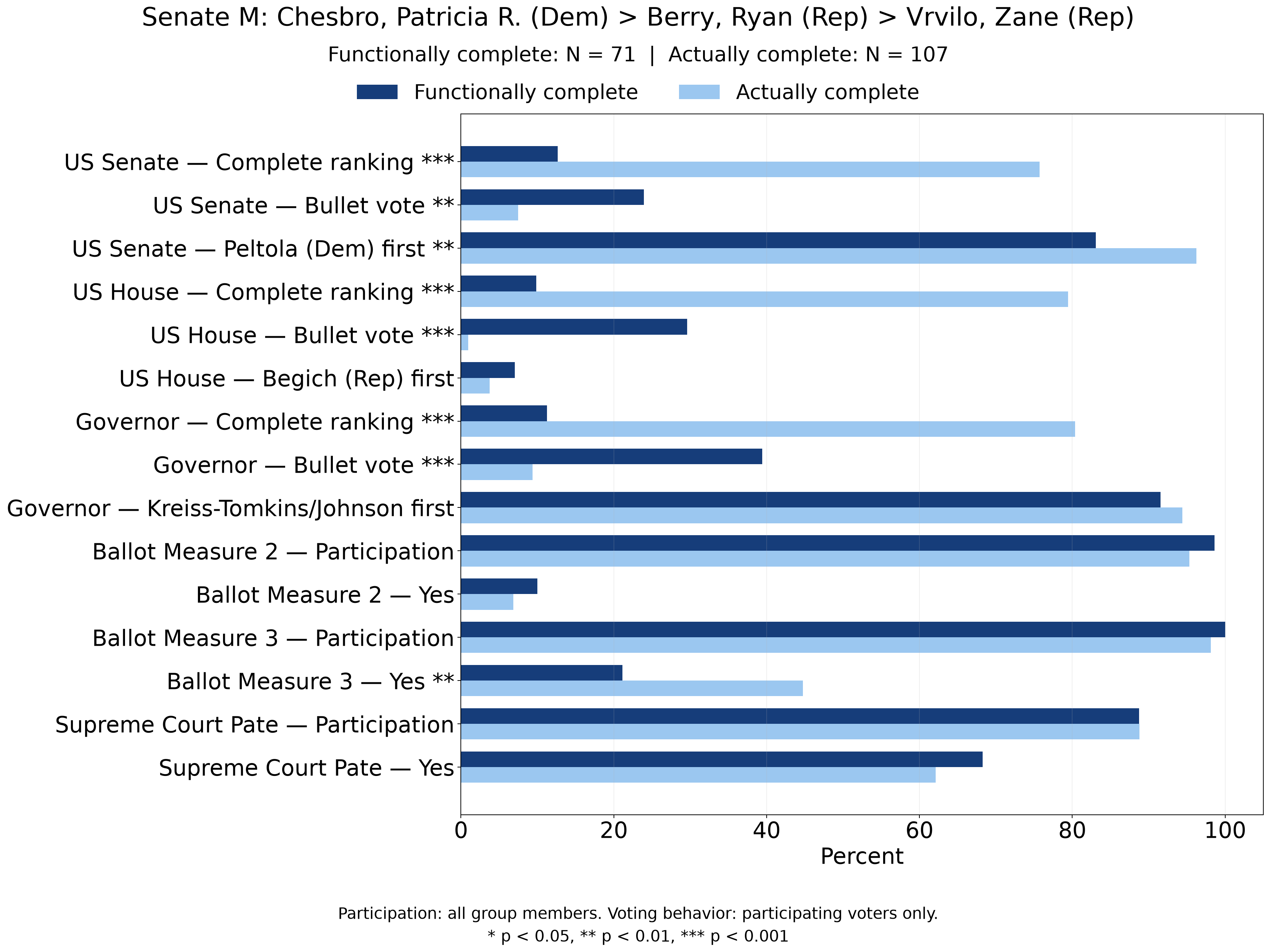}
\caption{Senate M: Chesbro $>$ Berry $>$ Vrvilo.}
\label{fig:senatem_chesbro_berry_vrvilo}
\end{figure}

\begin{figure}[htbp]
\centering
\includegraphics[width=\textwidth]{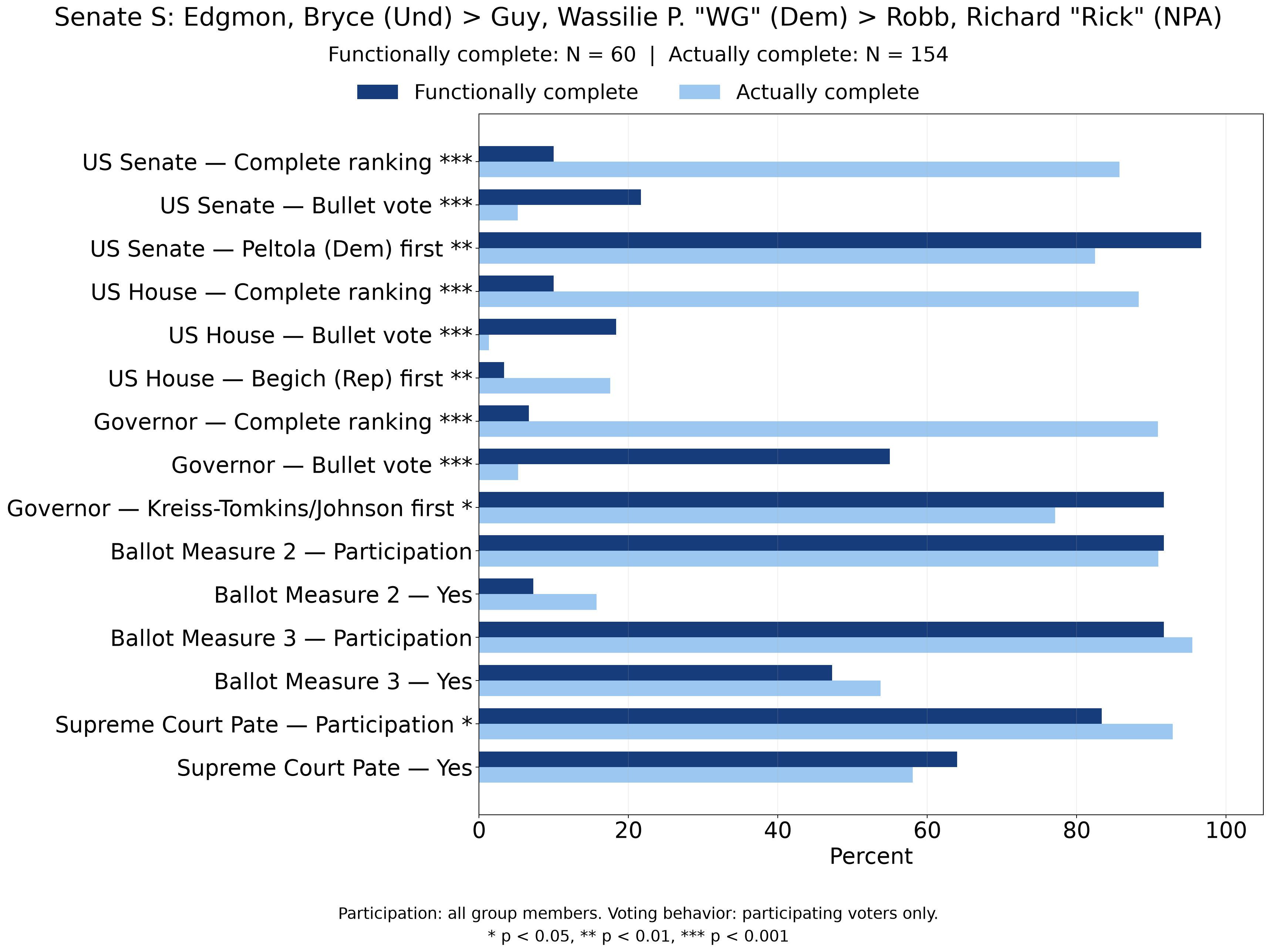}
\caption{Senate S: Edgmon $>$ Guy $>$ Robb.}
\label{fig:senates_edgmon_guy_robb}
\end{figure}

\begin{figure}[htbp]
\centering
\includegraphics[width=\textwidth]{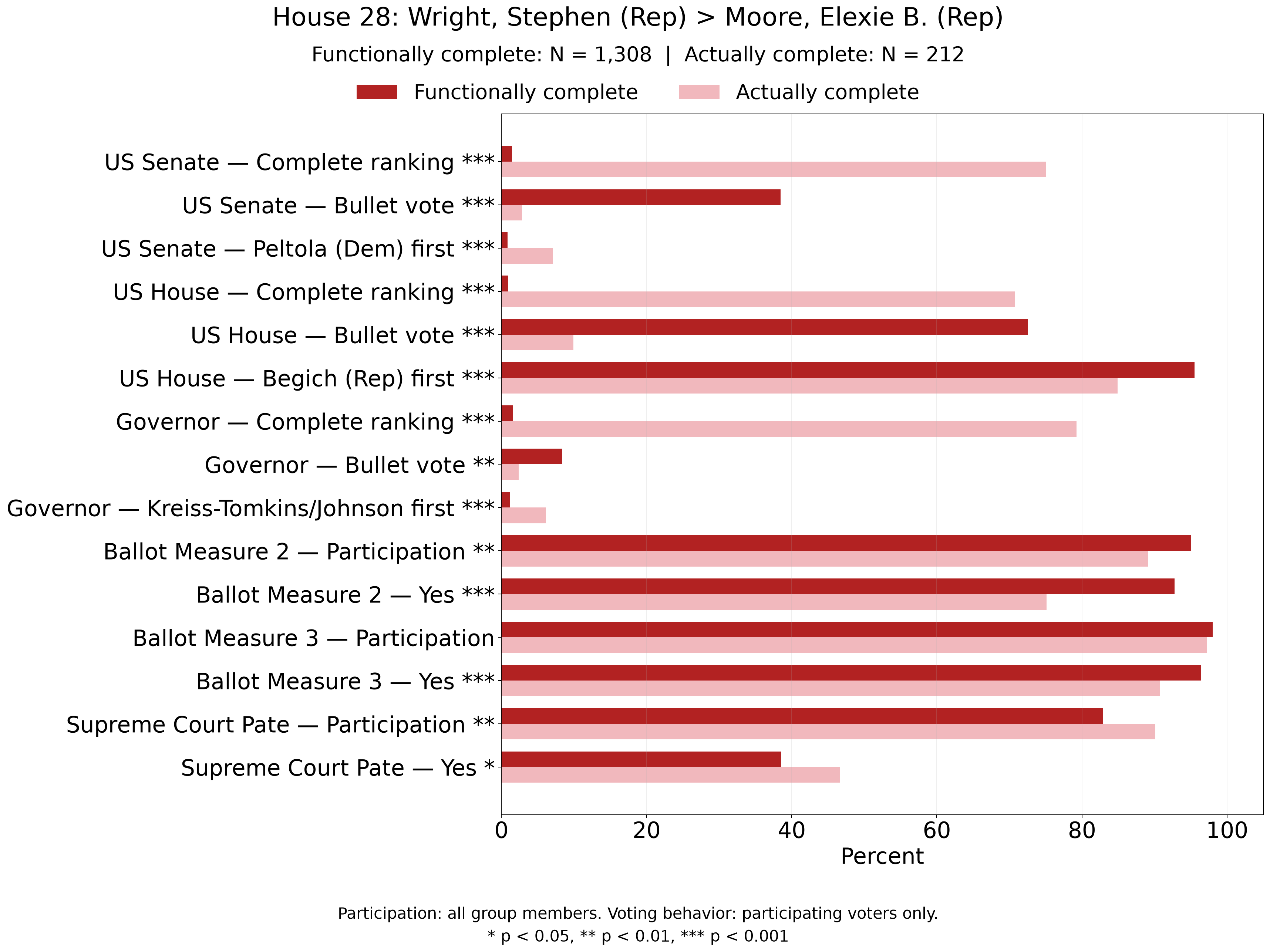}
\caption{House 28: Wright $>$ Moore.}
\label{fig:house28_wright_moore}
\end{figure}

\begin{figure}[htbp]
\centering
\includegraphics[width=\textwidth]{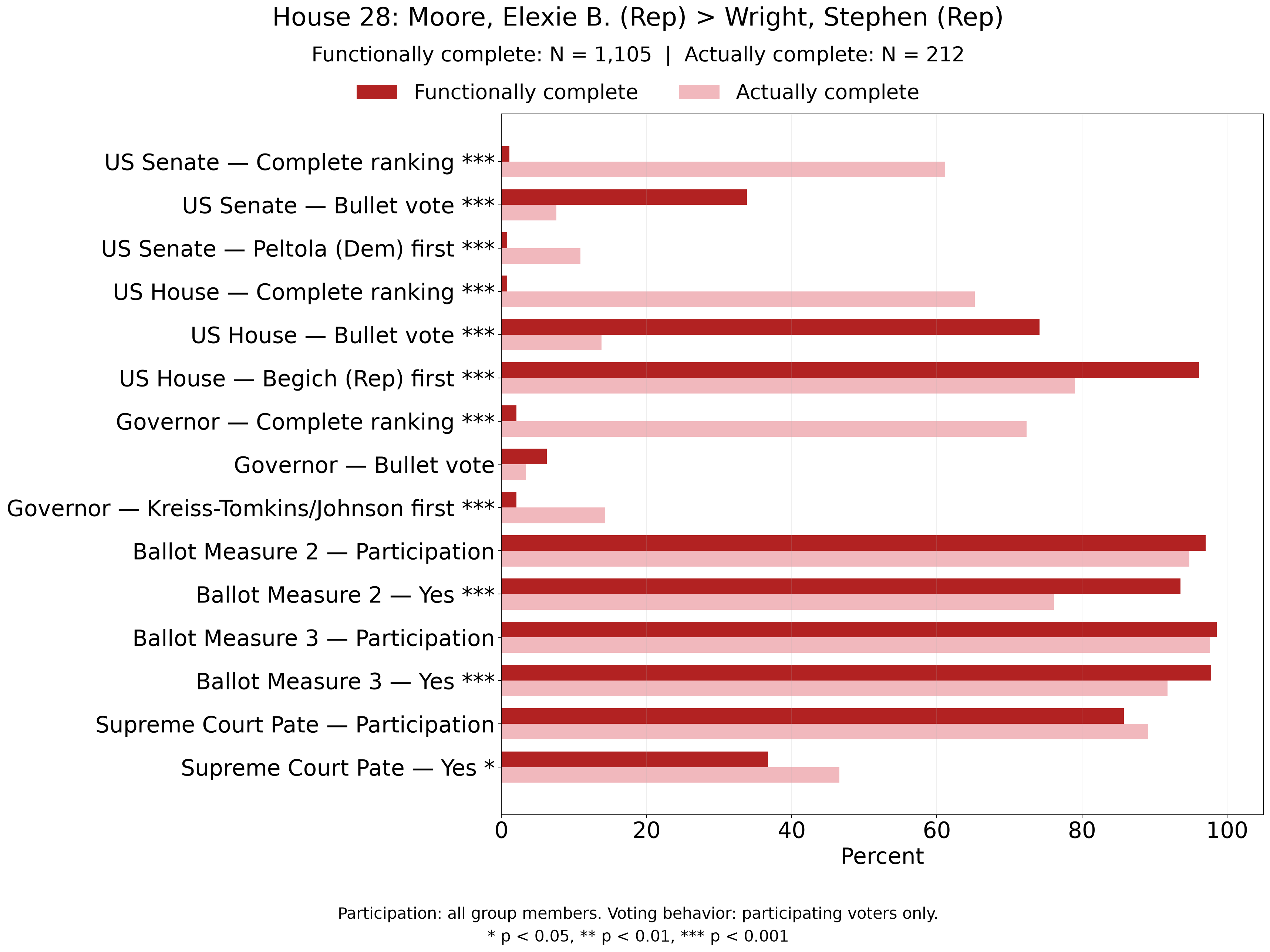}
\caption{House 28: Moore $>$ Wright.}
\label{fig:house28_moore_wright}
\end{figure}

\begin{figure}[htbp]
\centering
\includegraphics[width=\textwidth]{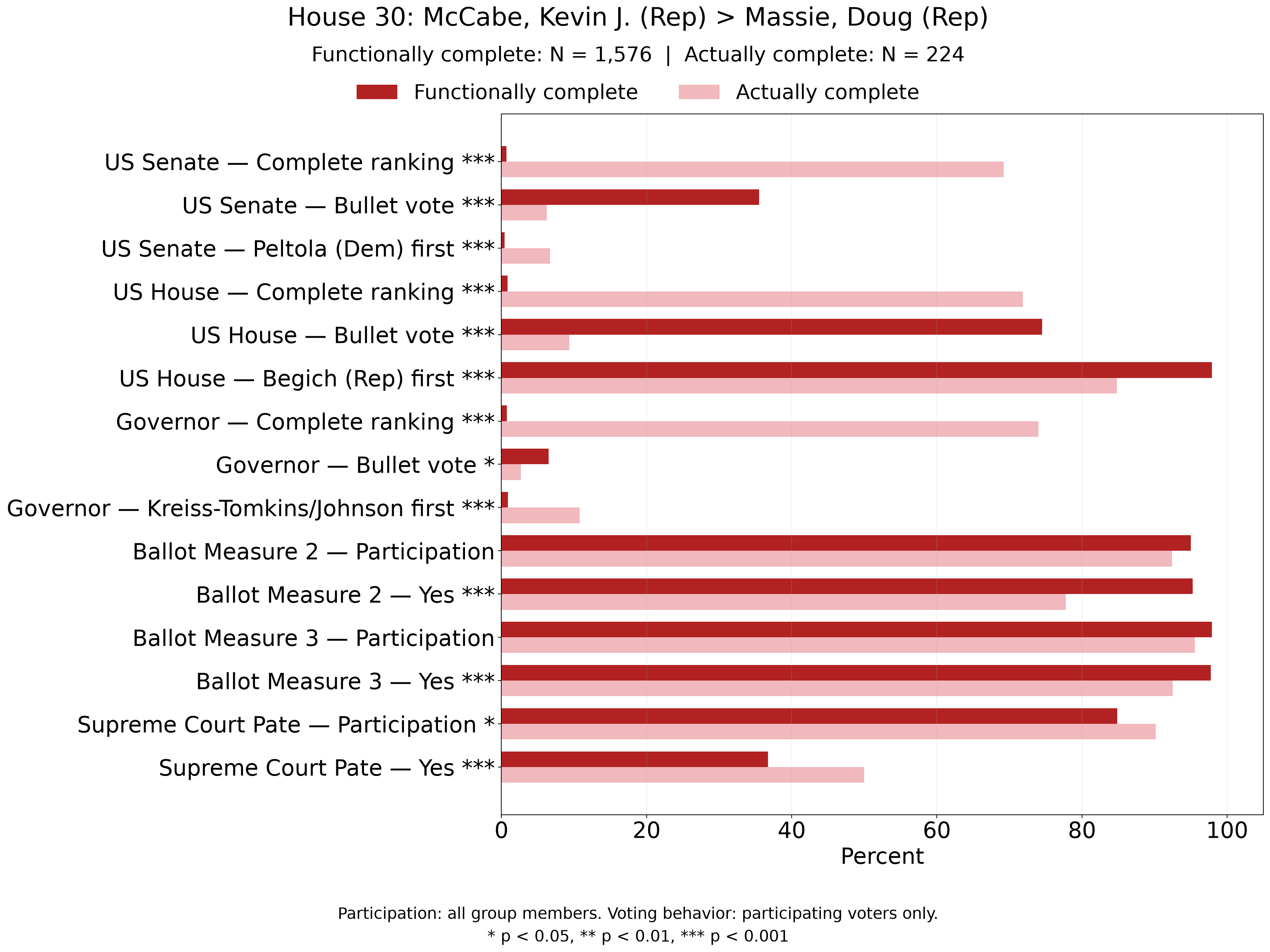}
\caption{House 30: McCabe $>$ Massie.}
\label{fig:house30_mccabe_massie}
\end{figure}

\begin{figure}[htbp]
\centering
\includegraphics[width=\textwidth]{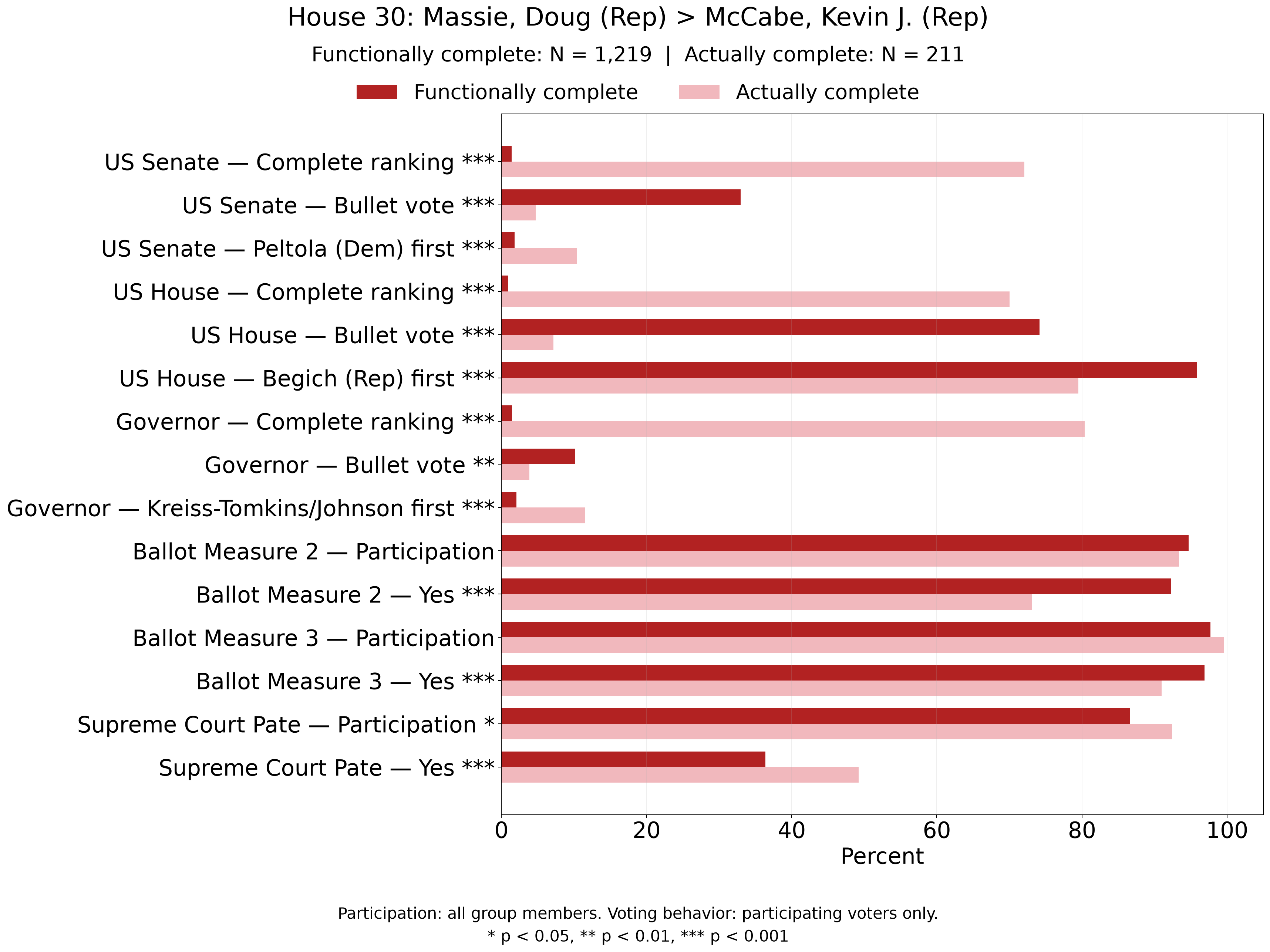}
\caption{House 30: Massie $>$ McCabe.}
\label{fig:house30_massie_mccabe}
\end{figure}

\begin{figure}[htbp]
\centering
\includegraphics[width=\textwidth]{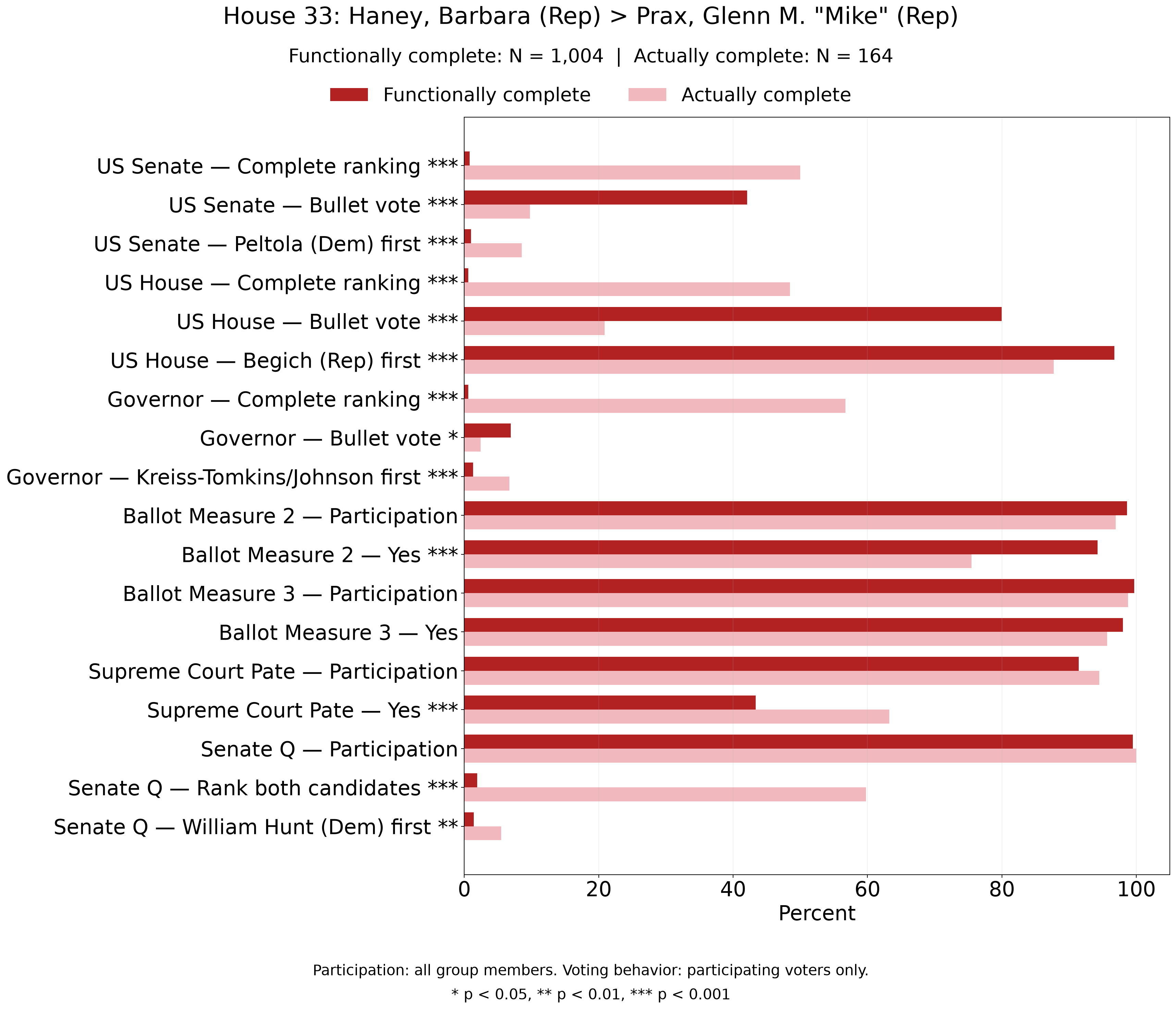}
\caption{House 33: Haney $>$ Prax.}
\label{fig:house33_haney_prax}
\end{figure}

\begin{figure}[htbp]
\centering
\includegraphics[width=\textwidth]{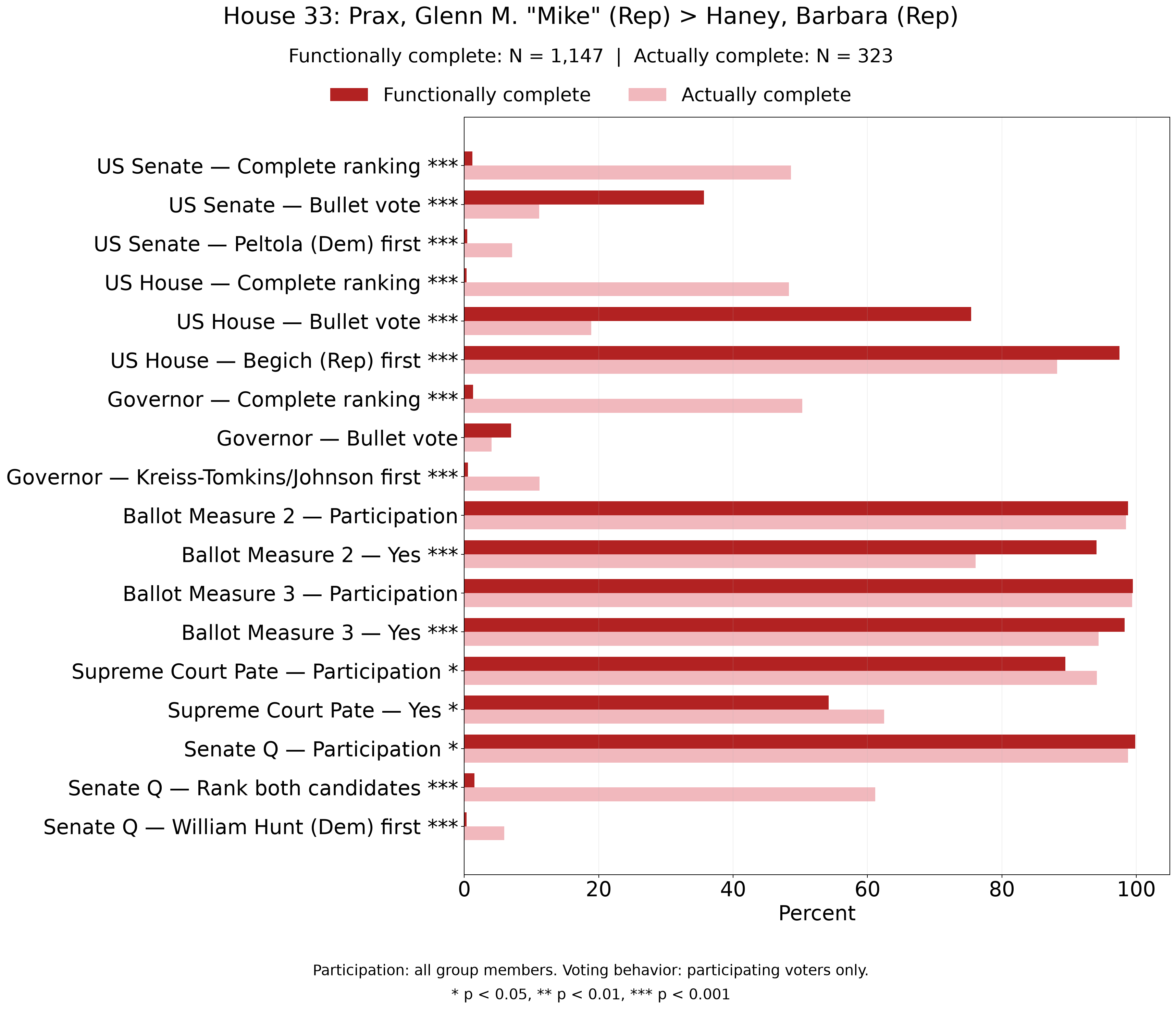}
\caption{House 33: Prax $>$ Haney.}
\label{fig:house33_prax_haney}
\end{figure}

\begin{figure}[htbp]
\centering
\includegraphics[width=\textwidth]{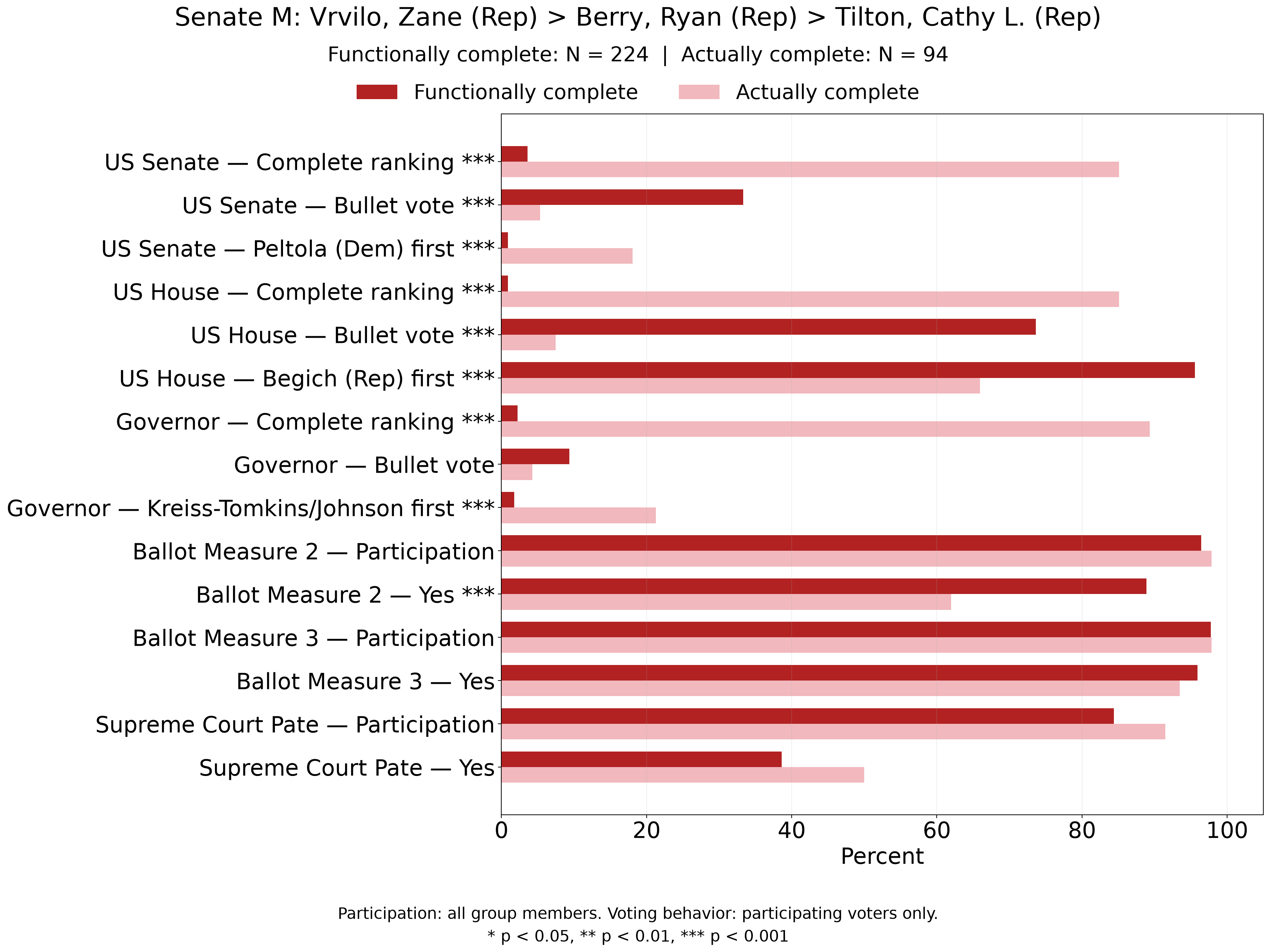}
\caption{Senate M: Vrvilo $>$ Berry $>$ Tilton.}
\label{fig:senatem_vrvilo_berry_tilton}
\end{figure}

\begin{figure}[htbp]
\centering
\includegraphics[width=\textwidth]{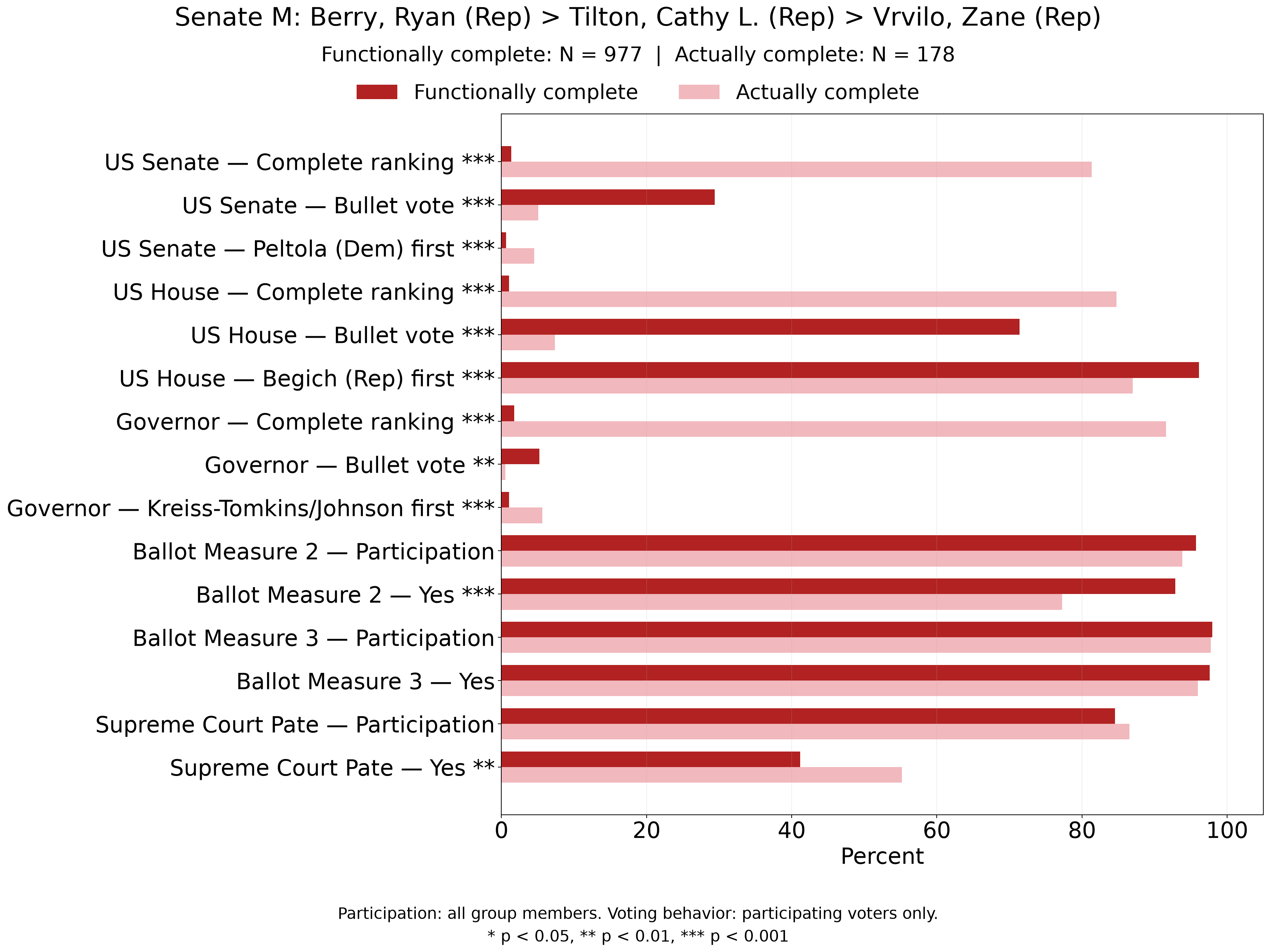}
\caption{Senate M: Berry $>$ Tilton $>$ Vrvilo.}
\label{fig:senatem_berry_tilton_vrvilo}
\end{figure}

\begin{figure}[htbp]
\centering
\includegraphics[width=\textwidth]{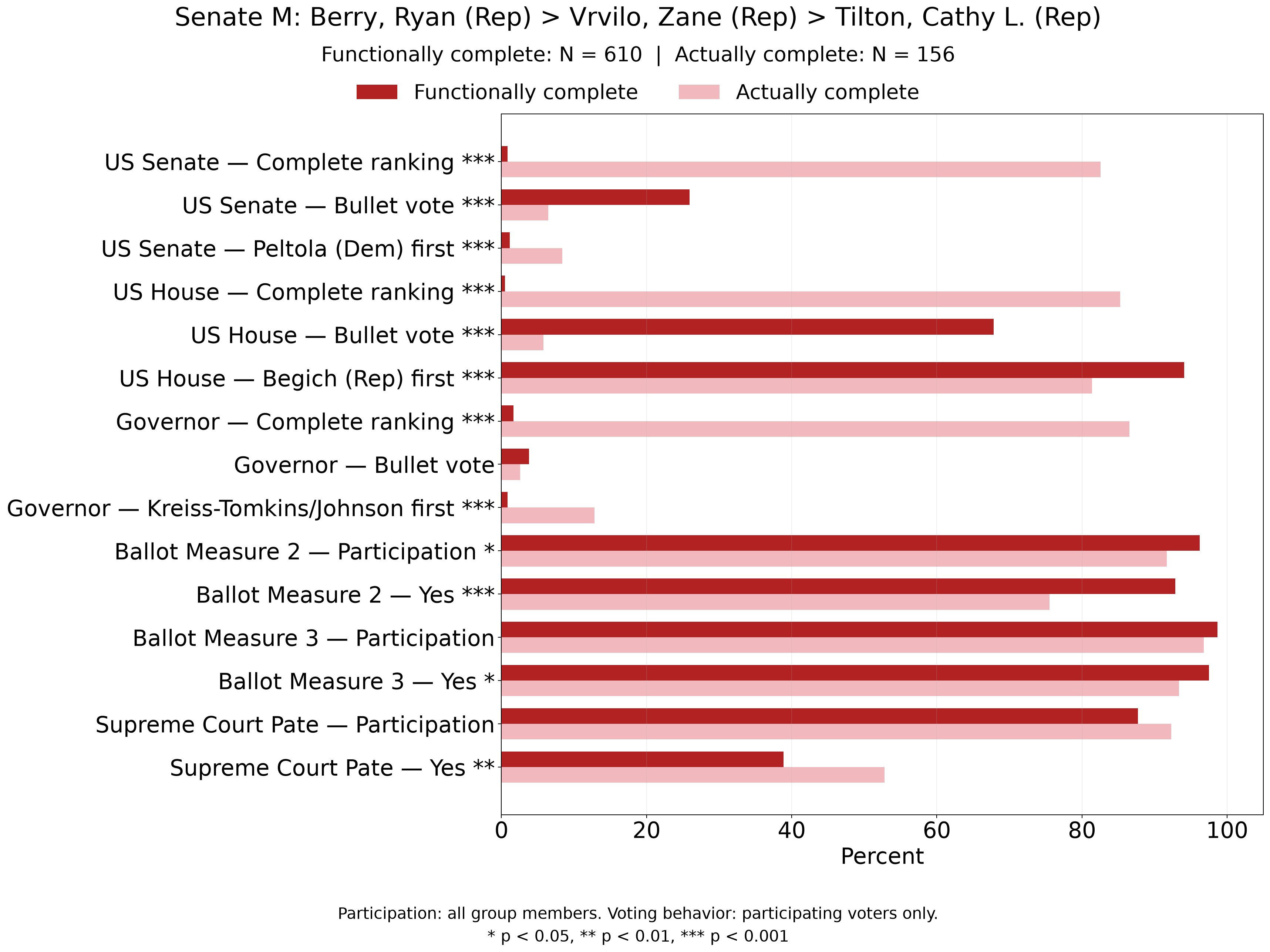}
\caption{Senate M: Berry $>$ Vrvilo $>$ Tilton.}
\label{fig:senatem_berry_vrvilo_tilton}
\end{figure}

\begin{figure}[htbp]
\centering
\includegraphics[width=\textwidth]{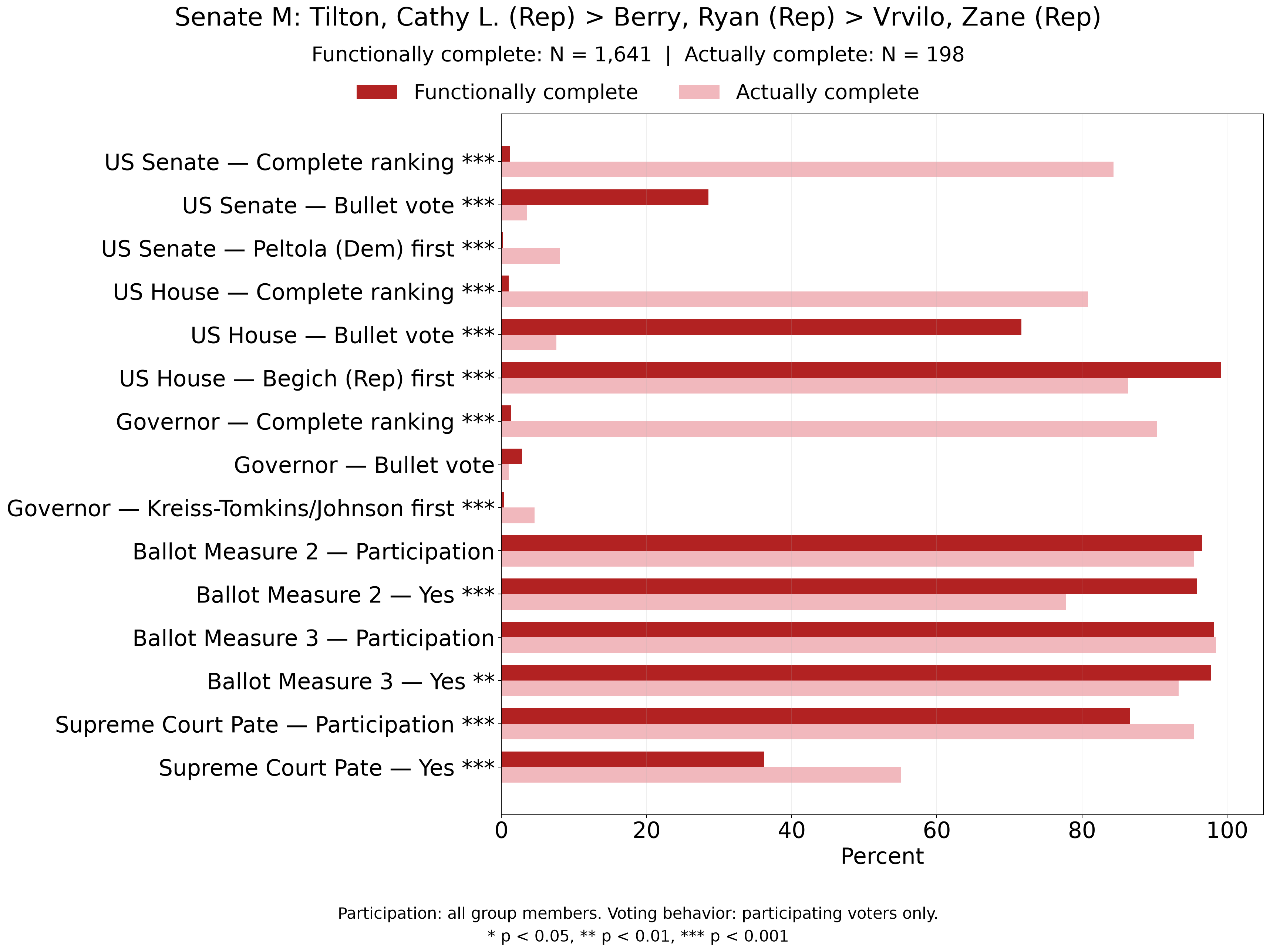}
\caption{Senate M: Tilton $>$ Berry $>$ Vrvilo.}
\label{fig:senatem_tilton_berry_vrvilo}
\end{figure}

\begin{figure}[htbp]
\centering
\includegraphics[width=\textwidth]{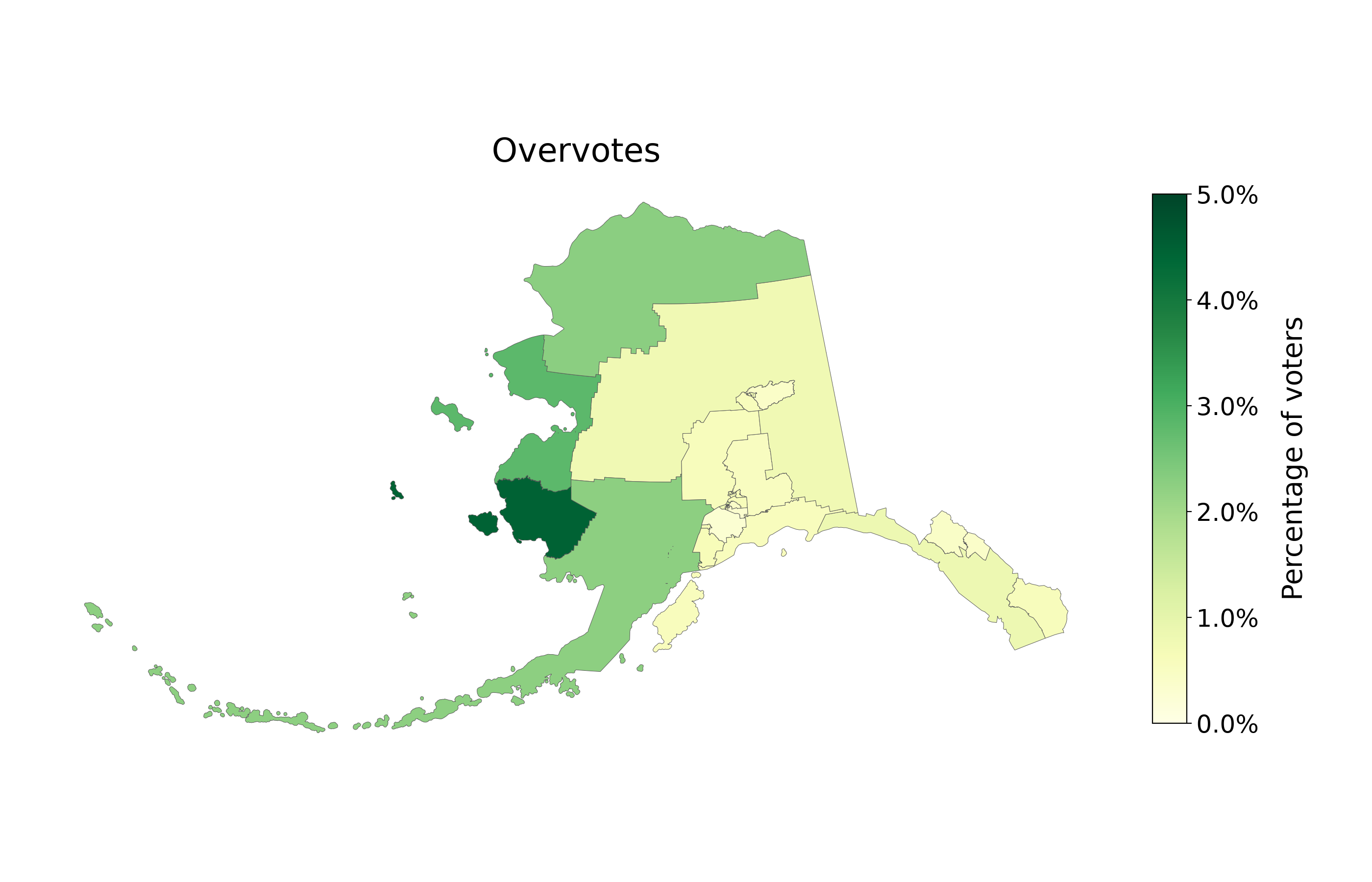}
\caption{Percentage of voters in each state House district
who overvote in at least one of the three statewide RCV
elections.}
\label{fig:choropleth_overvotes}
\end{figure}

\begin{figure}[htbp]
\centering
\includegraphics[width=\textwidth]{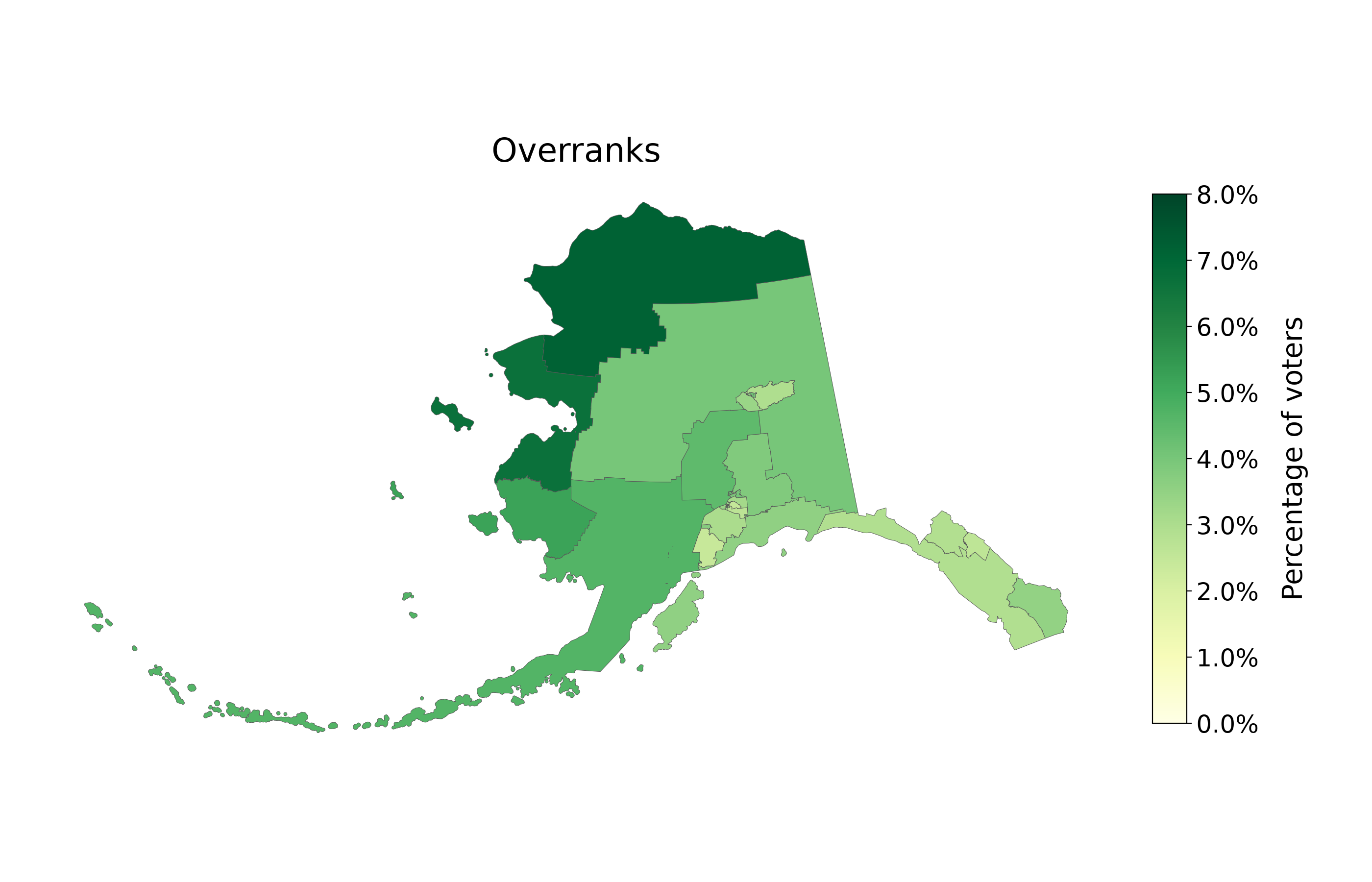}
\caption{Percentage of voters in each state House district
who overrank in at least one of the three statewide RCV
elections.}
\label{fig:choropleth_overranks}
\end{figure}

\begin{figure}[htbp]
\centering
\includegraphics[width=\textwidth]{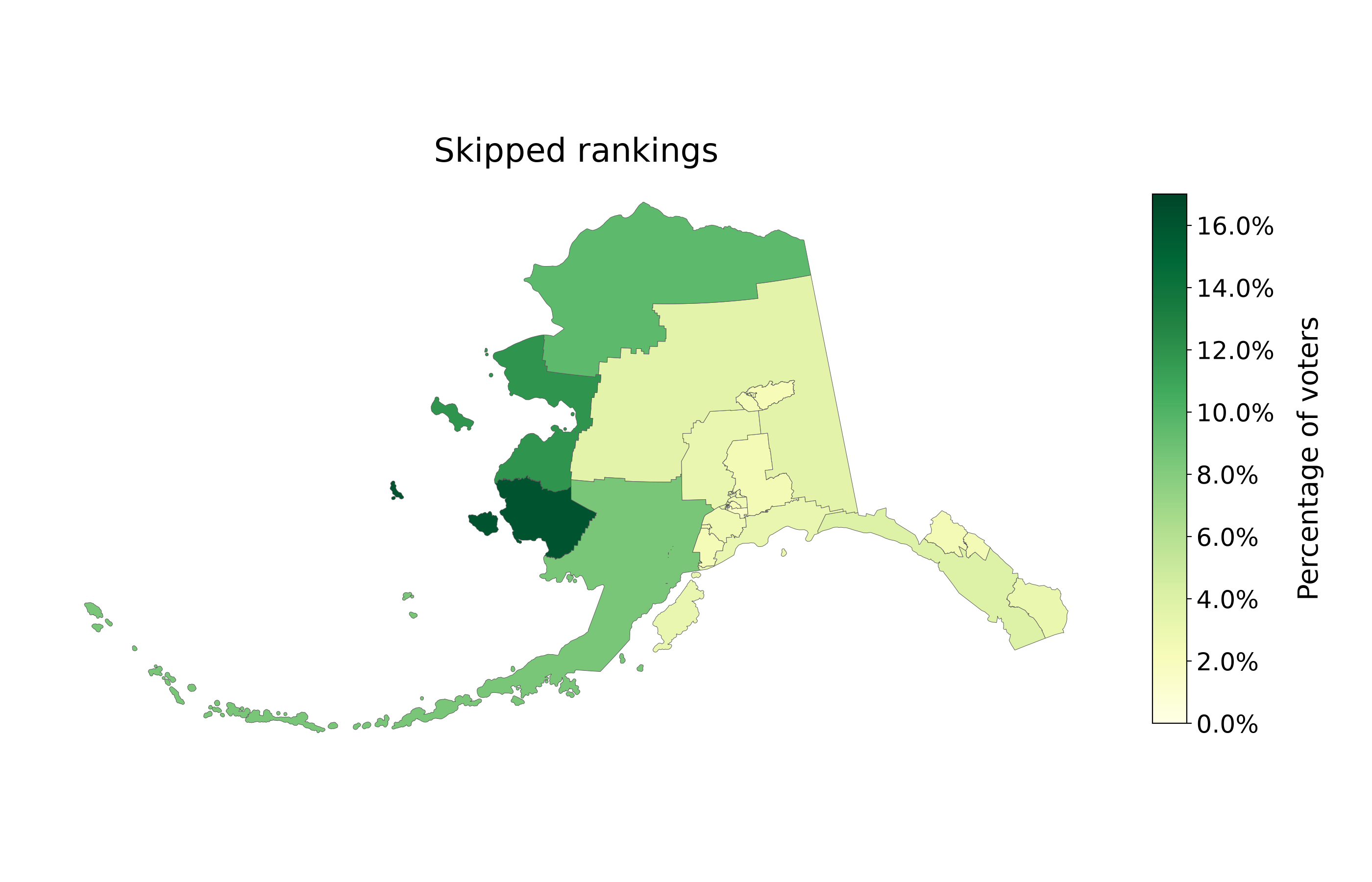}
\caption{Percentage of voters in each state House district
who skip a rank in at least one of the three statewide RCV
elections.}
\label{fig:choropleth_skipped_rankings}
\end{figure}

\clearpage
\section*{Appendix B: An Interesting No-Show Paradox}
\addcontentsline{toc}{section}{Appendix B: An Interesting No-Show Paradox}

\begin{figure}[hbtp]
    \centering
    \includegraphics[width=\textwidth]{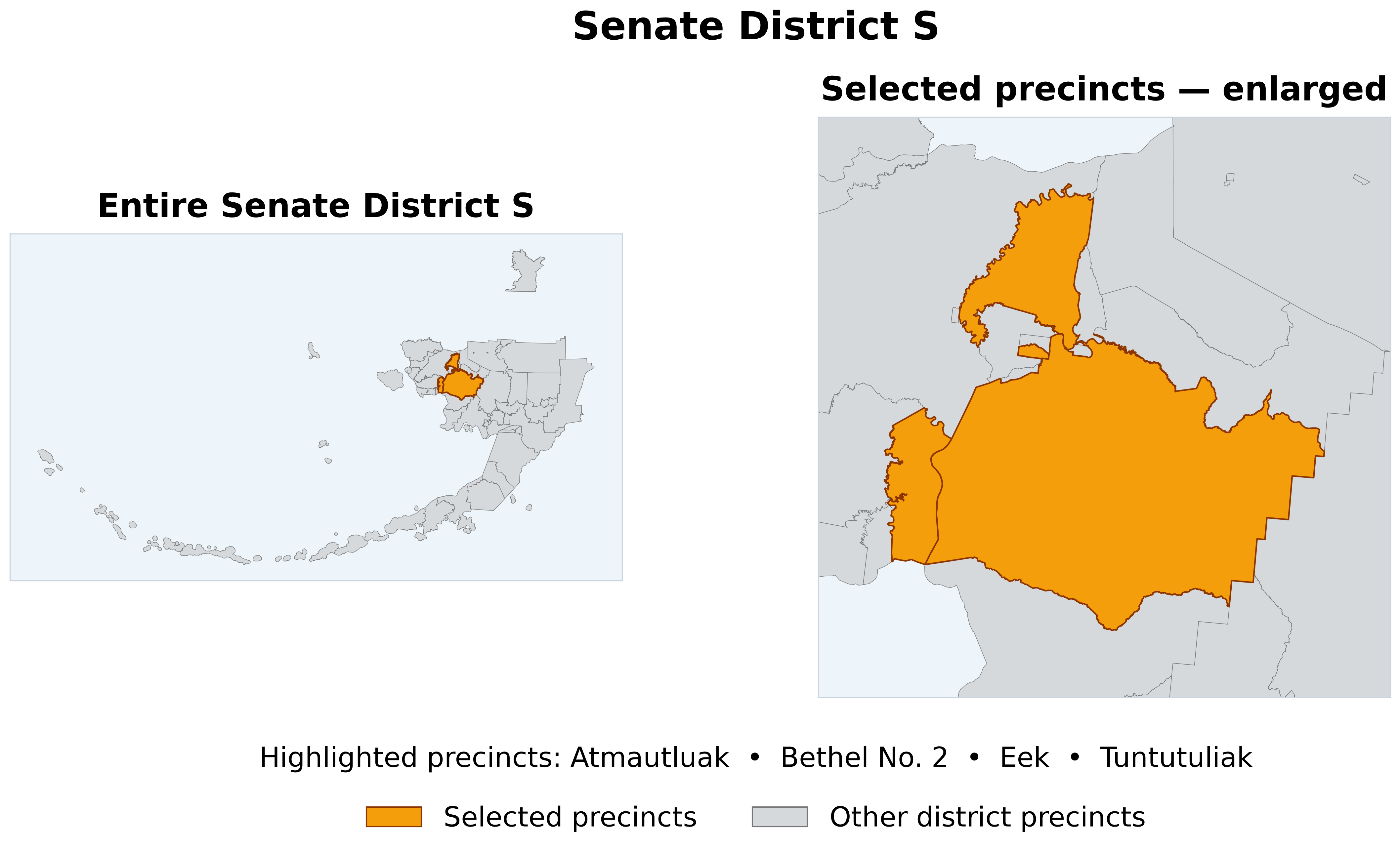}
    \caption{Precincts Atmautluak, Bethel No. 2, Eek, and Tuntutuliak in Senate District S.}
    \label{fig:no_show_Senate_S}
\end{figure}

In this Appendix we analyze the ballots from the Senate District S election in the precincts Atmautluak, Bethel No. 2, Eek, and Tuntutuliak. See Figure \ref{fig:no_show_Senate_S} for a map of these regions. This sub-election demonstrates a no-show paradox in a manner not previously observed in real data.

The full preference profile for this four-candidate sub-election is shown in Table \ref{tab:senateS_full}. The RCV tabulation for the profile is shown in the left of Table \ref{tab:senateS_noshow}, showing that Edgmon is the RCV winner. If we remove 21 ballots of the form Deacon$>$Robb and 2 ballots of the form Deacon$>$Robb$>$Edgmon then the tabulation is as shown in the right of Table \ref{tab:senateS_noshow}, and Robb is the new winner. Thus, there exists a set of ballots with Robb ranked higher than Edgmon such that the removal of these ballots causes the winner to switch from Edgmon to Robb.

This example is notable because the candidate ``affected'' by the no-show paradox is the fourth-place candidate. To the best of our knowledge, such an example has never been observed before in real ballot data. In actual RCV elections, candidates eliminated prior to the final three are typically too weak to play a meaningful role in monotonicity or no-show paradoxes. Thus, when searching for such paradoxes in empirical preference profiles, a common approach is to reduce the profile to three candidates, search for a paradox in the reduced profile, and then verify that the same ballot modifications used to exhibit the paradox in the reduced profile also exhibit the paradox in the full profile. Indeed, for each of the other ten sub-elections exhibiting the no-show paradox in our data, the existence of the paradox is preserved under reduction to three candidates. In contrast, the reduced three-candidate profile for this sub-election, shown in Table \ref{tab:senateS_reduced}, does not exhibit the no-show paradox. Of course, the profile in Table \ref{tab:senateS_full} is not ``real'' because it represents a sub-election, but the ballot set does represent a geographically natural set of voters.

\begin{table}[htbp]
\centering
\small
\setlength{\tabcolsep}{8pt}
\renewcommand{\arraystretch}{0.90}
\begin{tabular}{c|cccc}
\hline
Num. voters & 1st & 2nd & 3rd & 4th \\
\hline
92 & Deacon & -- & -- & -- \\
8  & Deacon & Edgmon & -- & -- \\
11 & Deacon & Edgmon & Robb & Guy \\
6  & Deacon & Edgmon & Guy & Robb \\
22 & Deacon & Robb & -- & -- \\
24 & Deacon & Robb & Edgmon & Guy \\
16 & Deacon & Robb & Guy & Edgmon \\
5  & Deacon & Guy & -- & -- \\
18 & Deacon & Guy & Edgmon & Robb \\
13 & Deacon & Guy & Robb & Edgmon \\
\hline
80 & Edgmon & -- & -- & -- \\
9  & Edgmon & Deacon & -- & -- \\
15 & Edgmon & Deacon & Robb & Guy \\
7  & Edgmon & Deacon & Guy & Robb \\
26 & Edgmon & Robb & -- & -- \\
18 & Edgmon & Robb & Deacon & Guy \\
7  & Edgmon & Robb & Guy & Deacon \\
6  & Edgmon & Guy & -- & -- \\
22 & Edgmon & Guy & Deacon & Robb \\
15 & Edgmon & Guy & Robb & Deacon \\
\hline
79 & Robb & -- & -- & -- \\
11 & Robb & Deacon & -- & -- \\
18 & Robb & Deacon & Edgmon & Guy \\
14 & Robb & Deacon & Guy & Edgmon \\
12 & Robb & Edgmon & -- & -- \\
11 & Robb & Edgmon & Deacon & Guy \\
15 & Robb & Edgmon & Guy & Deacon \\
5  & Robb & Guy & -- & -- \\
12 & Robb & Guy & Deacon & Edgmon \\
16 & Robb & Guy & Edgmon & Deacon \\
\hline
112 & Guy & -- & -- & -- \\
1   & Guy & Deacon & -- & -- \\
12  & Guy & Deacon & Edgmon & Robb \\
11  & Guy & Deacon & Robb & Edgmon \\
1   & Guy & Edgmon & -- & -- \\
25  & Guy & Edgmon & Deacon & Robb \\
10  & Guy & Edgmon & Robb & Deacon \\
3   & Guy & Robb & -- & -- \\
8   & Guy & Robb & Deacon & Edgmon \\
12  & Guy & Robb & Edgmon & Deacon \\
\hline
\end{tabular}
\caption{The four-candidate preference profile for the
union of Atmautluak, Bethel No.~2, Eek, and Tuntutuliak
in Senate District S. Ballots ranking exactly three
candidates are combined with their corresponding
complete rankings.}
\label{tab:senateS_full}
\end{table}

\begin{table}[htbp]
\centering
\small
\setlength{\tabcolsep}{6pt}
\begin{tabular}{l|rrr|rrr}
\hline
 & \multicolumn{3}{c|}{Original sub-election}
 & \multicolumn{3}{c}{23 ballots removed} \\
\cline{2-7}
Candidate & Round 1 & Round 2 & Round 3
          & Round 1 & Round 2 & Round 3 \\
\hline
Deacon & 215 & 258 & 302
       & 192 & -- & -- \\
Edgmon & 205 & 243 & 307
       & 205 & 230 & -- \\
Guy    & 195 & 228 & --
       & 195 & 231 & 287 \\
Robb   & 193 & -- & --
       & 193 & 232 & 309 \\
\hline

\end{tabular}
\caption{The RCV tabulations for the original four-candidate sub-election in Senate District S and the sub-election obtained by removing 23 ballots on which Robb is preferred to Edgmon.}
\label{tab:senateS_noshow}
\end{table}

\clearpage

\begin{table}[htbp]
\centering
\small
\setlength{\tabcolsep}{4pt}
\begin{tabular}{c|ccccccccc}
\hline
Num. voters
  & 67 & 66 & 125
  & 60 & 65 & 118
  & 44 & 64 & 120 \\
\hline
1st
  & Deacon & Deacon & Deacon
  & Edgmon & Edgmon & Edgmon
  & Guy & Guy & Guy \\
2nd
  & Edgmon & Guy & --
  & Deacon & Guy & --
  & Deacon & Edgmon & -- \\
3rd
  & Guy & Edgmon & --
  & Guy & Deacon & --
  & Edgmon & Deacon & -- \\
\hline
\end{tabular}
\caption{The reduced three-candidate preference profile
obtained by removing Robb from the preference profile
for the union of Atmautluak, Bethel No.~2, Eek, and
Tuntutuliak in Senate District S.}
\label{tab:senateS_reduced}
\end{table}

\end{document}